\documentclass[11pt]{article}
\pdfoutput=1
\usepackage{jheppub}
\usepackage{physics}
\usepackage{bbm}
\usepackage{empheq}
\usepackage{tikz}
\usepackage{cancel}
\usepackage{amsthm}
\usepackage{booktabs}
\usepackage{graphicx}
\graphicspath{{../}{Draft/}}
\usepackage{subcaption}
\usepackage{verbatim}
\usepackage{tabularx}
\usepackage{diagbox}

\newsavebox{\susybox}

\newcommand\nn{\nonumber}

\newcommand\mR{\mathcal{R}}
\newcommand\ri{\mathfrak{i}}

\newcommand\mN{\mathcal{N}}
\newcommand\mM{\mathcal{M}}

\newcommand\mO{\mathcal{O}}

\usepackage{xcolor}
\definecolor{sol1}{rgb}{0.368,0.507,0.710}
\definecolor{sol2}{rgb}{0.881,0.611,0.142}
\definecolor{sol3}{rgb}{0.560,0.692,0.195}
\definecolor{sol4}{rgb}{0.923,0.386,0.209}
\definecolor{sol5}{rgb}{0.528,0.471,0.701}
\definecolor{sol6}{rgb}{0.772,0.432,0.102}
\definecolor{sol7}{rgb}{0.364,0.619,0.782}
\newcommand{\swatch}[1]{\textcolor{#1}{\rule[-0.45ex]{2.2ex}{2.2ex}}}

\newcommand\gb{\bar{g}}                       
\newcommand\tb{\tilde{\beta}}                 
\newcommand\fa{\mathsf{f}}                    
\newcommand\sT{\mathsf{T}}                    
\newcommand\sM{\mathsf{M}}                    
\newcommand\sE{\mathsf{E}}                    
\newcommand\sW{\mathsf{W}}                    
\newcommand\jj{\jmath}                        

\preprint{CQUeST-2026-0807}

\begin{document}
\allowdisplaybreaks

\title{Thermal AdS$_5$ black holes with a non-abelian topological twist}

\author{Soumya Adhikari,}
\author{Junho Hong,}
\author{and Suhyun Lee}
\affiliation{Department of Physics \& Center for Quantum Spacetime, Sogang University\,,\\ 35 Baekbeom-ro, Mapo-gu, Seoul 04107, Republic of Korea}

\emailAdd{ssoumya.a012@gmail.com}
\emailAdd{junhohong@sogang.ac.kr}
\emailAdd{suhyunlee@sogang.ac.kr}

\abstract{We construct a three-parameter family of static non-extremal black holes with an $SU(2)$ twist in five-dimensional $\mathcal{N}=4$ Romans' gauged supergravity, which extends the supersymmetric extremal black hole of Nieder and Oz to finite temperature.  The solutions are asymptotically locally AdS$_5$ with a hyperbolic horizon and are obtained by interpolating numerically between series expansions near the horizon and near the conformal boundary.  We investigate their supersymmetric limit, which admits a family of non-extremal solutions that are smooth in Euclidean signature and reduce to the Nieder--Oz solution in the extremal limit.  The renormalized on-shell action of these supersymmetric saddles is independent of the temperature and agrees, at leading order in the large $N$ limit, with minus the logarithm of the dual topologically twisted index of four-dimensional $\mathcal{N}=2$ class $\mathcal{S}$ theories on hyperbolic three-manifolds.  Our results promote the known agreement between the entropy of the Nieder--Oz black hole and the twisted index to a first-principles test of holography based on the Euclidean gravitational path integral.}

\maketitle \flushbottom

\section{Introduction}\label{sec:intro}

The Euclidean gravitational path integral has long been a central tool for probing quantum gravity within its low-energy effective theory.  In the semi-classical limit it is governed by saddle points, the classical solutions of this effective theory, among which Euclidean black hole saddles have received particular interest since their on-shell action encodes black hole thermodynamics \cite{Gibbons:1976ue}, including the Bekenstein--Hawking entropy \cite{Bekenstein:1972tm,Bekenstein:1973ur,Hawking:1975vcx}.  The AdS/CFT correspondence \cite{Maldacena:1997re} sharpens this picture by turning the gravitational  path integral into a field theory observable: with boundary conditions imposed at the conformal boundary, it is identified with the partition function of the dual field theory \cite{Gubser:1998bc,Witten:1998qj}, so that the on-shell action of the dominant saddle yields minus the logarithm of the partition function at leading order in the large $N$ limit.  When the partition function is protected by supersymmetry, it can often be computed exactly on the field theory side by supersymmetric localization \cite{Pestun:2007rz,Pestun:2016zxk}, and the comparison of the two sides has grown into the program of precision holography; see \cite{Zaffaroni:2019dhb,Cassani:2025sim} for reviews.

In the application of the Euclidean gravitational path integral to precision holography, a key role is played by black saddles that are supersymmetric but not extremal.  For the rotating electrically charged black holes in AdS$_5$, such saddles form a family of complex solutions at finite temperature, whose on-shell action is reproduced at large $N$ from the superconformal index \cite{Kinney:2005ej,Romelsberger:2005eg} of the dual superconformal field theory (SCFT) on $S^1\times S^3$ \cite{Cabo-Bizet:2018ehj}; analogous families were identified and analyzed for rotating black holes in AdS$_4$, AdS$_6$, and AdS$_7$ \cite{Cassani:2019mms,Bobev:2019zmz,Bobev:2021oku,Cassani:2021dwa,BenettiGenolini:2023rkq,Bobev:2023bxl,Bobev:2025xan}.  For the static dyonic black holes in AdS$_4$, the on-shell action of the corresponding black saddles agrees with the topologically twisted index \cite{Benini:2015noa,Benini:2016hjo,Closset:2016arn} of the dual field theory on $S^1\times\Sigma_{\mathfrak g}$ in the large $N$ limit \cite{Azzurli:2017kxo,Bobev:2020pjk,BenettiGenolini:2023ucp}.  In all these cases the temperature plays a double role: it lets the Euclidean geometry cap off smoothly where the thermal circle shrinks, yet it drops out of the on-shell action of the supersymmetric saddle, as it must for the gravitational dual of an index.  Saddles of the same kind, smooth and supersymmetric at finite temperature but asymptotically flat, also arise in the gravitational path integral that computes the index of supersymmetric black holes in ungauged supergravity; these `index saddles' explain within gravity why the index of the microscopic theory reproduces the Bekenstein--Hawking entropy and have attracted considerable interest \cite{Iliesiu:2021are,Hristov:2022pmo,Iliesiu:2022kny,H:2023qko,Anupam:2023yns,Boruch:2023gfn,Hegde:2023jmp,Chowdhury:2024ngg,Chen:2024gmc,Cassani:2024kjn,Hegde:2024bmb,Adhikari:2024zif,Boruch:2025qdq,Bandyopadhyay:2025jbc,Boruch:2025biv,Cassani:2025iix,Boruch:2025sie,Adhikari:2025eok,Dharanipragada:2026dji,Turetta:2026mgq,Nanda:2026mbp,Georgescu:2026uhv,Cassani:2026njv,Mahajan:2026fhc,Bobev:2026ije}.

Recently, the construction of supersymmetric non-extremal Euclidean saddles was extended to asymptotically locally AdS$_5$ black strings \cite{Bobev:2026jqd}; see \cite{Klemm:2000nj,Cacciatori:2003kv,Bernamonti:2007bu,Benini:2013cda,Azzola:2018sld} for the `seed' BPS black strings.  These solutions of five-dimensional minimal gauged supergravity are obtained by interpolating numerically between two series expansions that solve the equations of motion, one in the IR, where the thermal circle shrinks smoothly, and one in the UV, compatible with the Fefferman--Graham form.  The resulting thermal black strings satisfy the quantum statistical relation, and in the supersymmetric limit they become non-extremal black saddles whose on-shell action agrees with the topologically twisted index of four-dimensional $\mathcal{N}=1$ SCFTs on $T^2\times\Sigma_{\mathfrak g}$ in the large $N$ limit.  Previously, the holographic comparison of this index had been carried out via alternative approaches, relying either on the central charge of the two-dimensional SCFT obtained by twisted compactification on $\Sigma_{\mathfrak g}$ \cite{Benini:2012cz,Benini:2013cda,Hosseini:2016cyf,Hong:2018viz,Hosseini:2019lkt,Hosseini:2020vgl} or on the regularized on-shell action of near-horizon solutions \cite{Hong:2021bzg}.  The black string analysis of \cite{Bobev:2026jqd} showed that supersymmetric non-extremal black saddles can be constructed beyond the class of $U(1)$-charged AdS black holes discussed above, and thereby established a first-principles precision test of holography for AdS$_5$ black strings by means of numerical solutions interpolating between the IR and UV expansions.  

In this paper we carry out a parallel analysis for AdS$_5$ black holes with an $SU(2)$ twist.  The non-abelian twist distinguishes them from the electrically charged rotating AdS$_5$ black holes \cite{Gutowski:2004ez,Chong:2005hr} and from the black strings above: the dual four-dimensional $\mathcal{N}=2$ SCFT is placed on $\mathbb{R}\times M_3$, with $M_3$ a hyperbolic three-manifold, and is partially topologically twisted along $M_3$ \cite{Witten:1988ze,Bershadsky:1995qy,Maldacena:2000mw}, a configuration realized for instance on D3-branes wrapping an associative three-cycle \cite{Bershadsky:1995qy,Becker:1996ay,Nieder:2000kc}.  The supersymmetric black hole with this twist was constructed numerically by Nieder and Oz \cite{Nieder:2000kc} in Romans' $\mathcal{N}=4$ $SU(2)\times U(1)$ gauged supergravity \cite{Romans:1985ps}, and it is extremal as well as supersymmetric.  Static non-extremal solutions in Romans' theory with non-abelian gauge fields were considered in \cite{Radu:2006va}, but a family of supersymmetric non-extremal saddles smoothly connected to the Nieder--Oz BPS solution has not yet been constructed.  The holographic test of this setup has therefore been limited to the agreement between the Bekenstein--Hawking entropy of the Nieder--Oz black hole and the topologically twisted index of the dual field theory \cite{Bobev:2017lvl,Bae:2019poj}; a first-principles test based on the gravitational path integral, whose semi-classical limit is governed by the temperature-independent renormalized on-shell action of supersymmetric non-extremal saddles, has not been available.  We fill this gap by constructing a family of non-extremal black holes that has the Nieder--Oz solution as a limit and contains supersymmetric solutions away from extremality, whose renormalized on-shell action reproduces the dual twisted index.

The rest of this paper is organized as follows. In Section \ref{sec:romans}, we review Romans' gauged supergravity, the ansatz for static solutions with the $SU(2)$ twist, and the Nieder--Oz solution. In Section \ref{sec:BH}, we construct a three-parameter family of non-extremal black holes by connecting series expansions in the IR and in the UV numerically, and analyze its supersymmetric limit, which admits a family of non-extremal solutions that are smooth in Euclidean signature and reduce to the Nieder--Oz solution in the extremal limit. In Section \ref{sec:thermo}, we evaluate the holographically renormalized on-shell action and find that for the supersymmetric non-extremal solutions it is independent of the temperature and agrees with minus the logarithm of the twisted index at leading order in the large $N$ limit; we then show that the family satisfies the quantum statistical relation and the first law of thermodynamics. We conclude in Section \ref{sec:discussion} with open questions, and collect technical details in the appendices.

\medskip
\noindent\emph{Note added.} While this work was nearing completion, we became aware of the independent work by Vasil Dimitrov, Akshat Pandey, and Nikolay Bobev \cite{Dimitrov:2026}, which addresses closely related questions and partially overlaps with the results presented here. We have coordinated the arXiv submission of the two papers.

\section{Romans supergravity}\label{sec:romans}
%
In Subsection \ref{sec:5dromans}, we review Romans' five-dimensional $\mN=4^{+}$ $SU(2)\times U(1)$ gauged supergravity and present its bosonic field equations. In Subsection \ref{sec:ansatz}, we introduce a static ansatz that respects the isometries of $H^3$, with both the $SU(2)$ and $U(1)$ gauge fields turned on, and derive the corresponding reduced field equations. In Subsection \ref{sec:NO}, we derive the reduced BPS equations for this ansatz together with suitable projection conditions on the supersymmetry parameters, and review the special solution to these equations found by Nieder and Oz \cite{Nieder:2000kc}, namely the supersymmetric extremal black hole that interpolates between an asymptotically AdS$_5$ region and an AdS$_2\times H^3$ near-horizon geometry.  Throughout this paper, we use the following index conventions. The indices $\mu,\nu,\ldots$ are five-dimensional curved spacetime indices, and the hatted indices $\hat\mu,\hat\nu,\ldots$ are the corresponding orthonormal-frame indices. The indices $a,b,\ldots$ and $i,j,\ldots$ label the coordinates on $H^3$ and on the four-dimensional boundary, respectively. As for the internal indices, $I,J,\ldots=1,2,3$ label the adjoint representation of $SU(2)$, $\alpha,\beta=4,5$ the doublet of $U(1)$, and $A,B,\ldots=1,\ldots,4$ the spinor representation of $Spin(5)\simeq USp(4)$.

\subsection{$5d$ $\mathcal{N}=4^+$ $SU(2)\times U(1)$ gauged supergravity} \label{sec:5dromans}
%
In this subsection, we review Romans' half-maximal $\mathcal{N}=4$ $SU(2)\times U(1)$ gauged supergravity in five dimensions \cite{Romans:1985ps}. Its bosonic sector arises as a consistent truncation both of type IIB supergravity on $S^5$ \cite{Lu:1999bw}, in which the $SU(2)_1\times U(1)$ part of the $SO(6)\supset SU(2)_1\times SU(2)_2\times U(1)$ isometry becomes the gauge group and only the $SU(2)_2$-invariant fields of the $\mathcal{N}=4$ gravity multiplet are kept, and of eleven-dimensional supergravity on the internal space of any supersymmetric AdS$_5$ solution dual to a four-dimensional $\mathcal{N}=2$ SCFT \cite{Gauntlett:2007sm}, the latter being the embedding relevant for the class $\mathcal{S}$ theories considered in Subsection \ref{sec:onshell}.

\noindent\textbf{Bosonic part of the theory.} The theory contains a single supergravity multiplet, whose bosonic field content consists of
\begin{align}
    \big(\,g_{\mu\nu}\,,\ \varphi\,,\ A^I_\mu\,,\ a_\mu\,,\ B^\alpha_{\mu\nu}\,\big)\,,
\end{align}
namely the metric $g_{\mu\nu}$, a real scalar $\varphi$, three $SU(2)$ gauge potentials $A^I_\mu$ with coupling constant $g_2$, a $U(1)$ gauge potential $a_\mu$ with coupling constant $g_1$, and two antisymmetric tensor fields $B^\alpha_{\mu\nu}$ transforming as a doublet under the $U(1)$. We adopt the gauge coupling normalization for the $\mN=4^+$ theory characterized by $g_1g_2>0$ \cite{Romans:1985ps,Nieder:2000kc}: 
\begin{align}
    \gb\equiv\sqrt2\,g_1=g_2\,.
    \label{eq:gbar}%
\end{align}
With this normalization \eqref{eq:gbar}, the $U(1)$ and $SU(2)$ field strengths and the gauge-covariant derivative of the tensor fields are defined by
\begin{align}
    \fa=da\,,\qquad F^I=dA^I+\frac{\bar{g}}{2}\,\epsilon^{IJK}A^J\wedge A^K\,, \qquad
    D_\mu B^\alpha_{\nu\rho}=\nabla_\mu B^\alpha_{\nu\rho}+\frac{\gb}{\sqrt2}\,a_\mu\,\epsilon^{\alpha\beta}B^\beta_{\nu\rho}\,,
    \label{Romans:field strength}%
\end{align}
and we denote the corresponding invariants by
\begin{align}
    |\fa|^2\equiv \fa_{\mu\nu}\fa^{\mu\nu}\,,\qquad |F|^2\equiv \sum_{I=1}^3 F^I_{\mu\nu}F^{I\,\mu\nu}\,,\qquad |B|^2\equiv \sum_{\alpha=4}^5 B^\alpha_{\mu\nu}B^{\alpha\,\mu\nu}\,.
    \label{Romans:invariants}%
\end{align}
The scalar potential of the $\mN=4^{+}$ theory is given by
\begin{align}
    P(\varphi)=\frac{\gb^2}{8}\left(e^{-2\varphi}+2e^{\varphi}\right)\,.
    \label{scalar potential}%
\end{align}
In terms of the field content summarized above, the bosonic action of the theory reads \cite{Romans:1985ps}
\begin{align}
    S^{L}_{\rm bulk}=\frac{1}{16\pi G_5}\int d^5x\,\sqrt{-g}\,\bigg[&R-3(\partial\varphi)^2-e^{2\varphi}\big(|F|^2+|B|^2\big)-e^{-4\varphi}|\fa|^2+4P(\varphi)\nn\\
    &-\varepsilon^{\mu\nu\rho\sigma\tau}\Big(F^I_{\mu\nu}F^I_{\rho\sigma}\,a_\tau-\frac{\sqrt2}{\gb}\,\epsilon_{\alpha\beta}\,B^\alpha_{\mu\nu}D_\rho B^\beta_{\sigma\tau}\Big)\bigg]\,,
    \label{I:L:bulk}%
\end{align}
where we follow the conventions of \cite{Nieder:2000kc}. Here $G_5$ is the five-dimensional Newton constant, the superscript $L$ denotes Lorentzian signature (mostly plus), and $\varepsilon^{\mu\nu\rho\sigma\tau}$ is the Levi-Civita tensor normalized as $\varepsilon^{\hat0\hat1\hat2\hat3\hat4}=1$ in a given orthonormal frame. The second line of \eqref{I:L:bulk} consists of the Chern--Simons coupling of the $U(1)$ gauge field to the $SU(2)$ field strengths and the first-order kinetic term of the tensor fields.

The field equations derived from the action \eqref{I:L:bulk} via the variational principle read
\begin{subequations}
\begin{align}
    E_{\mu\nu}&\equiv R_{\mu\nu}-3\,\partial_\mu\varphi\,\partial_\nu\varphi-2e^{2\varphi}\big(F^I_{\mu\rho}F^{I}{}_{\nu}{}^{\rho}+B^\alpha_{\mu\rho}B^{\alpha}{}_{\nu}{}^{\rho}\big)-2e^{-4\varphi}\fa_{\mu\rho}\fa_{\nu}{}^{\rho}\nn\\
    &\quad+\frac13\Big[e^{2\varphi}\big(|F|^2+|B|^2\big)+e^{-4\varphi}|\fa|^2\Big] g_{\mu\nu}+\frac43 P(\varphi)\,g_{\mu\nu}&&=0\,,\label{eq:Einstein} \\
    E_\varphi&\equiv\nabla^2\varphi-\frac13 e^{2\varphi}\big(|F|^2+|B|^2\big)+\frac23e^{-4\varphi}|\fa|^2+\frac23\,\frac{\partial P(\varphi)}{\partial\varphi}&&=0\,,\label{eq:scalar}\\
    E_a^{\nu}&\equiv\nabla_\mu\big(e^{-4\varphi}\fa^{\mu\nu}\big)-\frac14\,\varepsilon^{\nu\mu\rho\sigma\tau}\big(F^I_{\mu\rho}F^I_{\sigma\tau}+B^\alpha_{\mu\rho}B^\alpha_{\sigma\tau}\big)&&=0\,,\label{eom:a}\\
    E_A^{I\,\nu}&\equiv D_\mu\big(e^{2\varphi}F^{I\,\mu\nu}\big)-\frac12\,\varepsilon^{\nu\mu\rho\sigma\tau}\,\fa_{\mu\rho}F^I_{\sigma\tau}&&=0\,,\label{eq:YM}\\
    E_B^{\alpha\,\mu\nu}&\equiv\varepsilon^{\mu\nu\rho\sigma\tau}\epsilon_{\alpha\beta}\,D_\rho B^\beta_{\sigma\tau}-\frac{\gb}{\sqrt2}\,e^{2\varphi}B^{\alpha\,\mu\nu}&&=0\,,\label{eq:tensor}
\end{align}\label{eom:bosonic}%
\end{subequations}
where $D_\mu\big(e^{2\varphi}F^{I\,\mu\nu}\big)=\nabla_\mu\big(e^{2\varphi}F^{I\,\mu\nu}\big)+\gb\,\epsilon^{IJK}A^J_\mu\,e^{2\varphi}F^{K\,\mu\nu}$ is understood from the $SU(2)$ gauge-covariant derivative. The last equation \eqref{eq:tensor} is the first-order ``self-duality'' equation of the tensor fields \cite{Romans:1985ps}.

\medskip

\noindent\textbf{Truncation.} Among the field equations \eqref{eom:bosonic}, the tensor field equation \eqref{eq:tensor} is homogeneous in $B^\alpha_{\mu\nu}$ and the remaining ones are quadratic in it, so that
\begin{align}
    B^\alpha_{\mu\nu}=0
    \label{eq:truncation}%
\end{align}
becomes a consistent truncation of the theory, which we take throughout the paper. Within the truncation \eqref{eq:truncation}, the two gauge fields remain coupled to each other through the Chern--Simons term: the $SU(2)$ field strengths source the $U(1)$ gauge field through \eqref{eom:a}, and the $U(1)$ field strength in turn sources the $SU(2)$ gauge fields via \eqref{eq:YM}. Setting $a_\mu=0$ is therefore consistent only for $SU(2)$ configurations obeying the constraint $\varepsilon^{\nu\mu\rho\sigma\tau}F^I_{\mu\rho}F^I_{\sigma\tau}=0$, such as that of \cite{Nieder:2000kc}.

\noindent\textbf{AdS$_5$ vacuum and scalar.} The $\mathcal{N}=4^+$ theory admits a maximally supersymmetric AdS$_5$ vacuum at $\varphi=0$ with vanishing gauge fields. At this point, $P(0)=3\gb^2/8$ and $P'(0)=0$, and the Einstein equation \eqref{eq:Einstein} gives
\begin{align}
    R_{\mu\nu}=-\frac{\gb^2}{2}g_{\mu\nu}=-\frac{4}{\ell^2}g_{\mu\nu}\,,\qquad \ell^2=\frac{8}{\gb^2}\,,
    \label{eq:AdS5_vacuum}%
\end{align}
where $\ell$ denotes the AdS$_5$ radius. Linearizing the scalar field equation \eqref{eq:scalar} around this vacuum with $\varphi=\delta\varphi$ yields
\begin{align}
    \left(\nabla^2-m_\varphi^2\right)\delta\varphi=0\,,
    \qquad
    m_\varphi^2=-\frac{2}{3}P''(0)=-\frac{4}{\ell^2}\,.
    \label{eq:scalar_mass}%
\end{align}
The scalar thus saturates the Breitenlohner--Freedman (BF) bound $m^2\ell^2\geq-4$ in AdS$_5$, and the AdS/CFT mass--dimension relation assigns the dual operator $\mathcal{O}_\varphi$ the conformal dimension $\Delta_{\varphi}=2$ as
\begin{equation}\label{eq:BF}
    m^2\ell^2=\Delta(\Delta-4) \qquad\xrightarrow{\text{\eqref{eq:scalar_mass}}}\qquad\Delta_{\varphi}=2\,.
\end{equation}
The gauge fields $A^I_\mu$ and $a_\mu$ are massless around the vacuum and are dual to the conserved currents of the $SU(2)_R\times U(1)_R$ symmetry of the dual four-dimensional $\mN=2$ SCFT.

\subsection{Static ansatz and reduced field equations}\label{sec:ansatz}

\noindent\textbf{Ansatz.} We consider static backgrounds invariant under the isometries of the hyperbolic three-space $H^3$, with a scalar field depending only on the radial coordinate. In the Schwarz\-schild-like gauge $g_{tt}g_{rr}=-1$, the metric and scalar field take the form
\begin{equation}\label{eq:ansatz}
    ds^2=-e^{2f(r)}dt^2+e^{-2f(r)}dr^2+e^{2g(r)}d s^2(H^3)\,,\qquad \varphi=\varphi(r)\,,
\end{equation}
where the unit-radius metric on $H^3$ is $d s^2(H^3)=d\theta_1^2+\sinh^2\theta_1\,(d\theta_2^2+\sin^2\theta_2\,d\theta_3^2)$. We use the orthonormal frame $e^{\hat0}=e^{f}dt$, $e^{\hat1}=e^{-f}dr$, $e^{\hat2}=e^{g}d\theta_1$, $e^{\hat3}=e^{g}\sinh\theta_1\,d\theta_2$, and $e^{\hat4}=e^{g}\sinh\theta_1\sin\theta_2\,d\theta_3$.

For the gauge fields, we extend the purely magnetic configuration of \cite{Nieder:2000kc} by introducing two radial functions $w(r)$ and $\alpha(r)$ as \cite{Chamseddine:2001hk,Radu:2006va}
\begin{subequations}\label{eq:twist}
\begin{equation}
    A^I=\frac{1}{\gb}\Big(\hat\omega^I+w(r)\,\hat e^I\Big)\,,\qquad a=\alpha(r)\,dt\,,\label{eq:twist:A}%
\end{equation}
where $\hat e^I$ is an orthonormal frame of the unit $H^3$ and $\hat\omega^I$ is its spin connection,
\begin{equation}
\begin{aligned}
    \hat\omega^1&=\cosh\theta_1\,d\theta_2\,,&\qquad \hat\omega^2&=\cos\theta_2\,d\theta_3\,,&\qquad \hat\omega^3&=-\cosh\theta_1\sin\theta_2\,d\theta_3\,,\\
    \hat e^1&=\sinh\theta_1\sin\theta_2\,d\theta_3\,,&\qquad \hat e^2&=d\theta_1\,,&\qquad \hat e^3&=\sinh\theta_1\,d\theta_2\,,
\end{aligned}\label{eq:twist:frame}%
\end{equation}
which obey $d\hat e^I+\epsilon^{IJK}\hat\omega^J\wedge\hat e^K=0$. The corresponding field strengths are
\begin{align}
    F^{I}=\frac{1}{\gb}\Big[\frac{1+w^2}{2}\,\epsilon^{IJK}\,\hat e^J\wedge\hat e^K+w'\,dr\wedge\hat e^I\Big]\,,\qquad \fa=\alpha'\,dr\wedge dt\,, \label{eq:twist:F}%
\end{align}
\end{subequations}
with a prime denoting a derivative with respect to $r$. The function $\alpha$ is the electric potential of the $U(1)$ gauge field, and the function $w$ deforms the $SU(2)$ gauge field away from the spin connection along the frame $\hat e^I$.

Even after imposing the Schwarzschild-like gauge in \eqref{eq:ansatz}, a residual affine coordinate freedom parametrized by a constant radial rescaling $\lambda>0$ and a radial shift $c\in\mathbb{R}$ remains as 
\begin{subequations} \label{residual}
\begin{align}
    r^\sharp=\lambda r+c\,,\qquad t^\sharp=\lambda^{-1}t\,,
\end{align}
where the superscript $\sharp$ labels the quantities in the affinely transformed frame. The radial functions in this frame follow from the invariance of the bosonic fields \eqref{eq:ansatz} and \eqref{eq:twist:A} under the coordinate transformation as
\begin{equation} \label{residual:each}
\begin{aligned}
    e^{2f^\sharp(r^\sharp)}&=\lambda^2e^{2f(r)}\,,&\qquad e^{2g^\sharp(r^\sharp)}&=e^{2g(r)}\,,&\qquad \varphi^\sharp(r^\sharp)&=\varphi(r)\,,\\
    \alpha^\sharp(r^\sharp)&=\lambda\,\alpha(r)\,,&\qquad w^\sharp(r^\sharp)&=w(r)\,.
\end{aligned}
\end{equation}
\end{subequations}
In addition, the constant shift $\alpha\to\alpha+\text{constant}$ is a gauge transformation of the $U(1)$ gauge field. These transformations will be taken into account when counting the degrees of freedom carried by the independent integration constants of the reduced field equations.

\medskip

\noindent\textbf{Reduced field equations.} Substituting the ansatz \eqref{eq:ansatz} and \eqref{eq:twist} into the bosonic field equations \eqref{eom:bosonic}, we obtain the reduced field equations for the radial functions $\{f,g,\varphi,w,\alpha\}$
\begin{subequations}
\begin{align}
    E_{\hat t\hat t}&=e^{2f}\big(f''+2f'^2+3f'g'\big)-\frac{2}{\gb^2}\Big[e^{2f+2\varphi-2g}w'^2+e^{2\varphi-4g}(1+w^2)^2\Big]\nn\\
    &\quad-\frac43e^{-4\varphi}\alpha'^2-\frac{\gb^2}{6}\big(e^{-2\varphi}+2e^{\varphi}\big)=0\,,\label{eq:Ett}\\
    E_{\hat r\hat r}&=-e^{2f}\big(f''+2f'^2+3f'g'+3g''+3g'^2+3\varphi'^2\big)+\frac{2}{\gb^2}\Big[e^{2\varphi-4g}(1+w^2)^2-2e^{2f+2\varphi-2g}w'^2\Big]\nn\\
    &\quad+\frac43e^{-4\varphi}\alpha'^2+\frac{\gb^2}{6}\big(e^{-2\varphi}+2e^{\varphi}\big)=0\,,\label{eq:Err}\\
    E_{\hat{a}\hat{a}}&=-2e^{-2g}-e^{2f}\big(g''+2f'g'+3g'^2\big)-\frac{2}{\gb^2}e^{2\varphi-4g}(1+w^2)^2\nn\\
    &\quad-\frac23e^{-4\varphi}\alpha'^2+\frac{\gb^2}{6}\big(e^{-2\varphi}+2e^{\varphi}\big)=0\,,\label{eq:Eaa}\\
    E_\varphi&=e^{2f}\big(\varphi''+(2f'+3g')\varphi'\big)-\frac{2}{\gb^2}\Big[e^{2f+2\varphi-2g}w'^2+e^{2\varphi-4g}(1+w^2)^2\Big]\nn\\
    &\quad-\frac43e^{-4\varphi}\alpha'^2+\frac{\gb^2}{6}\big(e^{\varphi}-e^{-2\varphi}\big)=0\,,\label{eq:Ephi}\\
    E_a&=\big(e^{3g-4\varphi}\alpha'\big)'+\frac{6}{\gb^2}\,(1+w^2)\,w'=0\,,\label{eq:Ea}\\
    E_A&=\big(e^{2f+g+2\varphi}w'\big)'-2\,(1+w^2)\big(w\,e^{2\varphi-g}-\alpha'\big)=0\,.\label{eq:EA}
\end{align} \label{eq:E:reduced}%
\end{subequations}
In the above reduced field equations, $E_a$ and $E_A$ are the only independent components of the $U(1)$ equation \eqref{eom:a} and of the Yang--Mills equation \eqref{eq:YM}, which are defined through $E_a^{t}=-e^{-3g}E_a$ and $E_A^{I\,\nu}\partial_\nu=\gb^{-1}e^{-3g}E_A\,\hat e_I$ with $\hat e_I$ the vector fields dual to $\hat e^I$. 

Combining the Einstein equations \eqref{eq:Ett}--\eqref{eq:Eaa} to eliminate all second derivatives, we obtain
\begin{align}\label{constraint:first-order}
    \mathcal{H}&\equiv E_{\hat t\hat t}+E_{\hat r\hat r}-3E_{\hat{a}\hat{a}} \nn\\
    &=e^{2f}\big(6f'g'+6g'^2-3\varphi'^2\big)+6e^{-2g}+\frac{6(1+w^2)^2}{\gb^2}e^{2\varphi-4g}-\gb^2e^{\varphi}-\frac{\gb^2}{2}e^{-2\varphi}\nn\\
    &\quad-\frac{6w'^2}{\gb^2}e^{2f+2\varphi-2g}+2e^{-4\varphi}\alpha'^2=0\,,
\end{align}
which is precisely the first-order (Hamiltonian) constraint.

The $U(1)$ equation \eqref{eq:Ea} is a total derivative and can be integrated once to give
\begin{align}
    q\equiv e^{3g-4\varphi}\alpha'+\frac{6}{\gb^2}\Big(w+\frac{w^3}{3}\Big)\qquad \big( q'=E_a=0 \big)\,,
    \label{eq:q}%
\end{align}
where the integration constant $q$ is the radially conserved electric charge.

The reduced field equations \eqref{eq:E:reduced} are moreover invariant under $(\alpha,w)\to(-\alpha,-w)$, and, with real $\{f,g,\varphi\}$, they are real in two different sectors,
\begin{align}
    (\alpha,w)=\jj\,(\hat\alpha,\hat w)\qquad\text{with}\quad \hat\alpha,\hat w\in\mathbb{R}\quad\text{and}\quad
    \jj=\begin{cases} 1 & \text{(real sector)}\,,\\ \ri & \text{(complex sector)}\,.\end{cases}
    \label{eq:sectors}%
\end{align}
In the real sector, all bosonic fields take real values in Lorentzian signature; under the Wick rotation $t=-\ri\tau$, the $U(1)$ gauge field $a=-\ri\hat\alpha\,d\tau$ becomes imaginary, as
is familiar from charged black holes. In the complex sector, the gauge fields are not real in Lorentzian signature (unless
$\alpha=w=0$), so this sector admits valid solutions only in Euclidean signature, where
the bosonic fields are allowed to be complex: there the $U(1)$ gauge field $a=\hat\alpha\,d\tau$ is real, while the $SU(2)$ gauge field \eqref{eq:twist:A} is complex.  The two sectors intersect at
$\alpha=w=0$.  We will see in Section~\ref{sec:BH} that regular solutions exist in both sectors and that the supersymmetric ones lie in the complex sector, as is typical of supersymmetric saddles of the
Euclidean gravitational path integral \cite{Bobev:2020pjk,Bobev:2026jqd}.

A generic local solution of the reduced field equations \eqref{eq:E:reduced} is characterized by six parameters. Indeed, the five independent second-order equations for the radial functions $\{f,g,\varphi,w,\alpha\}$, subject to the first-order constraint \eqref{constraint:first-order}, leave nine integration constants. Three of these, however, are redundant: two can be removed by the residual transformations \eqref{residual}, and the third, the additive constant in $\alpha$, by a $U(1)$ gauge transformation. The resulting count of six parameters is local in the sense that it holds in a neighborhood of a generic value of $r$ and does not take into account the regularity and twist conditions, which may further reduce the number of free parameters; concretely, it reduces from six to three for the regular black holes with an $SU(2)$ twist constructed in this paper. We defer the complete counting of the independent parameters of regular black holes to Section \ref{sec:BH}.

\subsection{BPS equations and the Nieder--Oz solution}\label{sec:NO}
%
Before constructing the non-extremal black holes in Section \ref{sec:BH}, we examine the topological twist that underlies the ansatz \eqref{eq:ansatz}--\eqref{eq:twist}, reduce the first-order BPS equations for the ansatz, and review the supersymmetric extremal black hole that interpolates between an asymptotically AdS$_5$ region and an AdS$_2\times H^3$ near-horizon geometry \cite{Nieder:2000kc}, which we refer to as the Nieder--Oz solution. The spinor conventions, the derivation of these equations, and the counting of the preserved supercharges are given in Appendix \ref{app:spinor}.

\medskip

The supersymmetry parameters $\varepsilon_A$ of the Romans theory are four Dirac spinors subject to the symplectic Majorana condition \eqref{eq:app:SM}. We denote the five-dimensional spacetime gamma matrices by $\gamma_\mu$ and the internal $Spin(5)$ gamma matrices by $\Gamma^I$ and $\Gamma^\alpha$, in terms of which the generators of the $SU(2)\times U(1)$ gauge group are represented by $\Gamma^{I45}$ and $\Gamma^{45}$, respectively. The spacetime and gauge-covariant derivatives acting on $\varepsilon_A$ thus read
\begin{equation}
\begin{aligned}\label{eq:Dspinor}%
    \nabla_\mu\varepsilon_A&=\partial_\mu \varepsilon_A + \frac14 \omega_{\mu}{}^{\hat{\nu}\hat{\rho}}\gamma_{\hat{\nu}\hat{\rho}}\,\varepsilon_A\,,\\
    D_\mu\varepsilon_A&=\nabla_\mu\varepsilon_A+\frac12 \bar{g}\,A^I_\mu\,(\Gamma_{I45})_A{}^B\varepsilon_B+\frac{\gb}{2\sqrt2}\,a_\mu\,(\Gamma_{45})_A{}^B\varepsilon_B\,,
\end{aligned}
\end{equation}
where $\omega_{\mu}{}^{\hat\nu\hat\rho}$ is the spin connection of the metric. 

\medskip

\noindent\textbf{Topological twist.} The two terms of the $SU(2)$ gauge field \eqref{eq:twist:A} play distinct roles in the covariant derivative \eqref{eq:Dspinor}: the first implements the topological twist on $H^3$, and the second deforms it.
\begin{itemize}
    \item More concretely, the $w$-independent part $\hat\omega^I/\gb$ of the $SU(2)$ gauge field \eqref{eq:twist:A} is proportional to the spin connection of $H^3$, and its contribution to \eqref{eq:Dspinor} cancels the spin-connection term by virtue of the twist condition \cite{Nieder:2000kc}
    \begin{equation}\label{eq:twistcondition}
	   \frac14\,\omega_{a}{}^{\hat{b}\hat{c}}\,\gamma_{\hat{b}\hat{c}}\,\varepsilon_A=-\frac{1}{2}\,\hat\omega^I_{a}\,(\Gamma_{I45})_A{}^B\,\varepsilon_B\,,
    \end{equation}
    which holds for supersymmetry parameters obeying the projections
    \begin{align}
	   \gamma_{\hat{2}\hat{3}}\, \varepsilon_A=(\Gamma_{145})_A{}^B\varepsilon_B\,, \qquad\gamma_{\hat{2}\hat{4}}\, \varepsilon_A=-(\Gamma_{345})_A{}^B\varepsilon_B\,. \label{projection}%
    \end{align}
    We refer to $\varepsilon_A$ satisfying the projections \eqref{projection}, and hence the twist condition \eqref{eq:twistcondition}, as the twisted supersymmetry parameters. Together with $\gamma_{\hat3\hat4}\,\varepsilon_A=(\Gamma_{245})_A{}^B\varepsilon_B$, which follows from \eqref{projection}, the projections state that each $SU(2)$ generator $\Gamma_{I45}$ acts on the twisted supersymmetry parameters as the generator of local frame rotations of $H^3$ about $\hat e^I$.

    \item The second term $w\,\hat e^I/\gb$ of the $SU(2)$ gauge field \eqref{eq:twist:A} is a deformation compatible with the twist. To see this, note that the projections \eqref{projection} imply
    \begin{equation}\label{eq:wterm:gamma}
	   \hat e^I_a\,(\Gamma_{I45})_A{}^B\,\varepsilon_B=\frac12\,e^{-g}\,\epsilon_a{}^{bc}\,\gamma_{bc}\,\varepsilon_A=-\ri\,e^{-g}\,\gamma_a\,\gamma_{\hat0\hat1}\,\varepsilon_A\,,
    \end{equation}
    where $\epsilon_{abc}$ is the volume form of the metric $e^{2g}ds^2(H^3)$ and the second equality uses $\gamma_{\hat0\hat1\hat2\hat3\hat4}=-\ri$. Substituting this into \eqref{eq:Dspinor} and using the twist condition \eqref{eq:twistcondition}, the covariant derivative along $H^3$ becomes
    \begin{equation}\label{eq:wterm}
    D_a\varepsilon_A=\partial_a\varepsilon_A+\frac12\,\gamma_a\Big(e^{f}g'\,\gamma_{\hat1}-\ri\,w\,e^{-g}\,\gamma_{\hat0\hat1}\Big)\varepsilon_A\,,
    \end{equation}
    where the first term in the parentheses comes from the remaining spin connection $\omega^{\hat a\hat1}=e^{f}g'\,e^{\hat a}$ of the metric \eqref{eq:ansatz}. The function $w$ thus enters in the same way as the warp factor of $H^3$ through $\gamma_a$ multiplying a matrix that is independent of the direction $a$; therefore, the twisted supersymmetry parameters can be taken to be independent of the coordinates of $H^3$. Since all the other terms of the gravitino variation $\delta\psi_{aA}$ in \eqref{NO:KSE} are of the same form as well, the three components of $\delta\psi_{aA}=0$ along $H^3$ reduce to a single algebraic condition, as for $w=0$. A deformation of this type also appears in the solutions of \cite{Chamseddine:1997nm,Maldacena:2000yy}, where the gauge field implementing the twist on $S^2$ is supplemented by a radial function multiplying the frame of $S^2$.
\end{itemize}

On the field theory side, the twist condition \eqref{eq:twistcondition} corresponds to the partial topological twist \cite{Witten:1988ze,Bershadsky:1995qy} along $H^3$. The background $SU(2)_R$ gauge field, read off from the boundary value of the bulk gauge field of the Romans theory \cite{Maldacena:2000mw}, cancels the spin connection, which keeps two real covariantly constant supercharges \cite{Nieder:2000kc,Bobev:2017lvl}. To be precise, the dual field theory lives on $\mathbb{R}\times M_3$ with a partial topological twist along $M_3$, or on $S^1_\beta\times M_3$ in the Euclidean setting, where $M_3=H^3/\Gamma$ is a compact hyperbolic three-manifold of volume $V_3$, obtained as the quotient by a discrete subgroup $\Gamma\subset PSL(2,\mathbb{C})$ of the isometry group of $H^3$ \cite{Nieder:2000kc,Bae:2019poj}. The induced metric and the geometric quantities of the radial cutoff surface $S^1_\beta\times M_3$ are collected in Appendix \ref{app:boundary}. Since the quotient does not affect the local field equations or the supersymmetry conditions, we write $H^3$ throughout the paper, with the compactification understood in the context of holography.

\medskip

\noindent\textbf{Reduced BPS equations.} The Killing spinor equations $\delta\psi_{\mu A}=0=\delta\chi_A$, with the fermion variations given in \eqref{NO:KSE}, reduce on the ansatz \eqref{eq:ansatz}--\eqref{eq:twist} to a first-order system for the radial functions, as derived in Appendix \ref{app:KSE}. The reduction does not rely on the reality of the fields and therefore holds in both sectors introduced in \eqref{eq:sectors}. The gravitino equation along $H^3$ imposes a further projection in addition to \eqref{projection},
\begin{equation}\label{projection:rotated}
	(1-\zeta^2)\,\gamma_{\hat1}\,\varepsilon_A=\big[\ri\,(1+\zeta^2)-2\,\zeta\,\gamma_{\hat0}\big](\Gamma_{45})_A{}^B\varepsilon_B\,,
\end{equation}
where the function $\zeta(r)$ parametrizes the projection and is to be determined, together with the radial functions $\{f,g,\varphi,w,\alpha\}$, by solving the reduced BPS equations below. Inserting \eqref{projection:rotated} into the fermion variations \eqref{NO:KSE}, we obtain the reduced BPS equations
\begin{subequations}\label{BPS:general}
\begin{align}
	e^{f}g'&=2\,(\sT-\sM)\,\frac{1+\zeta^2}{1-\zeta^2}\,,\label{BPS:g}\\
	e^{f}f'&=\frac{2}{1+\zeta^2}\Big[(\sT+\sM)(1-\zeta^2)-\frac23\,\zeta\,\sE\Big]\,,\label{BPS:f}\\
	e^{f}\varphi'&=\frac{\gb}{3\sqrt2}\big(e^{-\varphi}-e^{2\varphi}\big)+2\sM-\frac23\,\zeta\,\sE+\zeta\,\sW\,,\label{BPS:phi}\\
	\sE&=\frac{12\,\zeta}{1-\zeta^2}\,(\sT-\sM)-3\,w\,e^{-g}\,,\label{BPS:E}\\
	\sW&=\frac{2\,\zeta\,\big(2\sM-\frac{\gb}{\sqrt2}e^{-\varphi}\big)+2\,w\,e^{-g}\,(1-\zeta^2)}{1+\zeta^2}\,,\label{BPS:W}\\
	e^{f}\zeta'&=-2\,(\sT+\sM)\,\zeta-\Big(\frac{\sE}{3}-\sW\Big)+\Big(\frac{\sE}{3}+\sW\Big)\zeta^2\,,\label{BPS:zeta}
\end{align}
\end{subequations}
in terms of the combinations
\begin{equation}\label{eq:BPS:defs}
	\sT\equiv\frac{\gb}{12\sqrt2}\big(2e^{-\varphi}+e^{2\varphi}\big)\,,\qquad \sM\equiv\frac{1+w^2}{\sqrt2\,\gb}\,e^{\varphi-2g}\,,\qquad \sE\equiv e^{-2\varphi}\alpha'\,,\qquad \sW\equiv\frac{\sqrt2}{\gb}\,e^{f+\varphi-g}\,w'\,,
\end{equation}
together with the algebraic relation 
\begin{equation}
	\alpha=\mathsf{A}-\frac{\zeta}{1+\zeta^2}\,e^{f+2\varphi}\qquad \Big(\mathsf{A}\equiv\frac{2\sqrt2}{\gb}\,\nu\Big)\,,\label{BPS:alpha}
\end{equation}
whose radial derivative reproduces \eqref{BPS:E} upon using the other equations of \eqref{BPS:general}. Here $\nu$ is the constant that sets the time dependence $e^{\mp\ri\nu t}$ of the two Killing spinors given below. It is tied to the additive constant $\mathsf{A}$ of $\alpha$ because the supersymmetry parameters are charged under the $U(1)$ gauge field.

Once $\sE$ is eliminated using \eqref{BPS:E}, the remaining five equations form a closed first-order system for the five functions $\{f,g,\varphi,w,\zeta\}$, and $\alpha$ is then given by \eqref{BPS:alpha}. Its local solutions depend on five integration constants, two of which are removed by the residual transformations \eqref{residual}. Since every solution of the reduced BPS equations \eqref{BPS:general} also solves the reduced field equations \eqref{eq:E:reduced}, the local supersymmetric solutions form a three-parameter subfamily of the six-parameter family of local solutions discussed in Subsection~\ref{sec:ansatz}. In Subsection~\ref{sec:SUSYlimit}, we show that horizon regularity and the twist condition at the conformal boundary reduce these three parameters to one for the supersymmetric non-extremal solutions, just as they reduce the six parameters of the generic local solutions to three.

For a solution of the reduced BPS equations \eqref{BPS:general}, the Killing spinor equations have two linearly independent solutions $\varepsilon_{+}$ and $\varepsilon_{-}$, one in each of the two eigenspaces $V_\pm$ of $\Gamma_{45}$ given in \eqref{eq:Vpm}, so that the general Killing spinor takes the form
\begin{equation}\label{eq:KS:general}
    \varepsilon=c_{+}\,\varepsilon_{+}+c_{-}\,\varepsilon_{-} 
\end{equation}
with two complex constants $c_\pm$; for Lorentzian solutions in the real sector \eqref{eq:sectors}, the symplectic Majorana condition \eqref{eq:app:SM} sets $c_-=c_+^*$, which leaves two real supercharges. The Killing spinors $\varepsilon_\pm$ are given in closed form in \eqref{eq:app:KS:both}, and the supercharges they represent are discussed further in Subsection~\ref{sec:SUSYlimit} and in Appendix~\ref{app:spinor:real}.

\medskip

\noindent\textbf{Nieder--Oz solution.} The Nieder--Oz solution is the solution of the reduced BPS equations \eqref{BPS:general} with $\zeta=w=\alpha=0$, which is a consistent restriction of \eqref{BPS:general}. For $\zeta=w=\alpha=0$ the projection \eqref{projection:rotated} becomes the radial projection \cite{Lu:1996rhb,Lu:1998nu,Nieder:2000kc}
\begin{equation}\label{projection:radial}
	\gamma_{\hat1}\,\varepsilon_A=\ri\,(\Gamma_{45})_A{}^B\varepsilon_B\,,
\end{equation}
and the equations \eqref{BPS:general} reduce to
\begin{equation}\label{NO:KSE:reduced}
	\begin{aligned}
		f'&=e^{-f}\Big[+\frac{\sqrt2}{\gb}\,e^{\varphi-2g}+\frac{\gb}{6\sqrt2}\big(2e^{-\varphi}+e^{2\varphi}\big)\Big]\,,\\
		g'&=e^{-f}\Big[-\frac{\sqrt2}{\gb}\,e^{\varphi-2g}+\frac{\gb}{6\sqrt2}\big(2e^{-\varphi}+e^{2\varphi}\big)\Big]\,,\\
		\varphi'&=e^{-f}\Big[+\frac{\sqrt2}{\gb}\,e^{\varphi-2g}+\frac{\gb}{3\sqrt2}\big(e^{-\varphi}-e^{2\varphi}\big)\Big]\,.
	\end{aligned}
\end{equation}
The associated Killing spinors are $\varepsilon_A=e^{f/2}\varepsilon_A^{(0)}$, which corresponds to the special case $\zeta=\nu=0$ of \eqref{eq:app:KS:both}, with $\varepsilon_A^{(0)}$ a constant spinor obeying the projections \eqref{projection} and \eqref{projection:radial}. Since each of these three independent projections halves the number of independent real supersymmetry parameters, the Nieder--Oz solution preserves two of the sixteen real supercharges of the Romans theory \cite{Nieder:2000kc,Bobev:2017lvl}, the same number as the twist preserves in the dual field theory. The solution itself is the black hole that satisfies \eqref{NO:KSE:reduced} and interpolates between an AdS$_2\times H^3$ near-horizon geometry and an asymptotically AdS$_5$ region, which we describe in turn with the normalization $\gb=2\sqrt{2}$ ($\ell=1$).

In the near-horizon regime, the Nieder--Oz solution approaches the IR fixed point of the reduced BPS equations \eqref{NO:KSE:reduced},
\begin{equation}\label{eq:NOattractor}
	e^{2f(r)}=4^{\frac43} r^2\,,\qquad e^{2g(r)}=4^{-\frac13}\,,\qquad e^{3\varphi(r)}=4\,,
\end{equation}
whose geometry is AdS$_2\times H^3$ with radii $L_{\rm AdS_2}=4^{-2/3}$ and $L_{H^3}=4^{-1/6}$. Upon the quotient to $M_3$, it describes the near-horizon region of the supersymmetric extremal black hole and is dual to the superconformal quantum mechanics to which the twisted $\mN=2$ SCFT on $M_3$ flows in the IR, with the number of preserved supercharges enhanced from two to four \cite{Bobev:2017lvl}.

In the UV, the Nieder--Oz solution follows the asymptotic behavior dictated by the reduced BPS equations \eqref{NO:KSE:reduced},
\begin{equation}\label{NO:UV:asym}
	f(r),\,g(r)\to\log r\,,\qquad \varphi(r)\to\frac12\,\frac{\log r}{r^2}+\frac{b_1}{r^2}\,.
\end{equation}
The falloffs $r^{-2}\log r$ and $r^{-2}$ are the two independent ones of a scalar field with the mass \eqref{eq:scalar_mass}, which saturates the BF bound. The reduced BPS equations fix the coefficient of the former and leave the coefficient $b_1$ of the latter undetermined.

Out of the one-parameter family of UV asymptotic solutions \eqref{NO:UV:asym}, only one member approaches the IR fixed point \eqref{eq:NOattractor}, and it is singled out by a first integral of the BPS equations \eqref{NO:KSE:reduced} \cite{Nieder:2000kc},
\begin{equation}\label{NO:KSE:fisrt}
	e^{2g+\varphi}=e^{2(g-\varphi)}+\frac{12}{\gb^2}\,(g+\varphi)+C\,,
\end{equation}
with $C$ an integration constant; evaluating \eqref{NO:KSE:fisrt} on the IR fixed point \eqref{eq:NOattractor} gives $C=\frac14(3-\log4)$, and then evaluating it on the asymptotic behavior \eqref{NO:UV:asym} fixes $b_1$ through $C=3b_1$. A solution of \eqref{NO:KSE:reduced} that connects \eqref{NO:UV:asym} and \eqref{eq:NOattractor} therefore exists only for
\begin{equation}\label{eq:NOCcrit}
	b_1=b_{\rm NO}\equiv\frac14-\frac{\log4}{12}\,.
\end{equation}
Nieder and Oz verified this numerically by integrating the BPS equations \eqref{NO:KSE:reduced} with $b_1$ as the boundary datum in the UV. The solution with $b_1=b_{\rm NO}$ is regular and interpolates between AdS$_5$ and AdS$_2\times H^3$, whereas the solutions with $b_1\neq b_{\rm NO}$ are singular \cite{Nieder:2000kc}. The former is the Nieder--Oz solution.

The Nieder--Oz solution is extremal, and the restricted BPS equations \eqref{NO:KSE:reduced} in fact admit no non-extremal horizon. To see this, note that the first equation of \eqref{NO:KSE:reduced} reads $(e^{f})'=2(\sT+\sM)$ in terms of the combinations \eqref{eq:BPS:defs} with $w=0$, whose right-hand side is finite and positive at a regular horizon, where $g$ and $\varphi$ are finite. A non-extremal horizon is thereby excluded, since a simple zero of $e^{2f}$ would make the left-hand side $(e^{f})'=\frac12\,e^{-f}(e^{2f})'$ diverge there. Instead, $e^{f}$ must vanish linearly at the horizon $r=r_h$ as $e^{f}\simeq c\,(r-r_h)$ with $c=(e^{f})'\big|_{r_h}\neq0$ to keep $(e^{f})'$ finite, so that $e^{2f}\simeq c^2\,(r-r_h)^2$ has a double zero, which signals an extremal horizon. The general system \eqref{BPS:general} evades this conclusion through the factor $(1+\zeta^2)^{-1}$ of \eqref{BPS:f}, which diverges as $\zeta\to\pm\ri$. We will show in Subsection \ref{sec:SUSYlimit} that a one-parameter family of supersymmetric non-extremal solutions indeed exists in the complex sector \eqref{eq:sectors}, in which $\zeta$ is imaginary, and ends on the Nieder--Oz solution in the zero-temperature limit. In the next section, we first construct the regular black hole solutions of the full reduced field equations \eqref{eq:E:reduced}, of which these supersymmetric solutions are a special case.

\section{The non-extremal black hole}\label{sec:BH}
%
In this section we construct a three-parameter family of static non-extremal black holes with the $SU(2)$ twist and a $U(1)$ electric charge, using the ansatz \eqref{eq:ansatz}--\eqref{eq:twist}. In the complex sector, this family contains a one-parameter subfamily of supersymmetric non-extremal solutions, which is labeled by the temperature and reduces in the limit $T\to0$ to the extremal Nieder--Oz solution reviewed in Subsection \ref{sec:NO}. In Subsections \ref{sec:IR} and \ref{sec:UV}, we analyze the near-horizon and asymptotic expansions, respectively, of solutions to the reduced field equations \eqref{eq:E:reduced}, and carefully distinguish the conditions imposed by regularity from those that follow from the field equations alone. In Subsection \ref{sec:numerics}, we solve the reduced field equations \eqref{eq:E:reduced} numerically and obtain the solutions that interpolate between the two expansions. Finally, in Subsection \ref{sec:SUSYlimit}, we determine the conditions under which a member of the family is supersymmetric and construct the supersymmetric solutions numerically.

\subsection{IR analysis}\label{sec:IR}
%
In this subsection, we analyze the near-horizon solution of the reduced field equations \eqref{eq:E:reduced} and show that horizon regularity reduces the number of independent parameters of the generic local solutions discussed in Subsection \ref{sec:ansatz} from six to four. We then present the regular near-horizon expansion order by order in terms of these four independent parameters, and explain why the physical temperature cannot be read off from this expansion alone.

\medskip

\noindent\textbf{Near-horizon expansion.} For the metric ansatz \eqref{eq:ansatz} in the IR frame, a non-extremal horizon is located at a simple zero of $e^{2\tilde{f}}$, whose position we denote by $\tilde{r}=\tilde{r}_h$.\footnote{Since the near-horizon analysis itself cannot determine the residual transformation \eqref{residual} that brings a solution to the canonically normalized UV frame discussed in Subsection \ref{sec:UV}, we distinguish the two frames in notation: the coordinates, radial functions, and expansion coefficients of the near-horizon (IR) frame carry tildes as $(\tilde{t},\tilde{r})$ and $\{\tilde{f},\tilde{g},\tilde{\varphi},\tilde{w},\tilde{\alpha}\}$, while those without tildes refer to the canonically normalized UV frame.} Around the horizon, the general solution of the reduced field equations \eqref{eq:E:reduced} admits the expansion
\begin{align}\label{eq:IRansatz}
   &e^{2\tilde{f}(\tilde{r})}=\sum_{k=1}^{\infty}\tilde{f}_{k}\,(\tilde{r}-\tilde{r}_h)^k\,,\quad
   e^{2\tilde{g}(\tilde{r})}=\sum_{k=0}^{\infty}\tilde{g}_{k}\,(\tilde{r}-\tilde{r}_h)^k\,,\quad
   \tilde{\alpha}(\tilde{r})=\sum_{k=0}^{\infty}\tilde{\alpha}_k\,(\tilde{r}-\tilde{r}_h)^k\,,\nn\\
   &\tilde{\varphi}(\tilde{r})= \tilde{\varsigma}\log(\tilde{r}-\tilde{r}_h)+\sum_{k=0}^{\infty}\tilde{\varphi}_k\,(\tilde{r}-\tilde{r}_h)^k\,,\quad 
   \tilde{w}(\tilde{r})=\tilde{\varpi}\log(\tilde{r}-\tilde{r}_h)+\sum_{k=0}^{\infty}\tilde{w}_k\,(\tilde{r}-\tilde{r}_h)^k\,,
\end{align}
with $\tilde{f}_1>0$ and $\tilde{g}_0>0$, where the logarithmic terms are given to linear order with the coefficients $\{ \tilde{\varsigma},\tilde{\varpi}\}$. The expansion \eqref{eq:IRansatz} involves nine free parameters, $\{\tilde{r}_h;\tilde{f}_1,\allowbreak\tilde{g}_0,\allowbreak\tilde{\varphi}_0,\allowbreak\tilde{w}_0,\allowbreak\tilde{\alpha}_0,\allowbreak\tilde{\alpha}_1;\allowbreak \tilde{\varsigma},\allowbreak\tilde{\varpi}\}$, in agreement with the nine integration constants of the generic local solutions counted in Subsection \ref{sec:ansatz} before removing the residual coordinate and gauge freedom. All the higher-order coefficients are determined recursively by the field equations. 

\medskip

\noindent\textbf{Perturbative analysis, regularity, and IR data.}  The logarithmic modes originate from the second-order equations \eqref{eq:Ephi} and \eqref{eq:EA} for $\tilde{\varphi}$ and $\tilde{w}$, which have a regular singular point at the horizon and reduce there to
\begin{align}\label{IR:reg:constraint:1}
    \big((\tilde{r}-\tilde{r}_h)\,\tilde{\varphi}'\big)'\simeq\text{finite}\,,\qquad
    \big((\tilde{r}-\tilde{r}_h)\,\tilde{w}'\big)'\simeq\text{finite}\,.
\end{align}
These modes are, however, incompatible with a regular horizon. Indeed, substituting the expansion \eqref{eq:IRansatz} into the Einstein equation \eqref{eq:Einstein}, we find that the Ricci tensor behaves near the horizon as
\begin{align}\label{IR:scalar:div}
    R^{\tilde{t}}{}_{\tilde{t}}\simeq-\frac{\tilde{f}_1}{\tilde{r}-\tilde{r}_h}\,\frac{2\,e^{2\tilde{\varphi}_0}}{\gb^2\,\tilde{g}_0}\,\tilde{\varpi}^2\,,\qquad
    R^{\tilde{r}}{}_{\tilde{r}}\simeq\frac{\tilde{f}_1}{\tilde{r}-\tilde{r}_h}\,\Big[3\,\tilde{\varsigma}^2+\frac{4\,e^{2\tilde{\varphi}_0}}{\gb^2\,\tilde{g}_0}\,\tilde{\varpi}^2\Big]\,,
\end{align}
to quadratic order in the logarithmic coefficients $(\tilde{\varsigma},\tilde{\varpi})$. These eigenvalues of the Ricci tensor $R^{\hat\mu}{}_{\hat\nu}$ diverge at the horizon, which signals a curvature singularity, unless $\tilde{\varsigma}=\tilde{\varpi}=0$.  Regularity of the horizon therefore requires 
\begin{align}\label{IR:reg:constraint:2}
     \tilde{\varsigma}=0\,,\qquad \tilde{\varpi}=0\,,
\end{align}
upon which \eqref{eq:IRansatz} reduces to Taylor expansions with seven free parameters and $\{e^{2\tilde{g}},\tilde{\varphi},\tilde{w}\}$ remain finite at the horizon.

Regularity of the $U(1)$ gauge field at the horizon removes one more parameter. To see this explicitly, note that the Killing vector $\partial_{\tilde{t}}$ vanishes on the bifurcation surface of the horizon, which in Euclidean signature is the tip of the cigar where the thermal circle shrinks. The one-form $d\tilde{t}$ is therefore singular there, so $a=\tilde{\alpha}\,d\tilde{t}$ is regular only if its coefficient vanishes at the horizon as \cite{Cabo-Bizet:2018ehj,Cassani:2019mms}
\begin{align}\label{IR:reg:constraint:3}
    \tilde{\alpha}_0=\tilde{\alpha}(\tilde{r}_h)=0\,.
\end{align}
The condition \eqref{IR:reg:constraint:3} fixes the additive constant of $\tilde{\alpha}$, which was pure gauge for the local solutions of Subsection \ref{sec:ansatz}. The regularity conditions \eqref{IR:reg:constraint:2} and \eqref{IR:reg:constraint:3} together thus reduce the nine local integration constants to six, $\{\tilde{r}_h;\tilde{f}_1,\tilde{g}_0,\tilde{\varphi}_0,\tilde{w}_0,\tilde{\alpha}_1\}$.

Two of these six parameters are further removed by the residual coordinate freedom \eqref{residual}, applied to the IR coordinates as $\tilde{r}^\sharp=\lambda\tilde{r}+c$ and $\tilde{t}^\sharp=\lambda^{-1}\tilde{t}$, under which the regular expansion keeps its form with the parameters transforming as
\begin{align}\label{IR:residual}
    \tilde{r}_h^\sharp=\lambda\,\tilde{r}_h+c\,,\qquad \tilde{f}_1^\sharp=\lambda\,\tilde{f}_1\,,\qquad \big\{\tilde{g}_0^\sharp,\,\tilde{\varphi}_0^\sharp,\,\tilde{w}_0^\sharp,\,\tilde{\alpha}_1^\sharp\big\}=\big\{\tilde{g}_0,\,\tilde{\varphi}_0,\,\tilde{w}_0,\,\tilde{\alpha}_1\big\}\,.
\end{align}
The radial shift $c$ and the rescaling $\lambda$ can thus be used to assign arbitrary values to $\tilde{r}_h^\sharp$ and $\tilde{f}_1^\sharp$, respectively, and the regular near-horizon solutions are characterized by the four invariant parameters
\begin{equation}\label{eq:IRdata}
    \{ \tilde{g}_0,\, \tilde{\varphi}_0,\,\tilde{w}_0,\,\tilde{\alpha}_1\}_{\rm IR}\,,
\end{equation}
namely the values of $e^{2\tilde{g}}$, $\tilde{\varphi}$, $\tilde{w}$, and the electric field $\tilde{\alpha}_1=\fa_{\hat{r}\hat{t}}$ at the horizon. This is two fewer than the six parameters of the generic local solutions discussed in Subsection \ref{sec:ansatz}, due to the regularity conditions \eqref{IR:reg:constraint:2}.  We refer to the parameters in \eqref{eq:IRdata} as the IR data, which encode the physical quantities of the corresponding non-extremal solution with a horizon: for instance, we can express the electric charge in terms of the IR data as
\begin{align}\label{eq:q:IR}
    q=\tilde{g}_0^{3/2}\,e^{-4\tilde{\varphi}_0}\,\tilde{\alpha}_1+\frac{6}{\gb^2}\Big(\tilde{w}_0+\frac{\tilde{w}_0^3}{3}\Big)
\end{align}
by evaluating the radially conserved charge \eqref{eq:q} at the horizon using the near-horizon expansion \eqref{eq:IRansatz}.

The higher-order coefficients of the regular near-horizon expansion are determined recursively by the field equations \eqref{eq:E:reduced} in terms of $\{\tilde{f}_1,\tilde{g}_0,\tilde{\varphi}_0,\tilde{w}_0,\tilde{\alpha}_1\}$. At the first subleading order, we find
\begin{equation}\label{eq:IRfirst}
\begin{aligned}
    \tilde{f}_2&=\frac{3}{\tilde{g}_0}+\frac{5(1+\tilde{w}_0^2)^2e^{2\tilde{\varphi}_0}}{\tilde{g}_0^2\gb^2}-\frac{\gb^2}{12}e^{-2\tilde{\varphi}_0}\big(1+2e^{3\tilde{\varphi}_0}\big)+\frac73\,e^{-4\tilde{\varphi}_0}\tilde{\alpha}_1^2\,,\\
    \tilde{g}_1&=\frac{1}{3\tilde{f}_1}\Big[-12-\frac{12(1+\tilde{w}_0^2)^2e^{2\tilde{\varphi}_0}}{\tilde{g}_0\gb^2}+\tilde{g}_0\gb^2\big(e^{-2\tilde{\varphi}_0}+2e^{\tilde{\varphi}_0}\big)-4\,\tilde{g}_0\,e^{-4\tilde{\varphi}_0}\tilde{\alpha}_1^2\Big]\,,\\
    \tilde{\varphi}_1&=\frac{1}{6\tilde{f}_1\tilde{g}_0^2\gb^2}\Big[12(1+\tilde{w}_0^2)^2e^{2\tilde{\varphi}_0}+\tilde{g}_0^2\gb^4\big(e^{-2\tilde{\varphi}_0}-e^{\tilde{\varphi}_0}\big)+8\,\tilde{g}_0^2\gb^2\,e^{-4\tilde{\varphi}_0}\tilde{\alpha}_1^2\Big]\,,\\
    \tilde{w}_1&=\frac{2(1+\tilde{w}_0^2)}{\tilde{f}_1}\Big[\frac{\tilde{w}_0}{\tilde{g}_0}-\frac{e^{-2\tilde{\varphi}_0}\tilde{\alpha}_1}{\sqrt{\tilde{g}_0}}\Big]\,,\qquad
    \tilde{\alpha}_2=\tilde{\alpha}_1\Big(2\tilde{\varphi}_1-\frac{3\tilde{g}_1}{4\tilde{g}_0}\Big)-\frac{3\,(1+\tilde{w}_0^2)\,e^{4\tilde{\varphi}_0}}{\gb^2\,\tilde{g}_0^{3/2}}\,\tilde{w}_1\,,
\end{aligned}
\end{equation}
where $\tilde{g}_1$ is fixed by the constraint \eqref{constraint:first-order} evaluated at the horizon, while $\tilde{\varphi}_1$, $\tilde{w}_1$, $\tilde{f}_2$, and $\tilde{\alpha}_2$ follow from \eqref{eq:Ephi}, \eqref{eq:EA}, \eqref{eq:Ett}, and \eqref{eq:Ea}, respectively. The next-order coefficients are given in Appendix \ref{app:expansions:IR}.

\medskip

\noindent\textbf{Temperature.} We close this subsection by emphasizing that the physical temperature of the black hole cannot be read off directly from the period of the Euclidean time coordinate used in the near-horizon expansion \cite{Hartnoll:2008kx,Bobev:2020pjk}. After the Wick rotation $\tilde{t}=-\ri\tilde{\tau}$, as in \eqref{Wick:rot}, the Euclidean geometry is free of a conical singularity at $\tilde{r}=\tilde{r}_h$ only if $\tilde{\tau}$ is identified as $\tilde{\tau}\sim\tilde{\tau}+\tb$ with the period
\begin{align}
     \tb=\frac{4\pi}{\tilde{f}_1}\,. \label{IR:f1}
\end{align}
Notably, this period depends on the normalization of the time coordinate, which the near-horizon analysis leaves arbitrary: by the residual rescaling \eqref{IR:residual}, it transforms as $\tb^\sharp=\lambda^{-1}\tb$ and can thus take any value. The physical inverse temperature $\beta$ is instead the period of the Euclidean time coordinate in the canonically normalized UV frame of Subsection \ref{sec:UV}. It is therefore determined only after the near-horizon expansion is connected to the asymptotic region, which fixes the rescaling that relates the two time coordinates. The boundary value of $\tilde{\alpha}$ likewise depends on the normalization of the time coordinate and transforms as $\tilde{\alpha}^\sharp(\infty)=\lambda\,\tilde{\alpha}(\infty)$ under \eqref{residual:each}.

\subsection{UV analysis}\label{sec:UV}

\noindent\textbf{Asymptotic expansion.} Having determined the regular near-horizon expansion in Subsection \ref{sec:IR}, we now turn to the asymptotic region $r\to \infty$. To construct the asymptotic solution systematically, we use the residual affine coordinate transformations \eqref{residual} to normalize the leading coefficient of $e^{2g}$ to unity and eliminate the term linear in $r$. In these canonically normalized UV coordinates $(t,r)$, we consider the following general large $r$ expansion
\begin{align}\label{eq:UVansatz}
    e^{2f(r)}&=k_0^2r^2+u_0+\frac{q_{f2}\log^2r+p_{f2}\log r+m_{f2}}{r^2}+\frac{1}{r^4}\sum_{k=0}^{3}\mathfrak{p}_k\log^kr+\mO\left(\frac{\log^4r}{r^6}\right)\,,\nn\\
    e^{2g(r)}&=r^2+v_0+\frac{q_{g2}\log^2r+p_{g2}\log r+m_{g2}}{r^2}+\frac{1}{r^4}\sum_{k=0}^{3}\mathfrak{q}_k\log^kr+\mO\left(\frac{\log^4r}{r^6}\right)\,,\nn\\
    \varphi(r)&=\frac{a_1\log r+b_1}{r^2}+\frac{a_2\log^2r+b_2\log r+c_2}{r^4}+\frac{1}{r^6}\sum_{k=0}^{3}\mathfrak{r}_k\log^kr+\mO\left(\frac{\log^4r}{r^8}\right)\,,\\
    w(r)&=w_0+\frac{p_{w2}\log r+w_2}{r^2}+\frac{q_{w4}\log^2 r+p_{w4}\log r+m_{w4}}{r^4}\nn\\
    &\kern2em~~+\frac{q_{w6}\log^2r+p_{w6}\log r+m_{w6}}{r^6}+\mathcal{O}\bigg(\frac{\log^3r}{r^8}\bigg)\,,\nn\\
    \alpha(r)&=\mu+\frac{m_{\alpha2}}{r^2}+\frac{p_{\alpha4}\log r+m_{\alpha4}}{r^4}+\frac{q_{\alpha6}\log^2r+p_{\alpha6}\log r+m_{\alpha6}}{r^6}+\mathcal{O}\bigg(\frac{\log^3r}{r^8}\bigg)\,.\nn
\end{align}
Since the scalar saturates the BF bound \eqref{eq:scalar_mass}, its asymptotic expansion contains a logarithmic term already at leading order, while the metric and the gauge fields may also contain logarithmic terms induced by the scalar backreaction and by the magnetic components of the $SU(2)$ gauge field.\footnote{More precisely, all the logarithmic coefficients in \eqref{eq:UVcoeffs} vanish for $a_1=0$, with the exception of
\begin{equation}\label{eq:pf2}
    p_{f2}=-\frac{2}{\gb^2}-\frac{\gb^2}{72}\big(a_1^2+12a_1b_1\big) \quad\xrightarrow{a_1=0}\quad p_{f2}=-\frac{2}{\gb^2}\,,
\end{equation}
whose scalar-independent part originates from the magnetic components of the $SU(2)$ gauge field.} In the holographic interpretation, the coefficients $a_1$ and $b_1$ correspond to the source and the response, respectively, of the dimension-two scalar operator $\mathcal O_{\varphi}$ in the dual field theory \cite{Bianchi:2001kw,Klebanov:1999tb}. Similarly, the leading terms of the massless gauge fields are the sources for the $SU(2)_R$ and $U(1)_R$ currents of the dual field theory, while the coefficients of $r^{-2}$, namely $w_2$ and $m_{\alpha2}$, determine the expectation values of these currents. The source for the $SU(2)_R$ current is the boundary value of the bulk gauge field \eqref{eq:twist:A}, $A^I|_{r\to\infty}=(\hat{\omega}^I+w_0\,\hat{e}^I)/\gb$, which serves as the background $SU(2)_R$ gauge field of the dual field theory; the coefficient $w_0$ parametrizes the freedom in this source allowed by the symmetries of our ansatz.

\medskip

\noindent\textbf{Perturbative analysis, regularity, and UV data.}  We now substitute \eqref{eq:UVansatz} into the reduced field equations \eqref{eq:E:reduced} and solve them order by order. The leading orders yield
\begin{align}\label{Uvcoeff:leading}
    k_0^2=\frac{\gb^2}{8}=\frac{1}{\ell^2}\,,\qquad u_0=-1\,,\qquad v_0=0\,,
\end{align}
so that the metric asymptotically approaches
\begin{align}
    ds^2\quad\longrightarrow\quad -\left(\frac{r^2}{\ell^2}-1\right)dt^2+\left(\frac{r^2}{\ell^2}-1\right)^{-1}dr^2+r^2 ds^2(H^3)\,,\label{UV:met}
\end{align}
which is the AdS$_5$ metric in hyperbolic slicing; upon taking the compact quotient $M_3=H^3/\Gamma$, its conformal boundary has topology $\mathbb{R}_t\times M_3$.

On the other hand, the leading orders leave $w_0$ undetermined. As discussed in Subsection \ref{sec:NO}, $w_0$ parametrizes a deformation of the background $SU(2)_R$ gauge field away from the connection required by the topological twist. To implement the twist condition \eqref{eq:twistcondition} at the conformal boundary, we require the boundary value of the $SU(2)_R$ gauge field to coincide with the spin connection of $M_3$. Given the ansatz \eqref{eq:twist:A}, this leads to the following boundary condition and the corresponding implicit constraint on the IR data \eqref{eq:IRdata},
\begin{align}\label{UV:twist}
    w_0=0\quad\longrightarrow\quad w_0(\tilde{g}_0,\, \tilde{\varphi}_0,\,\tilde{w}_0,\,\tilde{\alpha}_1)=0\,,
\end{align}
which we impose throughout the paper. The boundary condition \eqref{UV:twist} generically reduces the number of independent IR parameters \eqref{eq:IRdata} from four to three.

At subsequent orders, the remaining coefficients are expressed in terms of $a_1$, $b_1$, $m_{f2}$, $w_2$, and the electric charge $q$ of \eqref{eq:q} as
\begin{equation}\label{eq:UVcoeffs}
\begin{aligned}
    q_{f2}&=-\frac{a_1^2\gb^2}{12}\,,&\qquad p_{f2}&=-\frac{144+a_1^2\gb^4+12a_1b_1\gb^4}{72\,\gb^2}\,,\\
    q_{g2}&=-\frac{2a_1^2}{3}\,,& p_{g2}&=-\frac{a_1(a_1+12b_1)}{9}\,,\qquad m_{g2}=-\frac{13a_1^2+12a_1b_1+72b_1^2}{108}\,,\\
    a_2&=\frac{a_1^2}{2}\,,& b_2&=a_1(a_1+b_1)\,,\qquad c_2=\frac{3a_1^2}{4}+\frac{b_1^2}{2}+a_1\Big(b_1-\frac{4}{\gb^2}\Big)+\frac{4}{\gb^4}\,,\\
    p_{w2}&=q_{w4}=0\,,& p_{w4}&=-a_1w_2\,,\qquad m_{w4}=-\frac{(a_1+4b_1)\,\gb^2\,w_2+8q-24w_2}{4\,\gb^2}\,,\\
    m_{\alpha2}&=-\frac{q}{2}\,,& p_{\alpha4}&=-a_1q\,,\qquad m_{\alpha4}=-\frac{(a_1+4b_1)\,\gb^2\,q-6w_2}{4\,\gb^2}\,.
\end{aligned}
\end{equation}
The higher-order coefficients, $\{\mathfrak{p}_k,\mathfrak{q}_k,\mathfrak{r}_k\}$ of the metric functions and of the scalar field and $\{q_{w6},p_{w6},m_{w6}\,;\,q_{\alpha6},p_{\alpha6},m_{\alpha6}\}$ of the gauge fields, are determined recursively and presented in Appendix \ref{app:expansions:UV}. 

The asymptotic solution with the twist \eqref{UV:twist} is thus characterized by six independent parameters, which we refer to as the UV data:
\begin{equation}\label{eq:UVdata}
    \{a_1,\,b_1,\,m_{f2}\,;\,w_2,\,q\,;\,\mu\}_{\rm UV}\,.
\end{equation}
Without imposing the twist condition \eqref{UV:twist}, $w_0$ would constitute an additional independent UV parameter: the resulting seven parameters are consistent with the six parameters of the generic local solutions counted in Subsection \ref{sec:ansatz}, since the UV expansion retains the additive gauge constant $\mu$ of $\alpha$, which was excluded from that counting.

The UV data \eqref{eq:UVdata} characterize local asymptotic solutions, but not every choice leads to a regular black hole. As discussed in Subsection \ref{sec:IR}, horizon regularity requires the coefficients $ \tilde{\varsigma}$ and $\tilde{\varpi}$ of the logarithmic modes in the near-horizon expansion \eqref{eq:IRansatz} to vanish, as in \eqref{IR:reg:constraint:2}, and the potential $\alpha$ to vanish at the horizon, as in \eqref{IR:reg:constraint:3}. These regularity requirements translate into the following constraints on the UV data:
\begin{align}\label{IR:reg:constraint:UV}
     \tilde{\varsigma}(a_1,b_1,m_{f2},w_2,q)=0\,,\qquad \tilde{\varpi}(a_1,b_1,m_{f2},w_2,q)=0\,,\qquad \mu=\Phi\equiv\alpha(\infty)-\alpha(r_h)\,.
\end{align}
The first two constraints can be implemented through numerical integration. The third fixes the additive constant of $\alpha$, which is left undetermined by the field equations since they involve $\alpha$ only through $\alpha'$. Since $\mu=\alpha(\infty)$ by definition, it is equivalent to the regularity condition $\alpha(r_h)=0$ in \eqref{IR:reg:constraint:3}, and it identifies $\mu$ with the gauge-invariant electric potential difference $\Phi$ between the boundary and the horizon, which is determined by the other UV data $(a_1,b_1,m_{f2},w_2,q)$. The constraints \eqref{IR:reg:constraint:UV} generically reduce the number of independent UV parameters from six to three. This agrees with the counting of the IR parameters \eqref{eq:IRdata} subject to the twist boundary condition \eqref{UV:twist}.

\medskip

\noindent\textbf{Physical parameters of the black holes.} The near-horizon and asymptotic expansions are formulated in the IR coordinates $(\tilde{t},\tilde{r})$ and in the UV coordinates $(t,r)$, respectively, which are related by a residual affine transformation \eqref{residual}. We now use this relation to identify the physical temperature and chemical potential, and then choose the parameters labeling the family of regular black holes.

The Euclidean time period $\tb$, fixed by horizon regularity in \eqref{IR:f1}, is defined with respect to the IR coordinates used in the near-horizon expansion \eqref{eq:IRansatz}. To identify the physical inverse temperature, we express the IR coordinates $(\tilde{t},\tilde{r})$ in terms of the canonically normalized UV coordinates $(t,r)$, consistent with the asymptotic behavior \eqref{UV:met}, through the affine transformation \eqref{residual} as
\begin{align}
    (\tilde{t},\tilde{r})=\big(t^\sharp,r^\sharp\big)\Big|_{(\lambda,c)=(\lambda_{\rm UV},c_{\rm UV})}=(\lambda_{\rm UV}^{-1}t,\lambda_{\rm UV}r+c_{\rm UV})\,.\label{IR:UV}
\end{align}
Unlike the arbitrary parameters $(\lambda,c)$ in \eqref{residual}, the values $(\lambda_{\rm UV},c_{\rm UV})$ are fixed by the canonical normalization of the UV coordinates once the IR coordinates are chosen. By \eqref{residual:each}, the radial functions in the two coordinate systems are related as $e^{2\tilde{f}(\tilde{r})}=\lambda_{\rm UV}^2e^{2f(r)}$, $\tilde{\alpha}(\tilde{r})=\lambda_{\rm UV}\,\alpha(r)$, and $\{\tilde{g},\tilde{\varphi},\tilde{w}\}(\tilde{r})=\{g,\varphi,w\}(r)$. The physical Hawking temperature is then given by
\begin{align}
    T=\frac{1}{\beta}=\frac{1}{\lambda_{\rm UV}\tb}=\frac{\tilde{f}_1}{4\pi\lambda_{\rm UV}}=\frac{f_1}{4\pi}\,,\label{temp:phy}
\end{align}
where $f_1$ denotes the counterpart of $\tilde{f}_1$ in the near-horizon expansion \eqref{eq:IRansatz} carried out in the UV coordinates $(t,r)$, and the last two equalities follow from \eqref{IR:f1} applied in the IR and in the UV coordinates, respectively. In the holographic dictionary, $\beta$ is identified with the physical inverse temperature of the dual field theory, as it is measured with respect to the canonically normalized boundary time coordinate.

The same transformation \eqref{IR:UV} also relates the boundary values of the electric potential in the two coordinate systems. With $\tilde{\mu}\equiv\tilde{\alpha}(\infty)$ in the IR coordinates, where $\tilde{\alpha}(\tilde{r}_h)=0$, the chemical potential is
\begin{align}
    \Phi=\mu=\frac{\tilde{\mu}}{\lambda_{\rm UV}}\qquad\Longrightarrow\qquad \beta\,\Phi=\tb\,\tilde{\mu}\,.\label{Phi:phy}
\end{align}
Although the Euclidean time period and the boundary value of the electric potential individually depend on the choice of coordinates, their product $\beta\Phi$, which determines the holonomy of the $U(1)$ gauge field around the thermal circle at the boundary, is invariant under \eqref{IR:UV}.

The IR and UV parameter counting above suggests the existence of a three-parameter family of regular black holes satisfying the twist condition \eqref{UV:twist}. Having identified the temperature \eqref{temp:phy} and the chemical potential \eqref{Phi:phy}, we can label this family by the physically motivated parameters
\begin{equation}\label{eq:family}
    \{T,\,\Phi,\,a_1\}\,,
\end{equation}
where $\Phi$ and $a_1$ are the two sources that can be dialed in the dual field theory on $S^1_\beta\times M_3$, namely the chemical potential for the $U(1)_R$ symmetry and the source of $\mO_\varphi$. In the next subsection, we confirm this expectation by numerically constructing the regular black holes labeled by \eqref{eq:family}, connecting the IR and UV expansions. We defer a further discussion of the parametrization \eqref{eq:family} to Subsection \ref{sec:first law}.

\subsection{The numerical flow}
\label{sec:numerics}
%
The IR and UV analyses of Subsections~\ref{sec:IR} and~\ref{sec:UV} determine the solutions only locally, near the horizon and near the conformal boundary, respectively. Each expansion is a formal series specified by its own set of free coefficients, and neither tells us whether a given regular horizon actually evolves into an asymptotically AdS$_5$ geometry, nor which asymptotic data it produces: for instance, a solution that is regular at the horizon may still become singular at finite radius before reaching the boundary. Establishing the existence of globally smooth solutions, and determining the map between the horizon data and the asymptotic data, therefore requires solving the full nonlinear problem. We do so by solving the reduced field equations \eqref{eq:E:reduced} numerically for $\{\tilde{f},\tilde{g},\tilde{\varphi},\tilde{w},\tilde{\alpha}\}$ with the initial conditions imposed near the regular horizon, and matching the result to the UV expansion. Throughout the numerical analysis we take the following setup.
\begin{itemize}
	\item We set the AdS$_5$ radius to $\ell=1$ (or $\bar g=2\sqrt2$, $g_1=2$).

	\item The numerical integration is carried out in the IR coordinates $(\tilde{t},\tilde{r})$ of Subsection \ref{sec:IR}, which are related to the canonically normalized UV coordinates $(t,r)$ by \eqref{IR:UV} with $(\lambda_{\rm UV},c_{\rm UV})$ a priori unknown.

	\item We use the residual coordinate freedom \eqref{residual} to place the horizon at $\tilde{r}_h=0$ and to fix the period of Euclidean time in the IR frame to $\tilde\beta=4\pi$, or equivalently $\tilde{f}_1=1$ according to \eqref{IR:f1}. Recall that this is a gauge choice: the physical temperature is determined by \eqref{temp:phy} only after the solution has been brought to the canonical UV normalization, determining $\lambda_{\rm UV}$.

	\item We perform the numerical analysis separately in the two sectors \eqref{eq:sectors}, with real $\{\tilde{f},\tilde{g},\tilde{\varphi}\}$ and $(\tilde{\alpha},\tilde{w})=\jj\,(\text{real functions})$ for $\jj=1$ or $\jj=\ri$. 
\end{itemize}

\medskip

\noindent\textbf{Numerical integration from the horizon.} In the setup described above, the regular near-horizon expansion \eqref{eq:IRansatz} reads
\begin{align}
	e^{2\tilde{f}}&=\,\tilde{r}+\sum_{k=2}^\infty \tilde{f}_k\,\tilde{r}^k\,,&
	e^{2\tilde{g}}&=\sum_{k=0}^\infty \tilde{g}_k\,\tilde{r}^k\,,&
	\tilde{\varphi}&=\sum_{k=0}^\infty \tilde{\varphi}_k\,\tilde{r}^k \,,\nn\\
    \tilde{w}&=\sum_{k=0}^\infty \tilde{w}_k\,\tilde{r}^k \,,&
	\tilde{\alpha}&=\sum_{k=1}^\infty \tilde{\alpha}_k\,\tilde{r}^k \,,&&\label{eq:IRansatz:num}
\end{align}
which is specified by the four IR parameters $\{\tilde{g}_0,\tilde{\varphi}_0,\tilde{w}_0,\tilde{\alpha}_1\}$. The UV twist condition \eqref{UV:twist} imposes an additional constraint on these parameters since a generic asymptotically AdS$_5$ solution has a non-zero boundary value $w_0$, as discussed in Subsection~\ref{sec:UV}. We therefore take $\{\tilde{g}_0,\tilde{\varphi}_0,\tilde{\alpha}_1\}$ as the free IR parameters and fix $\tilde{w}_0$ by shooting, as follows. For each choice of the four IR parameters, the initial conditions, namely the values of the radial functions and their first derivatives at $\tilde{r}=10^{-8}$, are obtained from the expansions \eqref{eq:IRansatz:num} truncated at eighth order beyond the leading terms, so that the neglected terms are formally of relative order $10^{-72}$.  Given these initial conditions, we numerically solve the reduced equations \eqref{eq:Ett}, \eqref{eq:Eaa}, \eqref{eq:Ephi}, and \eqref{eq:EA}, using the conserved charge \eqref{eq:q}, which integrates \eqref{eq:Ea}, to express $\tilde{\alpha}'$ in terms of the other radial functions; the remaining equation \eqref{eq:Err} is not imposed during the integration and is instead verified a posteriori through the constraint \eqref{constraint:first-order}, as described below. The numerical integration is performed with \texttt{Mathematica}'s built-in \texttt{NDSolve} at \texttt{WorkingPrecision} $\to60$, up to the radius at which $e^{\tilde{g}}=10^{4}$. Finally, matching the resulting solution to the UV expansion of Subsection~\ref{sec:UV} at this radius yields the boundary value $w_0$ as a function of $\tilde{w}_0$ at fixed $\{\tilde{g}_0,\tilde{\varphi}_0,\tilde{\alpha}_1\}$, and we determine $\tilde{w}_0$ as the root of $w_0(\tilde{w}_0)=0$ by a quasi-Newton iteration, each step of which requires one integration.

\begin{figure}
    \centering
    \includegraphics[width=0.9\linewidth]{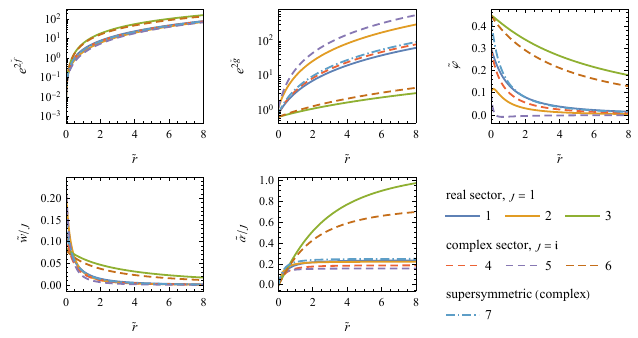}
    \caption{Representative numerical profiles of $e^{2\tilde{f}}$, $e^{2\tilde{g}}$, $\tilde{\varphi}$, $\tilde{w}/\jj$, and $\tilde{\alpha}/\jj$ along the radial flow, for the solutions of Table \ref{tab:shooting}: real sector (solid), complex sector (dashed), and the supersymmetric solution (dash-dotted), numbered according to the row order in Table \ref{tab:shooting}. The metric functions $e^{2\tilde{f}}$ and $e^{2\tilde{g}}$ are shown on a logarithmic scale.}
\label{fig:IRshooting}
\end{figure}

For a significant range of horizon data $\{\tilde{g}_0,\tilde{\varphi}_0,\tilde{\alpha}_1\}$ in both sectors of \eqref{eq:sectors}, we find smooth solutions of the reduced field equations \eqref{eq:E:reduced} whose radial profiles follow the expected locally AdS$_5$ geometry in the asymptotic regime. As shown in Figure~\ref{fig:IRshooting}, the metric functions approach their asymptotic AdS$_5$ behavior, the scalar field and $\tilde{w}$ decay toward zero, and $\tilde{\alpha}$ approaches the constant $\tilde{\mu}$. The profiles vary with the horizon data, whose values for seven representative solutions are listed in Table \ref{tab:shooting}: three in the real sector, three in the complex sector, and one supersymmetric solution, which will be discussed in Subsection \ref{sec:SUSYlimit}.
\begin{table}[t]
\centering
\renewcommand{\arraystretch}{1.1}
\resizebox{\textwidth}{!}{%
\begin{tabular}{|c|c||c|c|c||c||c|c|c|c|c|c|c|c|c|}
\hline
Color & $\jj$ & $\tilde{g}_0$ & $\tilde{\varphi}_0$ & $\tilde{\alpha}_1/\jj$ & $\tilde{w}_0/\jj$ & $T$ & $\lambda_{\mathrm{UV}}$ & $c_{\rm UV}$ & $a_1$ & $b_1$ & $m_{f2}$ & $\Phi/\jj$ & $q/\jj$ & $w_2/\jj$ \\
\hline
\swatch{sol1} & $1$ & 0.80 & 0.30 & 0.50 & 0.12936 & 0.07028 & 1.1323 & $-1.0581$ & 0.3978 & 0.1358 & 0.02229 & 0.2078 & 0.2053 & 0.1142 \\
\hline
\swatch{sol2} & $1$ & 1.20 & 0.10 & 0.75 & 0.21901 & 0.1618 & 0.4917 & $-0.5468$ & 0.4908 & $-0.02294$ & $-0.5135$ & 0.4523 & 0.8278 & 0.3179 \\
\hline
\swatch{sol3} & $1$ & 0.65 & 0.45 & 0.30 & 0.08560 & 0.009115 & 8.7306 & $-7.6954$ & 0.5344 & 0.1195 & 0.06405 & 0.1319 & 0.09035 & 0.06112 \\
\hline\hline
\swatch{sol4} & $\ri$ & 0.80 & 0.30 & 0.50 & 0.12132 & 0.08007 & 0.9938 & $-0.9200$ & 0.2702 & 0.1662 & 0.07223 & 0.1894 & 0.1983 & 0.1034 \\
\hline
\swatch{sol5} & $\ri$ & 1.20 & 0.10 & 1.00 & 0.23572 & 0.2254 & 0.3530 & $-0.3875$ & $-0.1195$ & 0.04137 & 0.07264 & 0.4462 & 1.0547 & 0.3080 \\
\hline
\swatch{sol6} & $\ri$ & 0.65 & 0.45 & 0.30 & 0.08161 & 0.01253 & 6.3500 & $-5.5488$ & 0.4557 & 0.1501 & 0.07605 & 0.1223 & 0.08706 & 0.05651 \\
\hline\hline
\swatch{sol7} & $\ri$ & 0.80 & 0.44192 & 0.85115 & 0.14987 & 0.08702 & 0.9145 & $-0.8812$ & 0.5000 & 0.1475 & 0.06096 & 0.2734 & 0.2155 & 0.1437 \\
\hline
\end{tabular}}
\caption{Data for the representative non-extremal solutions: the sector \eqref{eq:sectors} and the IR inputs $\{\tilde{g}_0,\tilde{\varphi}_0,\tilde{\alpha}_1\}$ (left), the horizon value $\tilde{w}_0$ fixed by the twist condition \eqref{UV:twist} through a quasi-Newton iteration (middle), and the temperature \eqref{temp:phy}, the parameters $\{\lambda_{\rm UV},c_{\rm UV}\}$ of the transformation \eqref{IR:UV}, and the UV data \eqref{eq:UVdata} read off from the numerical flow (right). Row colors match the curves in Figure \ref{fig:IRshooting}. The last row is a supersymmetric solution, for which the IR inputs carry a single free parameter; see Subsection \ref{sec:SUSYlimit}.}
\label{tab:shooting}
\end{table}

We independently verify that the first-order constraint \eqref{constraint:first-order}, which is not imposed during the integration, is preserved along the numerical flow. We substitute the numerical solutions into \eqref{constraint:first-order} and evaluate the resulting constraint residual $\mathcal{H}$ at various radial positions. For the representative solutions in Table \ref{tab:shooting}, we find that $|\mathcal{H}|<10^{-40}$ throughout the integration range, despite the individual terms in \eqref{constraint:first-order} being of order $10$. This provides an independent consistency check of the numerical solutions we constructed.

\medskip

\noindent\textbf{Comparison with the UV expansions.}  The UV matching mentioned above proceeds as follows. The radial coordinate $\tilde{r}$ of the numerical integration is related to the canonically normalized UV radial coordinate $r$ by the affine transformation \eqref{IR:UV}, $r=(\tilde{r}-c_{\rm UV})/\lambda_{\rm UV}$, whose parameters are fixed by requiring the coefficient of the leading $r^2$ term in $e^{2g}$ to be unity and the term linear in $r$ to vanish, as in \eqref{eq:UVansatz}. In practice, we determine the seven unknowns $\{\lambda_{\rm UV},c_{\rm UV};a_1,b_1,m_{f2},\mu,w_2\}$ simultaneously by matching the UV expansion \eqref{eq:UVansatz}--\eqref{eq:UVcoeffs} at $w_0=0$, with the higher-order terms of Appendix \ref{app:expansions:UV} and further orders in $1/r^2$ (three for $\{e^{2f},e^{2g},\varphi\}$ and two for $\{w,\alpha\}$), to the numerical values of the seven quantities $\{\tilde{g},\tilde{g}',\tilde{\varphi},\tilde{\varphi}',\tilde{f}'-\tilde{g}',\tilde{w},\tilde{\alpha}\}$ at the outer end of the integration range, $r\simeq10^{4}$, taking into account the transformations of the radial functions and their derivatives under \eqref{IR:UV}; the charge $q$ entering the expansion is fixed by the IR data through \eqref{eq:q:IR}. Together with the quasi-Newton iteration for $\tilde{w}_0$ described above, which enforces the twist condition \eqref{UV:twist}, this matching yields the numerical map
\begin{align}
    \{\tilde{g}_0,\tilde{\varphi}_0,\tilde{\alpha}_1\}_{\rm IR}\,,\quad\{w_0=0\}_{\rm UV}\quad\longrightarrow\quad \{\tilde{w}_0\}_{\rm IR}\,,\quad\{\lambda_{\rm UV},c_{\rm UV};a_1,b_1,m_{f2};w_2,q;\mu\}_{\rm UV}\,. \label{num:IRUV:data}
\end{align}

\begin{figure}[t]
    \centering
    \begin{subfigure}{\linewidth}
        \centering
        \includegraphics[width=\linewidth]{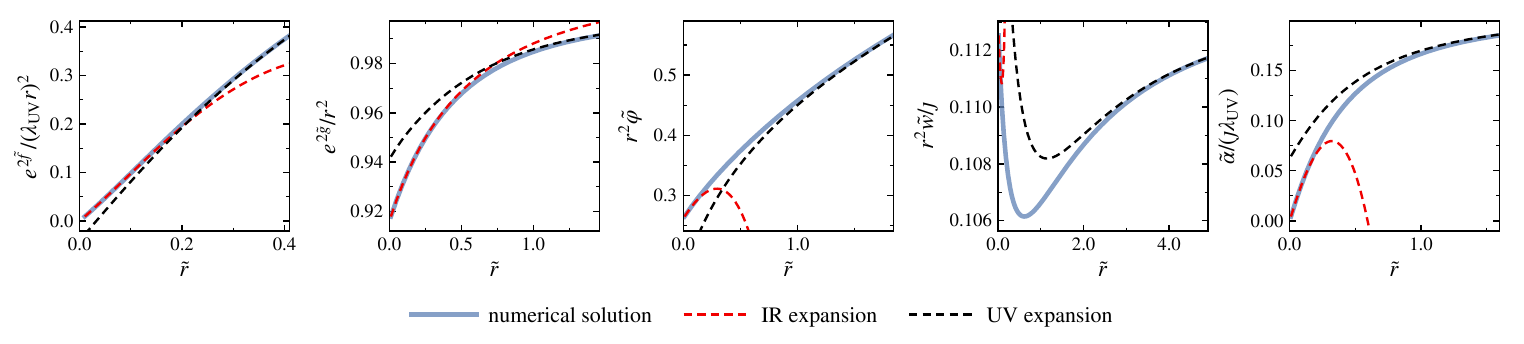}
        \caption{The $1$st entry of Table~\ref{tab:shooting}}
        \label{fig:IRUV:1}
    \end{subfigure}
    \vspace{0.1em}
    \centering
    \begin{subfigure}{\linewidth}
        \centering
        \includegraphics[width=\linewidth]{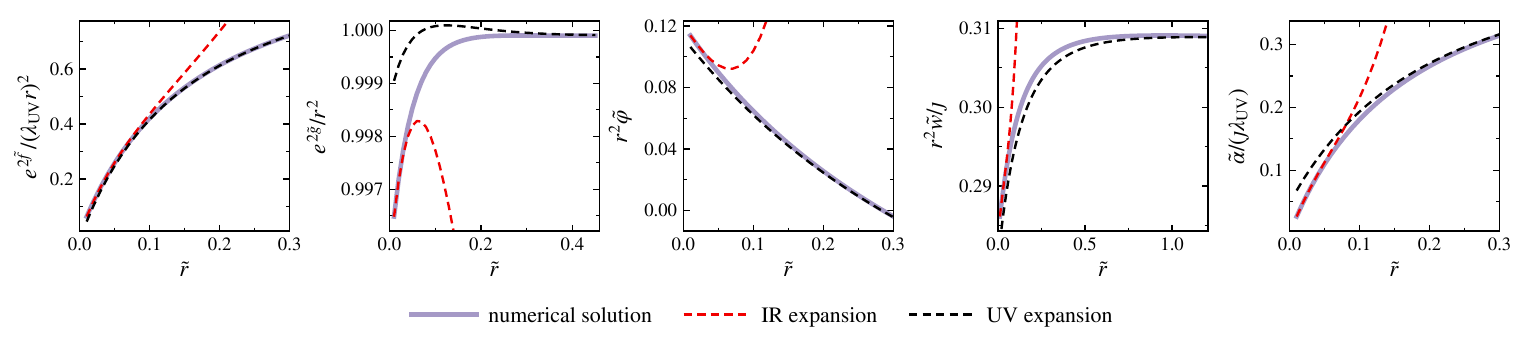}
        \caption{The $5$th entry of Table~\ref{tab:shooting}}
        \label{fig:IRUV:5}
    \end{subfigure}
\caption{Comparison of the representative numerical solutions (thick solid) with their near-horizon expansions \eqref{eq:IRansatz:num} at second order beyond the leading terms (red dashed) and with the UV asymptotic expansions \eqref{eq:UVansatz} (black dashed), truncated at the orders displayed there for $\{e^{2f},e^{2g},\varphi\}$ and at order $r^{-4}$ for $\{w,\alpha\}$. Each function is rescaled as indicated on the vertical axis, with $r=(\tilde{r}-c_{\rm UV})/\lambda_{\rm UV}$, so that it remains of order one at large $r$, and is shown on linear axes, over a radial range chosen for each function such that the radii at which the two expansions depart from the numerical solution lie around the center of the panel.}
    \label{fig:IRUV}
\end{figure}
\begin{table}[t]
	\centering
	{\scriptsize
		\renewcommand{\arraystretch}{1.1}
		\setlength{\tabcolsep}{5pt}
		\begin{tabular}{|c|c||c|c||c|c|}
			\hline
			& & \multicolumn{2}{c||}{IR expansion \eqref{eq:IRansatz:num} at $\tilde{r}=10^{-3}$} & \multicolumn{2}{c|}{UV expansion \eqref{eq:UVansatz} at $\tilde{r}=10^{3}$} \\
			\cline{3-6}
			& & numerical & rel.\ diff. & numerical & rel.\ diff. \\
			\hline
			1st & $e^{2\tilde{f}}$ & $1.003595\times10^{-3}$ & $1.1\times10^{-35}$ & $1.002116\times10^{6}$ & $1.8\times10^{-38}$ \\
			& $e^{2\tilde{g}}$ & $8.016734\times10^{-1}$ & $1.3\times10^{-34}$ & $7.816044\times10^{5}$ & $2.1\times10^{-38}$ \\
			& $\tilde{\varphi}$ & $2.997680\times10^{-1}$ & $1.1\times10^{-32}$ & $3.626409\times10^{-6}$ & $1.1\times10^{-32}$ \\
			& $\tilde{w}/\jj$ & $1.290660\times10^{-1}$ & $9.0\times10^{-33}$ & $1.461119\times10^{-7}$ & $2.6\times10^{-28}$ \\
			& $\tilde{\alpha}/\jj$ & $4.995055\times10^{-4}$ & $1.3\times10^{-33}$ & $2.352893\times10^{-1}$ & $1.1\times10^{-32}$ \\
			\hline
			5th & $e^{2\tilde{f}}$ & $9.993992\times10^{-4}$ & $1.7\times10^{-30}$ & $1.000775\times10^{6}$ & $6.3\times10^{-42}$ \\
			& $e^{2\tilde{g}}$ &  $1.206319$ & $3.1\times10^{-32}$ & $8.032072\times10^{6}$ & $6.4\times10^{-42}$ \\
			& $\tilde{\varphi}$ & $9.891974\times10^{-2}$ & $2.2\times10^{-30}$ & $-1.131000\times10^{-7}$ & $9.2\times10^{-41}$ \\
			& $\tilde{w}/\jj$ & $2.346866\times10^{-1}$ & $1.2\times10^{-32}$ & $3.834191\times10^{-8}$ & $2.4\times10^{-34}$ \\
			& $\tilde{\alpha}/\jj$ & $9.943334\times10^{-4}$ & $9.4\times10^{-30}$ & $1.574979\times10^{-1}$ & $1.1\times10^{-40}$ \\
			\hline
		\end{tabular}
	}
	\caption{The numerical solutions of Figure~\ref{fig:IRUV} (1st and 5th entries of Table~\ref{tab:shooting}) next to the analytic expansions, at one representative radius in each region. The columns ``rel.\ diff.'' give the relative difference $|\text{expansion}-\text{numerical}|/|\text{numerical}|$, where the IR expansion is truncated at twelfth order beyond the leading terms and the UV expansion includes, with all their logarithms, three further orders in $1/r^2$ for $\{e^{2f},e^{2g},\varphi\}$ and two for $\{w,\alpha\}$ beyond those displayed in \eqref{eq:UVansatz}.}
	\label{tab:expansions}
\end{table}

The IR and UV data connected by the numerical map \eqref{num:IRUV:data} are listed in Table \ref{tab:shooting} for the seven representative solutions. For these solutions, the absolute value of the boundary coefficient $w_0$ reached by the quasi-Newton iteration is below $10^{-48}$. Figure~\ref{fig:IRUV} shows that the numerical profiles match their IR and UV expansions near the horizon and at large radius, respectively. Table~\ref{tab:expansions} provides a quantitative comparison at representative radii. The relative differences, below $10^{-29}$ in the IR and $10^{-27}$ in the UV, demonstrate the numerical consistency of the solutions with both expansions. For the $1$st and $5$th solutions of Table~\ref{tab:shooting}, an independent high-precision calculation at fixed IR data shows that increasing the matching threshold in $e^{\tilde{g}}$ from $10^4$ to $3\times10^4$ changes each of the seven parameters determined by the UV matching by less than $2\times10^{-33}$.

\subsection{Supersymmetric limit}\label{sec:SUSYlimit}
%
In Subsections \ref{sec:IR}--\ref{sec:numerics}, we have constructed the regular near-horizon expansion with the IR data $\{\tilde{g}_0,\tilde{\varphi}_0,\tilde{w}_0,\tilde{\alpha}_1\}$, the asymptotic expansion with the UV data $\{a_1,b_1,m_{f2};w_2,q;\mu\}$, and the numerical flow connecting the two regimes. The resulting non-extremal black holes form the three-parameter family parametrized by the temperature $T$ and the two sources $\{\Phi,a_1\}$ as discussed around \eqref{eq:family}. We now identify the supersymmetric members of this family. The supersymmetric subfamily can be found by imposing the reduced BPS equations \eqref{BPS:general}, or equivalently by tuning the two sources at fixed temperature such that the solutions admit Killing spinors. The resulting supersymmetric solutions lie in the complex sector \eqref{eq:sectors} and form a one-parameter family parametrized by $T$. They are non-extremal for $T>0$ and reduce to the Nieder--Oz solution as $T\to0$, thereby providing a finite-temperature extension of this supersymmetric extremal solution.

\medskip

The supersymmetric members of the family \eqref{eq:family} are the regular solutions of the reduced BPS equations \eqref{BPS:general}, and at non-zero temperature they exist only in the complex sector. To establish this, we first combine \eqref{BPS:g} and \eqref{BPS:E} to obtain
\begin{align}\label{eq:zeta}
    \zeta=\frac{\sE+3 w e^{-g}}{3[e^f g'+2(\sT-\sM)]}\,.
\end{align}
The denominator is real in both sectors of \eqref{eq:sectors}, whereas $\sE$ and $w$ are real in the real sector and purely imaginary in the complex sector. Hence, wherever the denominator is non-zero, $\zeta$ is real in the former and purely imaginary in the latter. We now recall that $e^{2f}$ has a simple zero at a non-extremal horizon. Consequently, the left-hand side of \eqref{BPS:f}, $e^{f}f'=\frac12e^{-f}(e^{2f})'$, diverges at the horizon, requiring a corresponding divergence on the right-hand side. Since the combinations $\sT,\sM,\sE$ remain finite at a regular horizon, this divergence can arise only from the factors $(1-\zeta^2)/(1+\zeta^2)$ and $\zeta/(1+\zeta^2)$ there. The BPS equation \eqref{BPS:f} therefore requires $\zeta=\pm\ri$ at a regular non-extremal horizon. This condition cannot be satisfied in the real sector but is compatible with the complex sector.

To construct supersymmetric non-extremal solutions, we now restrict our attention to the complex sector. Notably, the BPS equations \eqref{BPS:general}, the regularity conditions \eqref{IR:reg:constraint:2}--\eqref{IR:reg:constraint:3}, and the twist condition \eqref{UV:twist} are invariant under the sign flip $(\zeta,w,\alpha)\to-(\zeta,w,\alpha)$. Since this symmetry relates solutions with $\zeta\to +\ri$ at the horizon to those with $\zeta\to -\ri$, it suffices to consider the former, to which we restrict from here on. Accordingly, we introduce real variables through the parametrization
\begin{equation}\label{BPSE:defs}
	(\alpha,w,\sE,\sW)=\ri\,(\hat\alpha,\hat w,\hat\sE,\hat\sW)\,,\qquad \zeta=\ri\,\tan\Big(\frac{\pi}{4}-\frac{\vartheta}{2}\Big)\,,
\end{equation}
with real $\{\hat\alpha,\hat w,\hat\sE,\hat\sW\}$ and a real angle $\vartheta(r)$. In terms of these variables with $g_1=\gb/\sqrt2$, the reduced BPS equations \eqref{BPS:general} including the algebraic relation \eqref{BPS:alpha} take the real form
\begin{subequations}\label{BPSE}
\begin{align}
	e^{f}g'&=2\,(\sT-\sM)\,\sin\vartheta\,,\label{BPSE:g}\\
	e^{f}f'\,\sin\vartheta&=2\,(\sT+\sM)+\frac23\,\hat\sE\,\cos\vartheta\,,\label{BPSE:f}\\
	e^{f}\varphi'&=\frac{g_1}{3}\big(e^{-\varphi}-e^{2\varphi}\big)+2\sM+\tan\Big(\frac{\pi}{4}-\frac{\vartheta}{2}\Big)\Big(\frac23\,\hat\sE-\hat\sW\Big)\,,\label{BPSE:phi}\\
	\hat\sE&=6\,(\sT-\sM)\,\cos\vartheta-3\,\hat w\,e^{-g}\,,\label{BPSE:E}\\
	\hat\sW\,\sin\vartheta&=\big(2\sM-g_1e^{-\varphi}\big)\cos\vartheta+2\,\hat w\,e^{-g}\,,\label{BPSE:W}\\
	e^{f}\vartheta'&=2\,(\sT+\sM)\,\cos\vartheta+\frac23\,\hat\sE-2\,\hat\sW\,\sin\vartheta\,,\label{BPSE:theta}\\
	\hat\alpha&=\hat{\mathsf{A}}-\frac12\,e^{f+2\varphi}\cot\vartheta\,,\qquad (\mathsf{A}=\ri\,\hat{\mathsf{A}})\,.\label{BPSE:alpha}
\end{align}
\end{subequations}
The Nieder--Oz solution satisfies the BPS equations with $\zeta=w=\alpha=0$ and therefore corresponds to $\vartheta=\frac{\pi}{2}$ and $\hat w=\hat\alpha=0$ at all radii. For the supersymmetric non-extremal solutions of interest, $\vartheta$ instead varies with the radial coordinate $r$, vanishing at the horizon, where $\zeta\to\ri$, and approaching $\frac{\pi}{2}$ at the boundary, where $\zeta\to0$ by \eqref{eq:zeta}. We analyze these two regions in turn before constructing the full solutions.

\medskip

\noindent\textbf{Supersymmetric horizons.} We impose the BPS equations \eqref{BPSE} on the near-horizon expansion \eqref{eq:IRansatz} with the regularity conditions \eqref{IR:reg:constraint:2}--\eqref{IR:reg:constraint:3}. For the angle $\tilde{\vartheta}$, the finiteness of the right-hand side of \eqref{BPSE:f} with $e^{\tilde{f}}\tilde{f}'=\mO( (\tilde{r}-\tilde{r}_h)^{-1/2})$ requires $\tilde{\vartheta}=\mO( (\tilde{r}-\tilde{r}_h)^{1/2})$ at the horizon. We therefore expand it as
\begin{equation}\label{IR:theta}
	\tilde{\vartheta}=\sum_{k=0}^{\infty}\tilde{\vartheta}_{2k+1}\,\tilde{\rho}^{k+1/2}\,,\qquad \tilde{\rho}\equiv\tilde{r}-\tilde{r}_h\,.
\end{equation}

At leading order, the combinations \eqref{eq:BPS:defs} reduce to their horizon values, which we denote by a subscript $0$, i.e. $\tilde{\hat\sE}=\tilde{\hat\sE}_0+\mathcal{O}(\tilde{\rho}),\, \tilde{\sT}=\tilde{\sT}_0+\mathcal{O}(\tilde{\rho}),\,\tilde{\sM}=\tilde{\sM}_0+\mathcal{O}(\tilde{\rho})$. Equations \eqref{BPSE:W} and \eqref{BPSE:E} then give two conditions on the IR data \eqref{eq:IRdata}, which determine $\tilde{w}_0$ and the electric field $\tilde{\alpha}_1$ as
\begin{equation}\label{BPS:IRdata}
\begin{aligned}
	2\,\tilde{\sM}_0&=\frac{\bar{g}}{\sqrt{2}}\,e^{-\tilde{\varphi}_0}-\frac{2\,\tilde{\hat w}_0}{\sqrt{\tilde{g}_0}}
	&&\longrightarrow&
	\tilde{w}_0&=\ri\,\Big(\frac{\bar{g}}{\sqrt{2}}\sqrt{\tilde{g}_0}\,e^{-\tilde{\varphi}_0}\mp1\Big)\,,\\[4pt]
	\tilde{\hat\sE}_0&=6\,(\tilde{\sT}_0-\tilde{\sM}_0)-\frac{3\,\tilde{\hat w}_0}{\sqrt{\tilde{g}_0}}
	&&\longrightarrow&
	\tilde{\alpha}_1&=\ri\,\Big(\frac{\bar{g}}{2\sqrt{2}}\,e^{4\tilde{\varphi}_0}+g_1\,e^{\tilde{\varphi}_0}\mp\frac{3\,e^{2\tilde{\varphi}_0}}{\sqrt{\tilde{g}_0}}\Big)\,,
\end{aligned}
\end{equation}
where $\tilde{\hat\sE}_0=e^{-2\tilde{\varphi}_0}\,\tilde{\hat\alpha}_1$ with $(\tilde{w}_0,\tilde{\alpha}_1)=\ri\,(\tilde{\hat w}_0,\tilde{\hat\alpha}_1)$, and the left-hand side of \eqref{BPSE:W}, which is of order $\tilde{\rho}$ for finite $\tilde{\hat w}'$, vanishes at leading order. The two signs in \eqref{BPS:IRdata} arise since the first condition is quadratic in $\tilde{\hat w}_0$ according to the definition of $\sM$ in \eqref{eq:BPS:defs}. Only the upper sign gives $\tilde{w}_0=0$ when evaluated on the Nieder--Oz horizon data \eqref{eq:NOattractor}. We therefore focus on this sign, with the aim of constructing a family that approaches the Nieder--Oz solution as $T\to0$. Substituting the upper-sign expressions in \eqref{BPS:IRdata} into \eqref{eq:q:IR}, we find that the electric charge is determined solely by the horizon area as
\begin{equation}\label{BPS:q}
	q=\ri\,\Big(\frac{g_1}{2}\,\tilde{g}_0^{3/2}-\frac{4}{\bar{g}^2}\Big)\,.
\end{equation}
At the same order, \eqref{BPSE:f} and \eqref{BPSE:alpha} determine the leading coefficient of \eqref{IR:theta} and the integration constant of \eqref{BPSE:alpha}, respectively,
\begin{equation}\label{BPS:IRtheta}
	\tilde{\vartheta}_1=\frac{\bar{g}}{\sqrt{2}}\,\frac{e^{2\tilde{\varphi}_0}}{\tilde{f}_1^{1/2}}\,,\qquad
	\tilde{\hat{\mathsf{A}}}=\frac{\tilde{f}_1}{\sqrt{2}\,\bar{g}}\,,
\end{equation}
and the remaining equations give no further condition at this order. 

The integration constant $\hat{\mathsf{A}}$ of \eqref{BPSE:alpha}, fixed in \eqref{BPS:IRtheta}, determines the time dependence $e^{\mp\ri\nu t}$ of the Killing spinors \eqref{eq:spinor:ansatz} through \eqref{BPS:alpha}. This value, however, refers to the IR frame, whose time coordinate $\tilde{t}$ has an arbitrary normalization. In the UV frame, the constant $\mathsf{A}=\ri\,\hat{\mathsf{A}}$ takes the value
\begin{equation}\label{BPS:alpha0}
	\mathsf{A}=\ri\,\frac{f_1}{\sqrt{2}\bar{g}}=\frac{2\sqrt{2}\pi\ri}{\bar{g}}\,T\,,\qquad \nu=\ri\,\pi T\,,
\end{equation}
which follows from the IR-frame value in \eqref{BPS:IRtheta} and the temperature expressions in \eqref{temp:phy}, through the relation $\tilde{\mathsf{A}}=\lambda_{\rm UV}\,\mathsf{A}$ between the two frames; this is the same map as that of $\alpha$ in \eqref{IR:UV}, since $\mathsf{A}$ transforms in the same way as $\alpha$ under the residual coordinate transformation \eqref{residual:each}. After the Wick rotation $t=-\ri\tau$, the two Killing spinors thus depend on the Euclidean time as $e^{\mp\ri\nu t}=e^{\mp\ri\pi\tau/\beta}$ and are antiperiodic under $\tau\to\tau+\beta$, as required for spinors that are smooth at the tip of the cigar, where the thermal circle shrinks \cite{Cabo-Bizet:2018ehj}.

With $\tilde{w}_0$ and $\tilde{\alpha}_1$ fixed by \eqref{BPS:IRdata}, and all higher-order coefficients determined recursively by the BPS equations \eqref{BPSE}, the supersymmetric horizons form a two-parameter subfamily of the regular horizons of Subsection \ref{sec:IR}, labeled by $\{\tilde{g}_0,\tilde{\varphi}_0\}$. Both parameters are free at the horizon, but we restrict our attention to solutions obeying the twist condition \eqref{UV:twist} at the boundary. This boundary condition imposes a relation between the two local IR parameters $\tilde{\varphi}_0$ and $\tilde{g}_0$, thereby reducing the two-parameter family of supersymmetric horizons to a one-parameter family of global supersymmetric solutions.

\medskip

\noindent\textbf{Supersymmetric asymptotics.} As in the near-horizon analysis, we impose the BPS equations \eqref{BPSE} on the UV expansion \eqref{eq:UVansatz} with the twist condition \eqref{UV:twist}; horizon regularity is not assumed at this stage and will be imposed at the end. For the angle $\vartheta$, \eqref{BPSE:E} requires $\cos\vartheta=\mO( r^{-3})$ near the boundary, since both $\hat\sE$ and $\hat w\,e^{-g}$ are of order $r^{-3}$, and \eqref{BPSE:W} fixes the leading coefficient as
\begin{equation}\label{UV:theta}
    \cos\vartheta\simeq\frac{3\,\hat w_2}{g_1}\,r^{-3}\,,\qquad w_2=\ri\,\hat w_2\,.
\end{equation}
Substituting the UV expansion \eqref{eq:UVansatz} into the remaining BPS equations of \eqref{BPSE} gives three more constraints on the UV data \eqref{eq:UVdata}, namely 
\begin{align}\label{UVdata:SUSY}
    a_1=\frac{4}{\gb^2}\,,\qquad m_{f2}=m_{f2}^{\rm BPS}(b_1)\equiv-\frac{\gb^2}{12}\,b_1^2-\frac59\,b_1+\frac{34}{27\,\gb^2}\,,\qquad q=\frac32\,w_2\,.
\end{align}
The first two relations in \eqref{UVdata:SUSY} concern the metric and the scalar field, and coincide with those arising from the restricted system \eqref{NO:KSE:reduced}: the source $a_1$ takes the value \eqref{NO:UV:asym} of the Nieder--Oz solution, while $m_{f2}$ is expressed in terms of the response $b_1$. The third establishes a relation between the responses of the $U(1)$ and $SU(2)$ gauge fields. Consequently, the only UV data in \eqref{eq:UVdata} left undetermined are the two responses $b_1$ and $w_2$, together with the boundary value $\mu$ of $\alpha$, which is pure gauge at this stage. The supersymmetric asymptotic solutions thus form a two-parameter family labeled by $\{b_1,w_2\}$, in parallel with the supersymmetric horizons labeled by $\{\tilde{g}_0,\tilde{\varphi}_0\}$.

\begin{figure}[t]
    \centering
    \includegraphics[width=0.7\linewidth]{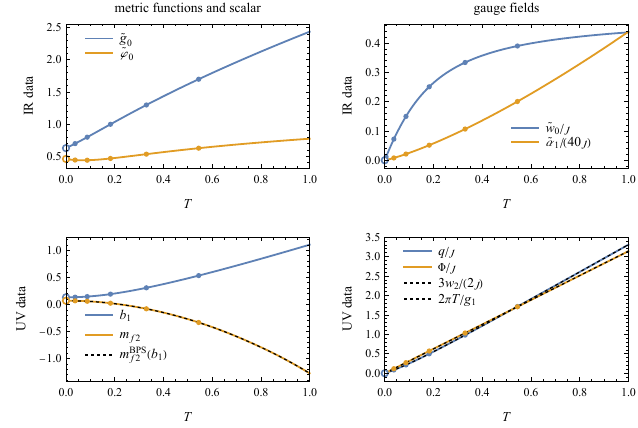}
    \caption{The one-parameter family of supersymmetric solutions for $\gb=2\sqrt2$, as a function of the temperature. Upper row: the IR data, $\{\tilde{g}_0,\tilde{\varphi}_0\}$ of the metric and the scalar (left) and $\{\tilde{w}_0,\tilde{\alpha}_1\}$ of the gauge fields (right), where $\tilde{\alpha}_1$ is divided by $40$ for presentation. Lower row: the UV data, the responses $\{b_1,m_{f2}\}$ (left) and the charge and the chemical potential $\{q,\Phi\}$ (right), together with the BPS relations \eqref{UVdata:SUSY} and \eqref{BPS:Phi} evaluated on the numerical data (black dashed), which lie on top of the curves. The dots are the solutions of Table \ref{tab:susy}, and the open circles at $T=0$ are the values of the Nieder--Oz solution, which the family approaches as $\tilde{g}_0\to\tilde{g}_0^*$.}
\label{fig:susy}
\end{figure}

Imposing the regularity constraints \eqref{IR:reg:constraint:UV},\footnote{For the supersymmetric solutions, the first two constraints in \eqref{IR:reg:constraint:UV} are not independent. At leading order near the horizon, the BPS equation \eqref{BPS:phi} relates the logarithmic coefficients of \eqref{eq:IRansatz} as $\tilde{\varsigma}=\pm\ri\,e^{\tilde{\varphi}_0}\,\tilde{\varpi}/(g_1\sqrt{\tilde{g}_0})$ for $\zeta\to\pm\ri$, so that the two constraints reduce to a single condition on $\{b_1,w_2\}$.} which connect these asymptotic solutions to a regular horizon, reduces this family to a single parameter, the temperature: the responses become functions $b_1(T)$ and $w_2(T)$, which we determine numerically below (see Figure \ref{fig:susy} and Table \ref{tab:susy}). Moreover, the last constraint of \eqref{IR:reg:constraint:UV} identifies $\mu$ with the chemical potential $\Phi$, which supersymmetry then fixes in terms of the temperature. To see this explicitly, note that \eqref{UV:theta} gives $\zeta=\mO(r^{-3})$ near the boundary, while $e^f$ grows linearly with $r$ according to \eqref{eq:UVansatz}; the second term of \eqref{BPS:alpha} therefore vanishes at the boundary, so that $\mathsf{A}=\mu=\Phi$. The value \eqref{BPS:alpha0} of $\mathsf{A}$ then gives
\begin{equation}\label{BPS:Phi}
	\Phi=\frac{2\sqrt{2}\pi\ri}{\bar{g}}\,T\qquad\Longleftrightarrow\qquad \bar{g}\,\beta\,\Phi=2\sqrt{2}\pi\ri\,.
\end{equation}
Note that the solutions related by the sign flip $(\zeta,w,\alpha)\to-(\zeta,w,\alpha)$ discussed above \eqref{BPSE:defs} obey the same relation with the opposite sign, $\bar{g}\,\beta\,\Phi=-2\sqrt{2}\pi\ri$.

Equivalently, starting from the three-parameter family \eqref{eq:family} of regular non-extremal solutions, supersymmetry fixes the scalar source $a_1$ and the holonomy $\beta\Phi$ of the $U(1)$ gauge field around the thermal circle, leaving the temperature $T$ as the sole independent parameter.

\medskip

\noindent\textbf{The supersymmetric family.} As argued in Subsection \ref{sec:NO}, the local solutions of the BPS equations \eqref{BPS:general} depend on three independent parameters, two of which are expected to be fixed by horizon regularity and the twist condition \eqref{UV:twist}. The preceding IR and UV analyses confirm this in two complementary ways. In the IR, regular supersymmetric horizons are labeled by the two parameters $\{\tilde{g}_0,\tilde{\varphi}_0\}$, with $\tilde{w}_0$ and $\tilde{\alpha}_1$ fixed by \eqref{BPS:IRdata}, and the twist condition imposes a further relation between them, leaving a one-parameter family of supersymmetric solutions. In the UV, the two conditions $a_1=4/\gb^2$ and \eqref{BPS:Phi} from supersymmetry select a one-parameter subfamily of the three-parameter family \eqref{eq:family} of regular non-extremal solutions obeying the twist condition.

We construct this one-parameter family numerically following the method of Subsection \ref{sec:numerics}, with one modification: for a given $\tilde{g}_0$, the horizon data $\tilde{w}_0$ and $\tilde{\alpha}_1$ are determined in terms of $\tilde{\varphi}_0$ by \eqref{BPS:IRdata}, and the twist condition \eqref{UV:twist} is imposed by the same quasi-Newton iteration, now applied to $\tilde{\varphi}_0$ rather than $\tilde{w}_0$. As before, we integrate the reduced field equations \eqref{eq:E:reduced} rather than the BPS equations \eqref{BPS:general}; since \eqref{BPS:IRdata} only ensures that the horizon data are supersymmetric, we verify a posteriori that the resulting solutions satisfy the BPS equations, as described below. With \mbox{\texttt{WorkingPrecision} $\to40$}, we determined $\tilde{\varphi}_0$ in this way at each of $29$ values of $\tilde{g}_0$ in the range ${0.631\leq\tilde{g}_0\leq4.655}$ for $\ell=1$ ($\gb=2\sqrt2$), obtaining $29$ members of the family with temperatures between ${T\simeq7\times10^{-4}}$ and ${T\simeq2.8}$. The curves in Figure \ref{fig:susy} interpolate between these solutions. The six representative solutions listed in Table \ref{tab:susy} were constructed with \mbox{\texttt{WorkingPrecision} $\to60$}, for which the twist condition \eqref{UV:twist} is satisfied to ${|w_0|<10^{-48}}$.

\begin{table}[t]
\centering
\renewcommand{\arraystretch}{1.1}
\sbox{\susybox}{%
\begin{tabular}{|c||c|c|c||c|c|c|c|c|c|c|}
\hline
$\tilde{g}_0$ & $\tilde{\varphi}_0$ & $\tilde{w}_0/\ri$ & $\tilde{\alpha}_1/\ri$ & $T$ & $a_1$ & $b_1$ & $m_{f2}$ & $\Phi/\ri$ & $q/\ri$ & $w_2/\ri$ \\
\hline
0.64 & 0.458437 & 0.011634 & 0.040021 & 0.005573 & 0.500000 & 0.134522 & 0.070609 & 0.017507 & 0.012000 & 0.008000 \\
\hline
0.70 & 0.444996 & 0.072308 & 0.319192 & 0.037403 & 0.500000 & 0.136730 & 0.068983 & 0.117504 & 0.085662 & 0.057108 \\
\hline
0.80 & 0.441923 & 0.149874 & 0.851149 & 0.087019 & 0.500000 & 0.147503 & 0.060956 & 0.273380 & 0.215542 & 0.143695 \\
\hline
1.00 & 0.469169 & 0.251044 & 2.061892 & 0.182408 & 0.500000 & 0.192893 & 0.025439 & 0.573050 & 0.500000 & 0.333333 \\
\hline
1.30 & 0.536101 & 0.334061 & 4.267837 & 0.329726 & 0.500000 & 0.309753 & $-0.078642$ & 1.035864 & 0.982228 & 0.654819 \\
\hline
1.70 & 0.628868 & 0.390403 & 8.030139 & 0.544289 & 0.500000 & 0.535465 & $-0.331222$ & 1.709936 & 1.716529 & 1.144353 \\
\hline
\end{tabular}}
\resizebox{\textwidth}{!}{%
\begin{tabular}{@{}c@{}}
\usebox{\susybox}\\
\noalign{\vskip\doublerulesep}
\begin{tabularx}{\wd\susybox}{|c||*{6}{>{\centering\arraybackslash}X|}}
\hline
\diagbox[width=6.5em,height=1.1\normalbaselineskip]{\raisebox{-0.25ex}{$\tilde{r}$}}{\raisebox{0.45ex}{$\tilde{g}_0$}} & 0.64 & 0.70 & 0.80 & 1.00 & 1.30 & 1.70 \\
\hline
$10^{-2}$ & $3\times10^{-45}$ & $1\times10^{-42}$ & $7\times10^{-43}$ & $2\times10^{-44}$ & $2\times10^{-44}$ & $2\times10^{-43}$ \\
\hline
$1$ & $8\times10^{-43}$ & $2\times10^{-42}$ & $1\times10^{-41}$ & $5\times10^{-41}$ & $5\times10^{-41}$ & $3\times10^{-41}$ \\
\hline
$10^{3}$ & $5\times10^{-38}$ & $4\times10^{-37}$ & $5\times10^{-36}$ & $3\times10^{-35}$ & $3\times10^{-35}$ & $2\times10^{-35}$ \\
\hline
\end{tabularx}
\end{tabular}}
\caption{Supersymmetric solutions for $\ell=1$ ($\gb=2\sqrt2$, $g_1=2$): for each $\tilde{g}_0$, the horizon data $\{\tilde{\varphi}_0,\tilde{w}_0,\tilde{\alpha}_1\}$ are fixed by \eqref{BPS:IRdata} and by the twist \eqref{UV:twist} (left), and the temperature and the UV data are read off from the numerical flow (right). The data obey $a_1=\frac12$, $m_{f2}=m_{f2}^{\rm BPS}(b_1)$, $q=\frac32w_2=\ri\,(\tilde{g}_0^{3/2}-\frac12)$, and $\Phi=\ri\,\pi T$, in agreement with \eqref{BPS:q}, \eqref{UVdata:SUSY}, and \eqref{BPS:Phi}. The lower table lists the largest relative residual of the BPS equations \eqref{BPSE:g}--\eqref{BPSE:theta}, with $\vartheta$ defined through \eqref{BPSE:alpha}, for the same solutions at three radii $\tilde{r}$.}
\label{tab:susy}
\end{table}

We now verify, through the following three checks, that the solutions constructed in this way are indeed supersymmetric and connect to the Nieder--Oz solution in the zero-temperature limit.
\begin{itemize}
    \item The UV relations \eqref{UVdata:SUSY} and \eqref{BPS:Phi} hold without being imposed: although only the horizon conditions \eqref{BPS:IRdata} and the twist condition \eqref{UV:twist} are imposed in the numerical construction, the UV data extracted from the radial flows satisfy these relations to within $10^{-33}$ for the six solutions of Table \ref{tab:susy} and $10^{-20}$ for the $29$ members of the family.
    \item The solutions are supersymmetric throughout the entire flow, not only near the horizon, where the supersymmetric initial data \eqref{BPS:IRdata} are imposed. With $\vartheta$ defined through the algebraic relation \eqref{BPSE:alpha}, the relative residuals\footnote{Writing each equation as a sum of terms that must vanish, $\sum_i t_i=0$, we define its relative residual as $\big|\sum_i t_i\big|/\sum_i|t_i|$, maximized over the sampled radii.} of the remaining equations of \eqref{BPSE} are at most of order $10^{-33}$ for the six solutions of Table \ref{tab:susy}, in contrast to the order-one residuals for the three non-supersymmetric complex-sector solutions of Table \ref{tab:shooting}.
    \item The behavior of the family near $\tilde{g}_0^*$ is consistent with the Nieder--Oz limit. In terms of the horizon data, the IR fixed point \eqref{eq:NOattractor} of the Nieder--Oz solution reads
    \begin{align}
        \tilde{g}_0^*=\frac{4\cdot2^{1/3}}{\gb^2}\,,\qquad \tilde{\varphi}_0^*=\frac{1}{3}\log4\,,\qquad \tilde{f}_2^*=2^{-1/3}\,\gb^2\,,\qquad \tilde{w}_0=\tilde{\alpha}_1=0\,, \label{NO:attractor}
    \end{align}
    where the double zero $e^{2\tilde{f}}\simeq\tilde{f}_2^*\,(\tilde{r}-\tilde{r}_h)^2$ signals an extremal horizon with $T=0$. All the members constructed above satisfy ${\tilde{g}_0>\tilde{g}_0^*\simeq0.630}$ for $\ell=1$, and as ${\tilde{g}_0\to\tilde{g}_0^*}$, the temperature and the gauge-field data $\{\tilde{w}_0,\tilde{\alpha}_1\}$ and $\{w_2,q\}$ vanish linearly in ${\tilde{g}_0-\tilde{g}_0^*}$, while $\tilde{\varphi}_0$ approaches $\tilde{\varphi}_0^*$ and the scalar response $b_1$ approaches $b_{\rm NO}$.
\end{itemize}
These checks confirm that the solutions constructed in this subsection form a one-parameter family of supersymmetric non-extremal solutions, labeled by the temperature $T>0$, which approaches the Nieder--Oz solution in the limit $T\to0$, where the chemical potential \eqref{BPS:Phi} and the charge \eqref{BPS:q} vanish.

We emphasize that the supersymmetric non-extremal solutions constructed above exist only in the complex sector of \eqref{eq:sectors}. This sector is admissible only in Euclidean signature, since the Lorentzian theory requires real bosonic fields, a condition violated by both gauge fields. Two related aspects deserve comment. 
\begin{itemize}
    \item \textit{Bosonic fields.} In the complex sector, $w$ and $\alpha$ are purely imaginary. Upon the Wick rotation \eqref{Wick:rot}, the metric and the scalar field remain real and the $U(1)$ gauge field $a=\hat\alpha\,d\tau$ becomes real, whereas the $SU(2)$ gauge field \eqref{eq:twist:A} remains complex. This is acceptable in Euclidean signature, where the solutions are regarded as saddles of the gravitational path integral \cite{Gibbons:1976ue,Cabo-Bizet:2018ehj} and the bosonic fields are allowed to be complex \cite{Festuccia:2011ws,Freedman:2013oja,BenettiGenolini:2025icr}.
    \item \textit{Killing spinors.} The general Killing spinor \eqref{eq:KS:general} is a linear combination of $\varepsilon_\pm$ with complex coefficients $c_\pm$. For a real Lorentzian solution, the symplectic Majorana condition \eqref{eq:app:SM} relates the two as $c_-=c_+^*$, leaving two real supercharges out of $16$, as for the Nieder--Oz solution. To continue this analysis to Euclidean signature, we follow the strategy of \cite{Freedman:2013oja,Bobev:2013cja}: the bosonic fields are allowed to be complex as described above, and the Lorentzian symplectic Majorana condition \eqref{eq:app:SM} is no longer imposed, so that the spinors related by it are treated as independent. Indeed, the Lorentzian condition \eqref{eq:app:SM} cannot be imposed on spinors covariantly in Euclidean signature, and therefore $c_\pm$ remain independent complex constants; see Appendix \ref{app:spinor:real} for a more detailed discussion, including the alternative of a symplectic Majorana condition defined anew in Euclidean signature. The saddles accordingly admit two complex supercharges out of $16$ complex ones (cf.~\cite{Bobev:2013cja,Cabo-Bizet:2018ehj}), the same fraction $1/8$ as for the Nieder--Oz solution. As is customary \cite{Cassani:2019mms,Bobev:2020pjk}, we count preserved supercharges as in the Lorentzian theory and say that the saddles preserve two supercharges.
\end{itemize}

\medskip

\noindent\textbf{Extremal limit.}  The supersymmetric limit investigated in this subsection should be distinguished from the extremal limit of the three-parameter family \eqref{eq:family} of non-extremal solutions constructed in Subsection \ref{sec:numerics}, in which the temperature is sent to zero at fixed sources $\{\Phi,a_1\}$; along the supersymmetric family, in contrast, $\Phi$ is tied to the temperature by \eqref{BPS:Phi}. The construction of Subsection \ref{sec:numerics} can probe this extremal limit by following non-extremal solutions to low temperatures, but it cannot provide a complete analysis of strictly extremal solutions, since it builds in a simple zero of $e^{2\tilde{f}}$ at the horizon through the normalization $\tilde{f}_1=1$. A complete analysis of extremal black holes must instead start from a genuinely extremal ansatz, with a double zero of $e^{2f}$ at the horizon, and solve the reduced field equations \eqref{eq:E:reduced} rather than the BPS equations, as the resulting solutions are generically non-supersymmetric. We leave this for future work and refer the reader to Section \ref{sec:discussion} for further comments, in particular on the regularity of extremal solutions.

\section{Thermodynamics}\label{sec:thermo}
%
In this section, we study the thermodynamics of the non-extremal black holes constructed in Section~\ref{sec:BH}. In Subsection~\ref{sec:onshell}, we compute their Euclidean on-shell action via holographic renormalization and show that, along the supersymmetric family, the on-shell action is independent of the temperature and equals minus the Bekenstein--Hawking entropy of the Nieder--Oz black hole, in agreement with the topologically twisted index of the dual field theory in the large $N$ limit \cite{Bobev:2017lvl,Bae:2019poj}. In Subsection~\ref{sec:QSR}, we determine the energy from the renormalized Brown--York stress tensor, introduce the electric charge and its conjugate chemical potential, and establish the quantum statistical relation among the on-shell action, the energy, the entropy, and the charge. We further show that supersymmetry imposes linear constraints on the conserved charges and on the chemical potentials. In Subsection~\ref{sec:first law}, we derive the first law of black hole thermodynamics.

\medskip

\subsection{Euclidean on-shell action} \label{sec:onshell}
%
To formulate the thermodynamics of the asymptotically locally AdS$_5$ non-extremal black holes constructed in Section~\ref{sec:BH}, we first compute their renormalized Euclidean on-shell action. Besides the usual power-law divergences, the bulk and Gibbons--Hawking--York (GHY) contributions exhibit logarithmic divergences associated with the saturation of the BF bound \eqref{eq:scalar_mass} by the scalar field and with the $SU(2)$ magnetic twist. These divergences are systematically addressed by holographic renormalization \cite{Henningson:1998gx,Balasubramanian:1999re,Emparan:1999pm,Kraus:1999di,deHaro:2000vlm,Bianchi:2001kw,Skenderis:2002wp,Papadimitriou:2004ap,Papadimitriou:2005ii}, which was carried out for the Romans theory in \cite{Ohl:2010au,BenettiGenolini:2017zmu}.
Below we apply this framework to the black holes of interest and comment on the resulting renormalized on-shell action in the context of precision holography. Throughout this section, unless stated otherwise, we work in the canonically normalized UV coordinates $(t,r)$ of Subsection \ref{sec:UV}, for which the Euclidean time coordinate has the physical period $\beta$ given in \eqref{temp:phy}.

\medskip

\noindent \textbf{Bulk and GHY terms.} We begin by performing the Wick rotation \eqref{Wick:rot} with the Euclidean time coordinate periodically identified as $\tau\sim \tau+\beta$. The Euclidean bulk action is then read off from the Lorentzian one \eqref{I:L:bulk} as $(S=-\ri S^L)$
\begin{align}
	S_{\rm bulk}=&-\frac{1}{16\pi G_5}\int d^5x \,\sqrt{g}\,
	\Big[R-3(\partial\varphi)^2-e^{2\varphi}|F|^2-e^{-4\varphi}|\fa|^2+4P(\varphi)\Big]\nn\\
	&+\frac{\ri}{4\pi G_5}\int F^I\wedge F^I\wedge a\,,\label{I:E:bulk:1}%
\end{align}
where we have set $B^\alpha_{\mu\nu}=0$ as in \eqref{eq:truncation}, and the second line is the Chern--Simons term of \eqref{I:L:bulk}, written as the integral of a five-form with the orientation $d\tau\wedge dr\wedge\hat e^1\wedge\hat e^2\wedge\hat e^3$. Here and in what follows, we omit the superscript indicating the Euclidean signature, and we keep expressing the $U(1)$ gauge field through the function $\alpha$ of \eqref{eq:twist:A}, $a=\alpha\,dt=-\ri\jj\,\hat{\alpha}\,d\tau$. 

For Euclidean saddles $\mM$ obtained by Wick rotating the ansatz \eqref{eq:ansatz}--\eqref{eq:twist}, the bulk action \eqref{I:E:bulk:1} can be simplified significantly on-shell by using the reduced field equations \eqref{eq:E:reduced}. The trace of the Einstein equation \eqref{eq:Einstein} and its component \eqref{eq:Ett} reduce the first line of \eqref{I:E:bulk:1} to a total derivative up to a term proportional to $e^{3g-4\varphi}\alpha'^2$. Then, the $U(1)$ equation \eqref{eq:Ea} allows this term to be combined with the Chern--Simons term into another total derivative, so that
\begin{align}
	I_{\rm bulk}&\equiv S_{\rm bulk}\Big|_{\mM}=-\frac{1}{16\pi G_5}\int_{\mM} d^5x \,\sqrt{g^{H^3}}\,\partial_r \Theta(r)\,, \label{bulk:onshell}\\[0.5em]
	\Theta(r)&\equiv -2 f' e^{2f+3g}+4\,\alpha\,\alpha'\,e^{3g-4\varphi}\,, \nn
\end{align}
where $g^{H^3}$ denotes the determinant of the unit-radius metric on $H^3$ in \eqref{eq:ansatz}. In particular, for the Euclidean saddles constructed from the non-extremal black holes of Section~\ref{sec:BH}, evaluating the radial integral in the on-shell bulk action \eqref{bulk:onshell} gives
\begin{align}
	I_{\rm bulk}=-\frac{\beta V_3}{16\pi G_5}\left[\Theta(r_c)-\Theta(r_h)\right]\,,\label{I:E:bulk:2}
\end{align}
where we have used that $\mM$ extends from the smooth cap at $r=r_h$ to the cutoff surface $\partial\mM$ at $r=r_c$, which is sent to the asymptotically locally AdS$_5$ boundary as $r_c\to\infty$ at the end. The cutoff surface has the topology $S^1_\beta\times M_3$, and $V_3$ denotes the volume of $M_3$ with respect to the unit-radius hyperbolic metric; see Appendix~\ref{app:boundary} for our conventions.

The GHY term, which makes the variational problem with Dirichlet boundary conditions for the metric well posed, and its value on the cutoff surface $\partial\mM$ are given by
\begin{align}
    S_{\rm GHY}&=-\frac{1}{8\pi G_5}\int d^4y\,\sqrt{h}\,K\,,\nn\\
    I_{\rm GHY}\equiv S_{\rm GHY}\Big|_{\partial\mM}&=-\frac{\beta V_3}{8\pi G_5}\Big[(f'+3g')\,e^{2f+3g}\Big]_{r=r_c}\,. \label{I:GHY}
\end{align}
Here $h_{ij}$ and $K=h^{ij}K_{ij}$ are the induced metric and the trace of the extrinsic curvature of the boundary, which is the cutoff surface $\partial\mM$ at $r=r_c$ for the saddle $\mM$; see \eqref{boundary:metric}, \eqref{boundary:volume}, and \eqref{boundary:Kdef}.

Combining the bulk contribution \eqref{I:E:bulk:2} with the GHY contribution \eqref{I:GHY}, we obtain
\begin{align}
    I_{\rm bulk}+I_{\rm GHY}=\frac{\beta V_3}{16\pi G_5}\,\Theta(r_h)-\frac{\beta V_3}{16\pi G_5}\Big[6g'e^{2f+3g}+4\,\alpha\,\alpha'\,e^{3g-4\varphi}\Big]_{r=r_c}\,. \label{I:bulk+GHY}%
\end{align}
No boundary term is added for the gauge fields: we impose Dirichlet boundary conditions, holding their components along the cutoff surface fixed, for which the variational problem is already well posed \cite{Hawking:1995ap,Mann:1995vb}. For the $U(1)$ gauge field this corresponds to the grand-canonical ensemble, in which the chemical potential is fixed, whereas fixing the charge instead would require an additional boundary term \cite{Hawking:1995ap,Mann:1995vb,Chamblin:1999tk}.

\medskip

\noindent \textbf{Counterterms.} The boundary term on the right-hand side of \eqref{I:bulk+GHY} diverges as the cutoff surface is sent to infinity, $r_c\to\infty$. To obtain a finite on-shell action, we add local covariant counterterms built from the induced metric and the matter fields on the cutoff surface. For the Romans theory with the truncation \eqref{eq:truncation} they are given by \cite{Ohl:2010au,BenettiGenolini:2017zmu}
\begin{align}
	S_{\rm ct}=\frac{1}{8\pi G_5}\int d^4y\,\sqrt{h}\,\bigg[&\frac{3}{\ell}+\frac{3}{\ell}\,\varphi^2-\frac{3}{2\ell}\,\frac{\varphi^2}{\log r_c}+\frac{\ell}{4}\,\mR\nn\\
	&-\frac{\ell}{2}\,\log r_c\,\Big(|F|^2+|\fa|^2-\frac{\ell^2}{4}\Big(\mR_{ij}\mR^{ij}-\frac13\mR^2\Big)\Big)\bigg]\,, \label{I:ct}%
\end{align}
where $\mR_{ij}$ and $\mR$ denote the Ricci tensor and the Ricci scalar of the induced metric $h_{ij}$, and $|F|^2=F^I_{ij}F^{I\,ij}$ and $|\fa|^2=\fa_{ij}\fa^{ij}$ are built from the field strengths induced on the cutoff surface, with indices raised by $h^{ij}$. Throughout this section, we adopt the ``minimal scheme'' of \cite{BenettiGenolini:2017zmu}, in which no finite counterterms are added to \eqref{I:ct}; in this scheme, the renormalized on-shell action of smooth real supersymmetric solutions with the topological twist was shown there to be independent of the boundary metric, as expected of the dual topologically twisted theory.\footnote{For a detailed discussion of supersymmetric finite counterterms that can be added on top of a minimal scheme, we refer the reader to \cite{Bianchi:2001de,Papadimitriou:2004rz,Batrachenko:2004fd,Freedman:2013oja,Bobev:2013cja,Bobev:2016nua,Freedman:2016yue,BenettiGenolini:2016tsn,Papadimitriou:2017kzw,An:2017ihs,Ntokos:2021duk}.}

For the solutions of interest, only one of the logarithmic counterterms in the second line of \eqref{I:ct} contributes. The term with $|\fa|^2$ vanishes since the pullback of $\fa$ in \eqref{eq:twist:F} to the cutoff surface vanishes, and the curvature-squared combination vanishes for $S^1_\beta\times M_3$ by \eqref{boundary:grav_log_zero}. The $SU(2)$ field strength, on the other hand, gives $|F|^2=\frac{6}{\gb^2}(1+w^2)^2e^{-4g}$, and the corresponding term removes the logarithmic divergence produced by the magnetic flux of the $SU(2)$ twist; its $w$-dependence, however, is suppressed by $r_c^{-4}$, since $w=\mO(r_c^{-2})$ under the twist condition \eqref{UV:twist}, and drops out as $r_c\to\infty$. Altogether, five counterterms in \eqref{I:ct} contribute, namely the cosmological constant term and those with $\varphi^2$, $\varphi^2/\log r_c$, $\mR$, and $\log r_c\,|F|^2$. Their coefficients are fixed unambiguously by the cancellation of the divergences, so that the only remaining freedom lies in finite counterterms, which are absent in the ``minimal scheme'' chosen above.

\medskip

\noindent\textbf{Renormalized on-shell action.}  We now determine the renormalized Euclidean on-shell action. Combining the bulk and GHY contributions in \eqref{I:bulk+GHY} with the counterterms \eqref{I:ct} evaluated on the cutoff surface, $I_{\rm ct}\equiv S_{\rm ct}\big|_{\partial\mM}$, we obtain the regularized Euclidean on-shell action
\begin{align}
	I_{\rm reg}\equiv I_{\rm bulk}+I_{\rm GHY}+I_{\rm ct}=\frac{\beta V_3}{16\pi  G_5}\Theta(r_h)+I_{\rm UV}(r_c)\,,
	\label{I:reg}%
\end{align}
where we have introduced
\begin{align}
	I_{\rm UV}(r_c)=-\frac{\beta V_3}{16 \pi G_5}\left[\,6g' e^{2f+3g}+4\,\alpha\,\alpha'\,e^{3g-4\varphi}\right]_{r=r_c}+I_{\rm ct} \label{I:UV}%
\end{align}
with the radial cutoff $r_c$ kept finite for now. To evaluate \eqref{I:reg} explicitly, we substitute the near-horizon expansion \eqref{eq:IRansatz} expressed in the UV coordinates into the first term of \eqref{I:reg}, which yields
\begin{align}
	\Theta(r_h)=-\frac{4\pi}{\beta}g_0^{3/2}\,.\label{eq:Theta}
\end{align}
Here we have used $f_1=4\pi/\beta$ from \eqref{temp:phy} and the regularity condition \eqref{IR:reg:constraint:3}, by which the gauge-field term of $\Theta$ vanishes at the horizon; note also that $g_0=\tilde{g}_0$, since $\tilde{g}_0$ is invariant under \eqref{IR:residual}. Substituting the asymptotic expansion \eqref{eq:UVansatz} with \eqref{Uvcoeff:leading}--\eqref{eq:UVcoeffs} into the second term $I_{\rm UV}(r_c)$ of \eqref{I:reg}, we find in the $r_c\to\infty$ limit
\begin{align}
	\lim_{r_c\to\infty}I_{\rm UV}(r_c)\equiv I^{\rm finite}_{\rm UV}=\frac{\beta V_3}{16\pi G_5}\left[-\frac{5\gb^2}{36}a_1^2-\frac{5\gb^2}{12}a_1b_1
	-\frac{\gb^2}{4}b_1^2-3m_{f2}+\frac{6}{\gb^2}-4\,\mu\,q\right] \label{I:UV:finite}%
\end{align}
in terms of the UV data \eqref{eq:UVdata}. The last term in the bracket is the boundary value of $-4\alpha\alpha'e^{3g-4\varphi}$, which follows from \eqref{eq:q} with $w\to0$ as $r_c\to\infty$ by the twist condition \eqref{UV:twist}. This is the only place where $\alpha$ and $w$ enter \eqref{I:UV:finite}: the remaining terms involve only the expansion coefficients \eqref{eq:UVcoeffs} of the metric functions and the scalar field, which are the same as for the purely magnetic ansatz with $w=\alpha=0$. Consequently, we obtain the renormalized Euclidean on-shell action
\begin{align}
    I_{\rm ren}\equiv\lim_{r_c\to\infty} I_{\rm reg}(r_c)=-\frac{V_3}{4G_5}g_0^{3/2}+I^{\rm finite}_{\rm UV}=-S_{\rm BH}+I^{\rm finite}_{\rm UV}\,, \label{I:ren}
\end{align}
where $S_{\rm BH}=\frac{A_h}{4G_5}$ is the Bekenstein--Hawking entropy of the black holes constructed in Section~\ref{sec:BH}, with the horizon area $A_h=V_3\,g_0^{3/2}$. Notably, the on-shell action \eqref{I:ren} is real in both sectors of \eqref{eq:sectors}, since $\mu$ and $q$ are either both real or both imaginary.

\medskip

\noindent\textbf{Supersymmetric limit.}  For the supersymmetric solutions of Subsection \ref{sec:SUSYlimit}, the renormalized on-shell action \eqref{I:ren} simplifies considerably and can be determined analytically, although the solutions themselves are known only numerically. Substituting the BPS relations \eqref{UVdata:SUSY} into the finite UV contribution \eqref{I:UV:finite}, we find that all terms other than the last one cancel, leaving
\begin{align}
     I^{\rm finite}_{\rm UV}\Big|_{\rm BPS}=-\frac{\beta V_3}{4\pi G_5}\,\mu\,q\,. \label{I:UV:finite:BPS}%
\end{align}
This expression is fixed by the chemical potential \eqref{BPS:Phi} and the charge \eqref{BPS:q} of the supersymmetric solutions, which give $\beta\mu q=-\tfrac{2\pi}{g_1}\big(\tfrac{g_1}{2}g_0^{3/2}-\tfrac{2}{g_1^2}\big)$. Its dependence on the horizon area then cancels precisely against that of the entropy in \eqref{I:ren}, yielding\footnote{This non-zero value is compatible with the vanishing on-shell action found in \cite{BenettiGenolini:2018iuy} for smooth real supersymmetric solutions whose $U(1)$ gauge field vanishes at the boundary, since our saddles are complex and have $\Phi\neq0$.}
\begin{align}
      I_{\rm ren}\Big|_{\rm BPS}=-\frac{V_3}{4G_5}\,g_0^{3/2}+\frac{V_3}{2g_1G_5}\Big(\frac{g_1}{2}\,g_0^{3/2}-\frac{2}{g_1^2}\Big)=-\frac{V_3}{g_1^3\,G_5}=-S_{\rm BH}^*=-\frac{V_3\,\ell^3}{8\,G_5}\,. \label{I:ren:BPS}%
\end{align}
Here $S_{\rm BH}^*=\frac{V_3}{4G_5}g_0^{*\,3/2}$ denotes the Bekenstein--Hawking entropy of the Nieder--Oz black hole, where $g_0^*=\tilde{g}_0^*=4\cdot2^{1/3}/\gb^2$ is the value of $e^{2g}$ at the horizon \eqref{eq:NOattractor}. With the counterterms \eqref{I:ct}, the on-shell action of the supersymmetric non-extremal solutions is thus independent of the temperature, as expected of the dual topologically twisted index on $S^1_\beta\times M_3$. In terms of the central charge $a=\pi\ell^3/(8G_5)$ of the dual SCFT \cite{Henningson:1998gx}, it reads $I_{\rm ren}|_{\rm BPS}=-a\,V_3/\pi$, and for the class $\mathcal S$ realization considered in \cite{Bae:2019poj} it agrees with minus the logarithm of the index at leading order in large $N$.

\begin{figure}[t]
    \centering
    \includegraphics[width=0.75\linewidth]{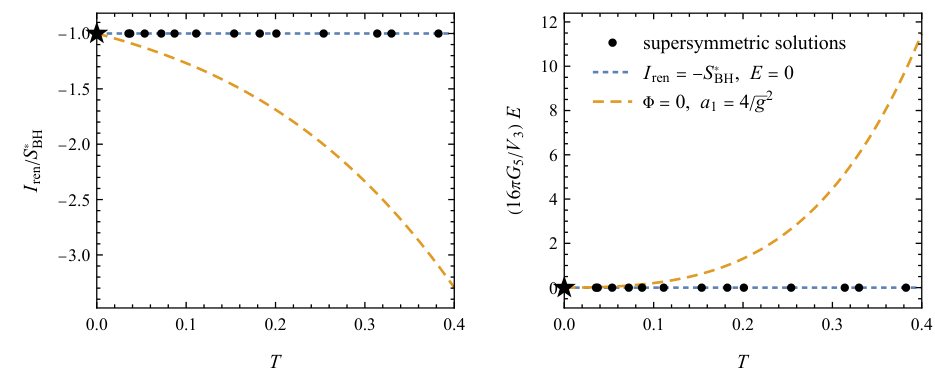}
    \caption{The renormalized on-shell action \eqref{I:ren} in units of $S_{\rm BH}^*$ (left) and the energy \eqref{energy:UV} in units of $V_3/(16\pi G_5)$ (right), for $\ell=1$, as functions of the temperature. The black dots are the values evaluated on the numerical supersymmetric solutions of the family of Figure \ref{fig:susy} with $0.03<T<0.4$, and the blue dashed lines are the analytic BPS values $I_{\rm ren}=-S_{\rm BH}^*$ of \eqref{I:ren:BPS} and $E=0$ of \eqref{BPS:charges}. For comparison, the orange dashed curves show the neutral black holes with the same scalar source, $\Phi=0$ and $a_1=4/\gb^2$. The two families meet at the Nieder--Oz solution (star).}
\label{fig:action}
\end{figure}

The numerical solutions of Subsection \ref{sec:SUSYlimit} provide a non-trivial check of \eqref{I:ren:BPS} that does not rely on the BPS relations \eqref{UVdata:SUSY} and \eqref{BPS:Phi}, since they are obtained by imposing only the horizon conditions \eqref{BPS:IRdata} and the twist, while their temperature, chemical potential, and UV data are read off from the numerical flows. Evaluating the on-shell action \eqref{I:ren} with these values, we find that it equals $-S_{\rm BH}^*$ to within a relative accuracy of $10^{-32}$ for the solutions of Table \ref{tab:susy}, and to within $2\times10^{-20}$ along the entire family presented in Figure \ref{fig:susy}, across which the horizon area varies by a factor of about $20$; see Figure \ref{fig:action}. 

The supersymmetric solutions at finite temperature thereby promote the holographic comparison between the Bekenstein--Hawking entropy of the Nieder--Oz black hole and the twisted index of the dual field theory, proposed in \cite{Bobev:2017lvl} and carried out for class $\mathcal{S}$ theories in \cite{Bae:2019poj}, to a first-principles precision test of holography, in which the entropy is replaced by the semi-classical limit of the gravitational path integral that is directly dual to the twisted index in the large $N$ limit. Two features of the result \eqref{I:ren:BPS} are essential in this respect. First, it is obtained on smooth Euclidean geometries, for which every term in \eqref{I:ren} is finite. For the extremal solution itself, in contrast, the horizon contribution to the on-shell action is indeterminate: it arises as the product of the prefactor $\frac{\beta V_3}{16\pi G_5}$ in \eqref{I:reg}, which diverges as $\beta\to\infty$, and $\Theta(r_h)$, which vanishes since the horizon is a double zero of $e^{2f}$. Second, it holds for every $\beta$ and not only in the limit $\beta\to\infty$, as required of saddles that contribute to an index; the supersymmetric solutions constructed in Subsection~\ref{sec:SUSYlimit} are thus the counterparts, for the black holes with the $SU(2)$ twist, of the supersymmetric non-extremal saddles of \cite{Cabo-Bizet:2018ehj,Cassani:2019mms,Bobev:2020pjk,Bobev:2026jqd}. The generic members of the three-parameter family \eqref{eq:family}, on the other hand, are not supersymmetric, and their on-shell action depends on the temperature, as illustrated in Figure \ref{fig:action} for the neutral black holes with $a_1=4/\gb^2$, which reach the value $-S_{\rm BH}^*$ only in the limit $\beta\to\infty$.

\subsection{Quantum statistical relation} \label{sec:QSR}

In this subsection, we show that the renormalized on-shell action \eqref{I:ren} satisfies the quantum statistical relation~\cite{Gibbons:1976ue,Gibbons:2004ai,Papadimitriou:2005ii}
\begin{equation}\label{QSR:intro}
    I_{\rm ren}=\beta E-S_{\rm BH}-\beta\,\Phi\,Q\,,
\end{equation}
where $E$ is the energy constructed from the renormalized Brown--York stress tensor \cite{Brown:1992br,Balasubramanian:1999re,deHaro:2000vlm}, $S_{\rm BH}$ is the Bekenstein--Hawking entropy, and $Q$ and $\Phi$ are the electric charge and the chemical potential of the $U(1)$ gauge field.  Since $E$, $S_{\rm BH}$, $Q$, and $\Phi$ are defined independently of the on-shell action, the relation \eqref{QSR:intro} provides a non-trivial consistency check of our thermodynamic analysis. We then show that, in the supersymmetric limit, the charges $\{E,Q\}$ and the chemical potentials $\{\beta,\Phi\}$ each satisfy a linear constraint.

\medskip

\noindent\textbf{The renormalized Brown--York stress tensor.} The Brown--York stress tensor is a quasilocal quantity defined by the variation of the on-shell gravitational action with respect to the induced metric on a finite boundary \cite{Brown:1992br}. In the holographic framework, the inclusion of appropriate boundary counterterms renders the stress tensor finite after the appropriate conformal rescaling and the subsequent removal of the radial cutoff, allowing its identification with the one-point function of the stress tensor in the dual field theory \cite{Balasubramanian:1999re,deHaro:2000vlm}. Using the regularized Euclidean on-shell action defined in \eqref{I:reg}, we define the stress tensor associated with the induced metric \eqref{boundary:metric} on the cutoff surface $r=r_c$ as
\begin{align}
    T^{ij}\equiv \frac{2}{\sqrt{h}}\frac{\delta I_{\rm reg}}{\delta h_{ij}}\,. \label{def:BYtensor}%
\end{align}
Evaluating \eqref{def:BYtensor} while holding the scalar $\varphi$ and the components $A_i^I$ and $a_i$ of the $SU(2)$ and $U(1)$ gauge fields along the cutoff surface fixed, we obtain
\begin{subequations} \label{T:decomp}
\begin{align}
    T^{ij} = T^{ij}_{\rm bulk+GHY}+T^{ij}_{\rm ct}\,,
\end{align}
with
 \begin{align}
    T^{ij}_{\rm bulk+GHY} &= \frac{2}{\sqrt{h}} \frac{\delta \left( I_{\rm bulk}+I_{\rm GHY}\right)}{\delta h_{ij}}=\frac{1}{8\pi G_5} \left( K^{ij}-K h^{ij}\right)\,, \\
    T^{ij}_{\rm ct} &= \frac{2}{\sqrt{h}} \frac{\delta I_{\rm ct}}{\delta h_{ij}}=\frac{1}{8\pi G_5}\bigg[\Big(\frac{3}{\ell}+\frac{3}{\ell}\,\varphi^2-\frac{3}{2\ell}\,\frac{\varphi^2}{\log r_c}\Big)h^{ij}-\frac{\ell}{2}\,\mathcal{G}^{ij}\nn\\
    &\hspace{11.5em}+\ell \log r_c \Big( 2F^{I\, ik}F^{I\,j}{}_k-\frac12 h^{ij} F_{kl}^IF^{I\,kl}\Big)\bigg]\,.
\end{align}
\end{subequations}
Here $\mathcal{G}^{ij}$ and $K_{ij}$ denote the Einstein tensor of the induced metric $h_{ij}$ and the extrinsic curvature of the cutoff surface, as defined in \eqref{boundary:einstein} and \eqref{boundary:Kdef}. The last two terms of \eqref{I:ct} do not contribute to \eqref{T:decomp}: the term with $|\fa|^2$ is quadratic in the components of $\fa$ along the cutoff surface, which vanish; the curvature-squared combination is half the difference between the square of the Weyl tensor \eqref{boundary:CC}, whose variation is linear in the Weyl tensor and hence vanishes for the induced metric \eqref{boundary:metric}, and the Euler density \eqref{boundary:E}, whose integral is a topological invariant. Evaluating \eqref{T:decomp} for the induced metric \eqref{boundary:metric}, we find that its non-vanishing components are $T^{\tau}{}_{\tau}$, which determines the energy, and $T^{a}{}_{b}$, which enters the derivation of the first law in Subsection~\ref{sec:first law}:
\begin{align}
	8\pi G_5\,T^{\tau}{}_{\tau}&=-3g'e^{f}+\frac{3}{\ell}+\frac{3}{\ell}\,\varphi^2-\frac{3}{2\ell}\,\frac{\varphi^2}{\log r_c}-\frac{3\ell}{2e^{2g}}-\frac{3\ell \log r_c}{\bar{g}^2 e^{4g}}\,, \label{eq:Ttt}\\
	8\pi G_5\,T^{a}{}_{b}&=\Big[-(f'+2g')e^{f}+\frac{3}{\ell}+\frac{3}{\ell}\,\varphi^2-\frac{3}{2\ell}\,\frac{\varphi^2}{\log r_c}-\frac{\ell}{2e^{2g}}+\frac{\ell\log r_c}{\gb^2e^{4g}}\Big]\delta^a_b\,. \label{eq:Tab}
\end{align}
Here the last terms, which arise from the counterterm with $|F|^2$, are given up to corrections of relative order $w^2=\mO(r_c^{-4})$, which do not contribute as $r_c\to\infty$.

\medskip

\noindent \textbf{Energy.} We now extract the energy from \eqref{eq:Ttt}. Following
\cite{Brown:1992br,Balasubramanian:1999re}, the conserved charge associated with a boundary Killing vector $\xi^i$ is
\begin{align}
    Q_\xi=\int_{ M_3} d^3x\,\sqrt{\sigma}\,u_i T^{ij}\xi_j\,,\label{BY:charge}%
\end{align}
where $\sigma_{ab}$ is the induced metric on a constant-$\tau$ slice $M_3$ of the cutoff surface, and $u^i$ is the unit normal to this slice within the cutoff surface. The energy is then defined as the conserved charge associated with the time-translation Killing vector $\partial_t$ of the Lorentzian metric \eqref{eq:ansatz}. After the Wick rotation \eqref{Wick:rot}, this charge is given by \eqref{BY:charge} with $\xi=\partial_\tau$ as
\begin{align}
	E(r_c)=\int_{M_3}d^3x\, \sqrt{\sigma}\, e^{f(r_c)} T^{\tau}{}_\tau=V_3 e^{f+3g}T^{\tau}{}_\tau\Big|_{r=r_c}\,,\qquad E=\lim_{r_c\to\infty}E(r_c)\,, \label{def:energy}
\end{align}
where we have used the quantities evaluated on the induced metric \eqref{boundary:metric},
\begin{equation}\label{eq:integrand}
	u=e^{-f(r_c)}\partial_\tau\,,\qquad u_i\,T^{ij}\,\xi_j=e^{f(r_c)}T^\tau{}_\tau\,.
\end{equation}
Substituting the UV expansion \eqref{eq:UVansatz} with \eqref{Uvcoeff:leading}--\eqref{eq:UVcoeffs} into \eqref{eq:Ttt} and taking $r_c\to\infty$, we can write the energy \eqref{def:energy} entirely in terms of the UV data \eqref{eq:UVdata} as
\begin{align}
    E
    =\frac{V_3}{16\pi G_5}\bigg[-\frac{5\bar g^2}{36}a_1^2-\frac{5\bar g^2}{12}a_1b_1-\frac{\bar g^2}{4}b_1^2-3m_{f2}+\frac{6}{\bar g^2}\bigg]\,.
    \label{energy:UV}
\end{align}
The functions $\alpha$ and $w$ do not contribute to \eqref{energy:UV}, since they modify the metric functions and the scalar field only at higher orders of the UV expansion; see Appendix \ref{app:expansions:UV}. Comparing the renormalized energy \eqref{energy:UV} with the finite UV contribution \eqref{I:UV:finite}, we find
\begin{align}
    I^{\rm finite}_{\rm UV}=\beta E-\frac{\beta V_3}{4\pi G_5}\,\mu\,q\,. \label{energy:result}
\end{align}
The energy thus accounts for all the terms of the finite UV contribution \eqref{I:UV:finite} except the last one, which we identify next.

\medskip

\noindent \textbf{Electric charge and chemical potential.} The electric charge is the conserved charge of the $U(1)$ gauge field, which we define as the flux of its electric field through $M_3$ at the boundary. With the unit normal $n=e^{f}\partial_r$ to the cutoff surface in the bulk and the unit normal $u=e^{-f}\partial_t$ to its constant-time slice within the cutoff surface, in Lorentzian signature, it reads
\begin{align}
    Q\equiv\lim_{r_c\to\infty}\frac{1}{4\pi G_5}\int_{M_3}d^3x\,\sqrt{\sigma}\;e^{-4\varphi}\,n^\mu u^\nu\,\fa_{\mu\nu}\Big|_{r=r_c}=\frac{V_3}{4\pi G_5}\,q\,, \label{def:charge}
\end{align}
where we have used $n^\mu u^\nu\fa_{\mu\nu}=\alpha'$ and \eqref{eq:q} with $w\to0$ at the boundary. Two remarks are in order. First, because of the Chern--Simons term the flux of $e^{-4\varphi}\fa$ through $M_3$ is not radially conserved; the radially conserved quantity is the combination $q$ of \eqref{eq:q}, which includes the contribution of the $SU(2)$ gauge field. Under the twist condition \eqref{UV:twist} this contribution vanishes at the boundary, where the two quantities therefore agree. Second, the normalization of \eqref{def:charge} is the one for which $Q$ is conjugate to the boundary value $\mu$ of the gauge field: as shown in Subsection \ref{sec:first law}, a variation $\delta\mu$ at fixed $\beta$ changes the on-shell action by $-\beta\,Q\,\delta\mu$. With this normalization a field that couples to the gauge field through $\nabla_\mu-\ri\,Q_1\,a_\mu$ carries the charge $Q_1$, so that by \eqref{eq:Dspinor}, with $\Gamma_{45}=\pm\ri$ on the eigenspaces \eqref{eq:Vpm}, the supersymmetry parameters, and hence the supercharges, carry the charges $\mp g_1/2$.

The chemical potential conjugate to $Q$ is defined by the difference of the electric potential between the boundary and the horizon,
\begin{align}
    \Phi\equiv\alpha(\infty)-\alpha(r_h)=\mu\,, \label{def:Phi}
\end{align}
as introduced in \eqref{IR:reg:constraint:UV}. It is designed to be invariant under the gauge transformations $\alpha\to\alpha+\text{constant}$, and in the gauge \eqref{IR:reg:constraint:3}, in which the gauge field is regular at the horizon, it coincides with the boundary value $\mu=\alpha(\infty)$, the source of the dual $U(1)_R$ current. Notably, in terms of \eqref{def:charge} and \eqref{def:Phi}, the last term of \eqref{energy:result} reads $-\beta\,\Phi\,Q$.

\medskip

\noindent \textbf{Quantum statistical relation.} Combining \eqref{I:ren} and \eqref{energy:result} with \eqref{def:charge} and \eqref{def:Phi}, we establish the quantum statistical relation \cite{Gibbons:1976ue,Gibbons:2004ai,Papadimitriou:2005ii}
\begin{align}
    I_{\rm ren}=\beta E-S_{\rm BH}-\beta\,\Phi\,Q \label{QSR}
\end{align}
for all the regular thermal black holes of Section~\ref{sec:BH}, which identifies $I_{\rm ren}/\beta$ with the thermodynamic potential of the grand-canonical ensemble at fixed $\{T,\Phi,a_1\}$. In the two sectors of \eqref{eq:sectors}, the boundary value of the gauge field and the conserved charge take the form $\mu=\jj\,\hat\mu$ and $q=\jj\,\hat q$ with real $\hat\mu$ and $\hat q$, so that 
\begin{align}
    \Phi=\jj\,\hat\mu\,,\quad Q=\jj\,\frac{V_3}{4\pi G_5}\,\hat q \quad\longrightarrow\quad  I_{\rm ren}=\beta E-S_{\rm BH}-\jj^2\,\frac{\beta V_3}{4\pi G_5}\,\hat\mu\,\hat q\,,\label{QSR:sections}
\end{align}
every term of which is real in both sectors. For $\Phi=0$ it reduces to the relation $I_{\rm ren}=\beta E-S_{\rm BH}$ as for the purely magnetic black holes.

\medskip

\noindent \textbf{Supersymmetric limit.}  In the supersymmetric limit of Subsection \ref{sec:SUSYlimit}, the charges $\{E,Q\}$ and the chemical potentials $\{\beta,\Phi\}$ each satisfy one constraint, as for the supersymmetric saddles of \cite{Cabo-Bizet:2018ehj,Cassani:2019mms,Bobev:2020pjk,Bobev:2026jqd}. 
\begin{itemize}
    \item For the charges, the BPS relations \eqref{UVdata:SUSY} make all terms of \eqref{energy:UV} cancel, so that the energy vanishes, whereas the electric charge \eqref{def:charge} takes the value determined by \eqref{BPS:q}:
    \begin{align}
        E\Big|_{\rm BPS}=0\,,\qquad Q\Big|_{\rm BPS}=\frac{\ri\,V_3}{4\pi G_5}\Big(\frac{g_1}{2}\,g_0^{3/2}-\frac{2}{g_1^2}\Big)\,. \label{BPS:charges}
    \end{align}
    The energy thus vanishes irrespective of the value of the electric charge, which is the BPS condition expected for the dual twisted theory on $M_3$, where the preserved supercharges anticommute to the Hamiltonian.
    \item For the chemical potentials, the relation \eqref{BPS:Phi} reads
    \begin{align}
        g_1\,\beta\,\Phi=2\pi\ri\,, \label{BPS:potentials}
    \end{align}
    where the right-hand side becomes $-2\pi\ri$ for the solutions related by the sign flip $(\zeta,w,\alpha)\to-(\zeta,w,\alpha)$ discussed around \eqref{BPSE:defs} and \eqref{BPS:Phi}, for which $Q$ changes sign as well. Since the supercharges carry the charges $\mp g_1/2$, this constraint fixes their holonomy around the thermal circle to $e^{\mp g_1\beta\Phi/2}=-1$, which compensates their antiperiodicity.
\end{itemize}
Both constraints hold along the entire supersymmetric family at every temperature, and the numerical solutions of Table \ref{tab:susy} obey them to within $3\times10^{-33}$, with the energy measured in units of $V_3/(16\pi G_5)$ for $\ell=1$.

The constraint \eqref{BPS:potentials} is what turns the thermal partition function into an index. On the smooth Euclidean saddle, the thermal circle is contractible and the fermions are antiperiodic around it, so that the saddle contributes to the grand-canonical partition function $\Tr\,e^{-\beta(H-\Phi Q)}$. When \eqref{BPS:potentials} holds, the insertion $e^{\beta\Phi Q}=e^{2\pi\ri\,Q/g_1}$ equals $-1$ on the supercharges carrying the charges $\mp g_1/2$, so that the grand-canonical partition function becomes the twisted index $\Tr\,(-1)^Re^{-\beta H}$ of \cite{Bae:2019poj}, where $R\equiv2Q/g_1$ is the $U(1)_R$ charge normalized such that the supercharges carry $R=\mp1$; it is thus protected by supersymmetry and independent of $\beta$. This is the same mechanism as in \cite{Cabo-Bizet:2018ehj,Choi:2018hmj,Cassani:2019mms}, where a linear constraint among the chemical potentials of the angular momenta and of the electric charges plays the role of \eqref{BPS:potentials}.

With the two constraints \eqref{BPS:charges} and \eqref{BPS:potentials}, the quantum statistical relation \eqref{QSR} reduces to
\begin{align}
	I_{\rm ren}\Big|_{\rm BPS}=-S_{\rm BH}-\frac{2\pi\ri}{g_1}\,Q=-S_{\rm BH}^*\,, \label{QSR:BPS}
\end{align}
which we have already encountered in \eqref{I:ren:BPS}. The entropy of the supersymmetric solutions is therefore linear in their charge, $S_{\rm BH}=S_{\rm BH}^*-\frac{2\pi\ri}{g_1}Q$, which is equivalent to the relation \eqref{BPS:q} between the charge and the horizon area: as the temperature increases, the horizon area grows, and the imaginary charge compensates this growth in the on-shell action. Only the solution with $Q=0$, the Nieder--Oz solution, is a real black hole in Lorentzian signature, and $S_{\rm BH}^*$ is its Bekenstein--Hawking entropy. Note that, in contrast to the saddles of \cite{Cabo-Bizet:2018ehj,Cassani:2019mms}, whose on-shell action is a function of the chemical potentials left free by the linear constraint, here the constraint \eqref{BPS:potentials} leaves no chemical potential free besides $\beta$, so that the on-shell action takes the same value $-S_{\rm BH}^*$ on all the supersymmetric solutions, in accordance with the absence of fugacities in the dual twisted index.

\subsection{First law} \label{sec:first law}
%
Having established the quantum statistical relation \eqref{QSR}, we now examine the first law of black hole thermodynamics for variations within the three-parameter family \eqref{eq:family} of regular black hole solutions constructed in Section~\ref{sec:BH}. Besides the usual work term of the electric charge, the first law includes a contribution proportional to $\delta a_1$, of the type discussed in \cite{Lu:2014maa}, since the scalar source $a_1$ is allowed to vary.  We derive this generalized first law employing the renormalized Euclidean action, and then briefly comment on its derivation in the covariant phase space formalism.

As a first step, we parametrize the family of black holes in terms of physically meaningful quantities, choosing the temperature $T=\beta^{-1}$, the chemical potential $\Phi$, and the scalar source $a_1$. The temperature is determined by horizon regularity and asymptotic normalization, as in \eqref{temp:phy}, while $\Phi$ and $a_1$ specify the sources for the dual $U(1)_R$ current and for the dual scalar operator $\mO_\varphi$. On a smooth branch where $\{\beta,\Phi,a_1\}$ serve as independent local coordinates, the remaining UV expansion coefficients are parametrized as
\begin{align}\label{UV:functions}
    b_1=b_1(\beta,\Phi,a_1)\,,\quad m_{f2}=m_{f2}(\beta,\Phi,a_1)\,,\quad w_2=w_2(\beta,\Phi,a_1)\,,\quad q=q(\beta,\Phi,a_1)\,.
\end{align}
The variations of these coefficients are thus induced by variations of $\{\beta,\Phi,a_1\}$, rather than being independent.

To derive the first law, we consider the variation of the renormalized on-shell action \eqref{I:ren}, regarded as a functional of the boundary data, under a general variation $(\delta\beta,\delta\Phi,\delta a_1)$ of the three independent parameters chosen above. We compute this variation as follows.
\begin{enumerate}
	\item \textit{Variation of the boundary data.} Within the ansatz \eqref{eq:ansatz}--\eqref{eq:twist}, the unit-radius hyperbolic metric $g^{H^3}_{ab}$ on $M_3$ is common to all members of the family, $\delta g^{H^3}_{ab}=0$, so that the boundary data that vary are the period $\beta$ of the Euclidean time coordinate $\tau$ and the values of the five radial functions on the cutoff surface. For large $r$, these functions $X\in\{f,g,\varphi,w,\alpha\}$ are given by the UV expansion \eqref{eq:UVansatz} with \eqref{eq:UVcoeffs} and thus depend on $(\beta,\Phi,a_1)$ only through the UV data \eqref{eq:UVdata}, so that the chain rule gives, at fixed $r$,
	\begin{align}
		\delta X&=\frac{\partial X}{\partial a_1}\,\delta a_1+\frac{\partial X}{\partial b_1}\,\delta b_1+\frac{\partial X}{\partial m_{f2}}\,\delta m_{f2}+\frac{\partial X}{\partial w_2}\,\delta w_2+\frac{\partial X}{\partial q}\,\delta q+\frac{\partial X}{\partial \mu}\,\delta \mu\,, \label{variation:chain}
	\end{align}
	where the partial derivatives of $X$ are taken with the UV data regarded as independent, $\{\delta b_1,\delta m_{f2},\delta w_2,\delta q\}$ are the variations induced by $(\delta\beta,\delta\Phi,\delta a_1)$ through the functions \eqref{UV:functions}, and $\delta\mu=\delta\Phi$ by \eqref{def:Phi}. The variation of the induced metric \eqref{boundary:metric} is then given by $\delta h_{\tau\tau}=2\,(\delta\beta/\beta+\delta f)\,h_{\tau\tau}$ and $\delta h_{ab}=2\,\delta g\,h_{ab}$, where the term $\delta\beta/\beta$ accounts for the change of the period: a variation $\delta\beta$ rescales the thermal circle of the cutoff surface, which is equivalent to the variation $(2\,\delta\beta/\beta)\,h_{\tau\tau}$ of the induced metric with the period of $\tau$ held fixed. For the same reason, the component of the $U(1)$ gauge field along the thermal circle, $a_\tau=-\ri\,\alpha$, varies as $\delta a_\tau=(\delta\beta/\beta)\,a_\tau-\ri\,\delta\alpha=-\ri\,\delta(\beta\alpha)/\beta$.  Finally, the $SU(2)$ gauge fields vary as $\delta A^I_i=\gb^{-1}\,\delta w\,\hat e^I_i$.

	\item \textit{Variation of the regularized on-shell action.} Since the saddle $\mM$ solves the field equations and is smooth at $r=r_h$, the cutoff surface $\partial\mM$ being its only boundary, the variation of the regularized on-shell action \eqref{I:reg} reduces to a boundary term on $\partial\mM$ as 
	\begin{align}
		\delta I_{\rm reg}&=\int_{\partial\mathcal{M}}d^4y\,\sqrt{h}\,\Big[\frac{1}{2}\,T^{ij}\,\delta h_{ij}+\Pi_\varphi\,\delta\varphi+J^i\,\delta a_i+J^i_I\,\delta A^I_i\Big] \nn\\
		&=E(r_c)\,\delta\beta+\beta V_3\Big[e^{f+3g}\,\big(T^{\tau}{}_{\tau}\,\delta f+T^{a}{}_{a}\,\delta g+\Pi_\varphi\,\delta\varphi+\Pi_w\,\delta w\big)\Big]_{r=r_c}\nn\\
		&\quad-\frac{V_3}{4\pi G_5}\Big[e^{3g-4\varphi}\alpha'\,\delta(\beta\alpha)\Big]_{r=r_c}\,. \label{variation:bdry}
	\end{align}
	Here $T^{ij}$ is the Brown--York stress tensor \eqref{def:BYtensor},
	\begin{align}
		\Pi_\varphi\equiv\frac{1}{\sqrt{h}}\frac{\delta I_{\rm reg}}{\delta \varphi}=\frac{1}{8\pi G_5}\left[3\,e^{f}\varphi'+\frac{6}{\ell}\,\varphi-\frac{3}{\ell}\,\frac{\varphi}{\log r_c}\right] \label{def:Pi}
	\end{align}
	is its counterpart for the scalar field, to which only the bulk action \eqref{I:E:bulk:1} and the two terms of the counterterms \eqref{I:ct} quadratic in $\varphi$ contribute, and $J^i\equiv\frac{1}{\sqrt h}\frac{\delta I_{\rm reg}}{\delta a_i}$ and $J^i_I\equiv\frac{1}{\sqrt h}\frac{\delta I_{\rm reg}}{\delta A^I_i}$ are those for the gauge fields. The second equality in \eqref{variation:bdry} follows by inserting the variations obtained in the first step and using \eqref{boundary:volume} and \eqref{def:energy}: the Maxwell term of \eqref{I:E:bulk:1} gives $\sqrt{h}\,J^\tau\delta a_\tau=-\frac{1}{4\pi G_5}\sqrt{ g^{H^3}}\,e^{3g-4\varphi}\alpha'\,\delta(\beta\alpha)/\beta$, while the terms with $\delta A^I_i$ combine into $J^i_I\,\delta A^I_i=\Pi_w\,\delta w$ with $\Pi_w\equiv\gb^{-1}J^i_I\,\hat e^I_i$ given by
	\begin{align}
		e^{f+3g}\,\Pi_w=\frac{3}{4\pi G_5\,\gb^2}\Big[e^{2f+g+2\varphi}w'+2\,\alpha\,(1+w^2)-2\,\ell\log r_c\,e^{f-g}\,w\,(1+w^2)\Big]\,, \label{def:Piw}
	\end{align}
	whose three terms come from the Yang--Mills term, the Chern--Simons term, and the Yang--Mills term of the counterterms \eqref{I:ct}, respectively.

	\item \textit{Asymptotic behavior on the cutoff surface.} In the UV expansion \eqref{eq:UVansatz} with \eqref{eq:UVcoeffs}, the partial derivatives of $X$ in \eqref{variation:chain} behave at large $r=r_c$ as
	\begin{align}
		\frac{\partial f}{\partial a_1}&=\mO\Big(\frac{\log^2 r_c}{r_c^4}\Big)\,,& \frac{\partial f}{\partial b_1}&=\mO\Big(\frac{\log r_c}{r_c^4}\Big)\,,& \frac{\partial f}{\partial m_{f2}}&=\frac{\ell^2}{2r_c^4}+\mO\Big(\frac{1}{r_c^6}\Big)\,, \nn\\
		\frac{\partial g}{\partial a_1}&=\mO\Big(\frac{\log^2 r_c}{r_c^4}\Big)\,,& \frac{\partial g}{\partial b_1}&=\mO\Big(\frac{\log r_c}{r_c^4}\Big)\,,& \frac{\partial g}{\partial m_{f2}}&=\mO\Big(\frac{\log^2 r_c}{r_c^8}\Big)\,, \nn\\
		\frac{\partial \varphi}{\partial a_1}&=\frac{\log r_c}{r_c^2}+\mO\Big(\frac{\log^2 r_c}{r_c^4}\Big)\,,& \frac{\partial \varphi}{\partial b_1}&=\frac{1}{r_c^2}+\mO\Big(\frac{\log r_c}{r_c^4}\Big)\,,& \frac{\partial \varphi}{\partial m_{f2}}&=\mO\Big(\frac{\log r_c}{r_c^6}\Big)\,, \nn\\[0.4em]
		\frac{\partial w}{\partial w_2}&=\frac{1}{r_c^2}+\mO\Big(\frac{\log r_c}{r_c^4}\Big)\,,& \frac{\partial w}{\partial q}&=\mO\Big(\frac{1}{r_c^4}\Big)\,,& \frac{\partial w}{\partial \mu}&=0\,, \nn\\
		\frac{\partial \alpha}{\partial w_2}&=\mO\Big(\frac{1}{r_c^4}\Big)\,,& \frac{\partial \alpha}{\partial q}&=-\frac{1}{2r_c^2}+\mO\Big(\frac{\log r_c}{r_c^4}\Big)\,,& \frac{\partial \alpha}{\partial \mu}&=1\,, \label{variation:orders}
	\end{align}
	where the last column of the first three rows reflects that $m_{f2}$ enters $e^{2f}$ at order $r^{-2}$ but $e^{2g}$ and $\varphi$ not before order $r^{-6}$, see Appendix~\ref{app:expansions:UV}, and that of the last two rows that $\mu$ enters only $\alpha$, as an additive constant. The partial derivatives not displayed in \eqref{variation:orders} are subleading: those of $\{f,g,\varphi\}$ with respect to $w_2$ and $q$ are of order $r_c^{-6}$, since the gauge fields modify the expansions of $\{f,g,\varphi\}$ only through the coefficients $\{\mathfrak{p}_0,\mathfrak{q}_0,\mathfrak{r}_0\}$ of \eqref{eq:UVansatz}, and those of $\{w,\alpha\}$ with respect to $\{a_1,b_1,m_{f2}\}$ are at most of order $r_c^{-4}\log r_c$.
	In the same expansion, the coefficients $e^{f+3g}\,T^{\tau}{}_{\tau}$, $e^{f+3g}\,T^{a}{}_{a}$, and $e^{f+3g}\,\Pi_w$ of $\delta f$, $\delta g$, and $\delta w$ in \eqref{variation:bdry}, where the components of the stress tensor are read off from \eqref{eq:Ttt}--\eqref{eq:Tab} with $T^{a}{}_{a}$ the trace of the spatial components, remain finite as $r_c\to\infty$, whereas that of $\delta\varphi$ grows as $e^{f+3g}\,\Pi_\varphi=-\frac{3}{8\pi G_5\ell^2}\frac{r_c^2}{\log r_c}\big(b_1+\cdots\big)$, and the factor $e^{3g-4\varphi}\alpha'$ multiplying $\delta(\beta\alpha)$ tends to $q$ by \eqref{eq:q}.
\end{enumerate}

Substituting the chain rule \eqref{variation:chain} into the boundary term \eqref{variation:bdry} and using the asymptotic behaviors \eqref{variation:orders}, we obtain
\begin{align}
	\delta I_{\rm ren}&=\lim_{r_c\to\infty}\left[E(r_c)\,\delta\beta-\frac{V_3}{4\pi G_5}\,q\,\delta(\beta\mu)-\frac{3\beta V_3}{8\pi G_5 \ell^2}\left(b_1\,\delta a_1+\frac{b_1\,\delta b_1}{\log r_c}\right)+\mO\left(\frac{\log^2 r_c}{r_c^2}\right)\right] \nn\\ &=E\,\delta\beta-Q\,\delta(\beta\Phi)-\frac{3\bar{g}^2\,\beta V_3}{64\pi G_5}\,b_1\,\delta a_1 \label{variation:total}
\end{align}
in the $r_c\to\infty$ limit that defines the renormalized on-shell action as \eqref{I:ren}, where we have used \eqref{def:charge} and \eqref{def:Phi}. A few remarks on the single-parameter variations of the renormalized on-shell action, obtained from \eqref{variation:total} by varying only one of the three parameters, are as follows.
\begin{itemize}
	\item Using the one-point function of the dual scalar operator $\mO_\varphi$ defined by \cite{Bianchi:2001kw,Skenderis:2002wp} 
	\begin{align}
		\langle\mO_\varphi(y)\rangle\equiv\frac{1}{\sqrt{g^{H^3}}}\frac{\delta I_{\rm ren}}{\delta \varphi_{(0)}(y)}\,,\qquad \varphi_{(0)}=a_1\,,\label{def:scalarvev}%
	\end{align}
	written in the convention of Appendix~\ref{app:boundary}, the variation \eqref{variation:total} at fixed $\beta$ and $\Phi$, $\delta_{a_1}I_{\rm ren}\equiv\delta I_{\rm ren}\big|_{\delta\beta=\delta\Phi=0}$, can be rewritten as
	\begin{align}
		\delta_{a_1}I_{\rm ren}= \beta V_3 \langle\mO_{\varphi}\rangle \delta a_1\,,\qquad \langle\mO_{\varphi}\rangle=-\frac{3\bar{g}^2}{64\pi G_5}b_1\,,\label{scalarvev}%
	\end{align}
	in agreement with \cite{BenettiGenolini:2017zmu}.

	\item The variation \eqref{variation:total} at fixed $\beta$ and $a_1$ confirms that the electric charge \eqref{def:charge} is the response to the chemical potential,
	\begin{align}
		\delta_{\Phi}I_{\rm ren}=-\beta\,Q\,\delta\Phi\,,\label{Phi:vary}
	\end{align}
	namely the expectation value of the charge of the dual $U(1)_R$ current in the grand-canonical ensemble.

	\item The variation \eqref{variation:total} at fixed holonomy $\beta\Phi$ and fixed scalar source $a_1$ is the Euclidean counterpart of the Hamilton--Jacobi relation between the energy and the on-shell action \cite{Brown:1992br},
	\begin{align}
		\delta_\beta I_{\rm ren}=E\, \delta\beta\,.\label{beta:vary}
	\end{align}
	We have derived this well-established relation explicitly to confirm that it indeed holds for the variation of $\beta$ \textit{at fixed sources}. It does not follow automatically from the quantum statistical relation \eqref{QSR} alone: given \eqref{QSR}, the relation \eqref{beta:vary} is equivalent to $\beta\,\delta_\beta E=\delta_\beta S_{\rm BH}+\beta\,\Phi\,\delta_\beta Q$, where no term vanishes separately since the responses $\{b_1,m_{f2},w_2,q\}$ and the horizon area vary with $\beta$ in general; it is precisely the absence of contributions from the induced variations $\{\delta b_1,\delta m_{f2},\delta w_2,\delta q\}$ in \eqref{variation:total} that guarantees this equality. 
\end{itemize}

We now complete the derivation of the first law by comparing two expressions for the variation of the renormalized on-shell action along the three-parameter family of regular thermal black hole solutions. The first is \eqref{variation:total}, which in terms of the one-point function \eqref{scalarvev} reads \cite{Bianchi:2001kw,Skenderis:2002wp,Papadimitriou:2005ii}
\begin{align}
	d I_{\rm ren}=E\,d\beta-Q\,d(\beta\Phi)+\beta V_3 \langle\mO_{\varphi}\rangle\, da_1\,. \label{dI}%
\end{align}
At the same time, varying the quantum statistical relation \eqref{QSR} gives
\begin{align}
	d I_{\rm ren}=E\,d\beta+\beta\, dE-dS_{\rm BH}-Q\,d(\beta\Phi)-\beta\,\Phi\,dQ\,.\label{dQSR}%
\end{align}
Finally, identifying \eqref{dI} and \eqref{dQSR} yields the generalized first law of black hole thermodynamics,
\begin{align}
	dE= T\, dS_{\rm BH}+\Phi\,dQ+ V_3 \langle\mO_{\varphi}\rangle\, da_1\,, \label{first law}%
\end{align}
which governs the thermal behavior of the black holes constructed in Section~\ref{sec:BH}. Along the supersymmetric family of Subsection \ref{sec:SUSYlimit}, where $E=0$ and $a_1$ is fixed, the first law reduces to $T\,dS_{\rm BH}+\Phi\,dQ=0$,  which, upon using the constraint \eqref{BPS:potentials}, agrees with the linear relation between the entropy and the charge found below \eqref{QSR:BPS}.

We end this subsection by recalling that the first law \eqref{first law} can also be derived within the covariant phase space formalism \cite{Wald:1993nt,Iyer:1994ys}, which has been applied to general asymptotically locally AdS black holes, for variations at fixed sources, in \cite{Papadimitriou:2005ii} and to black holes with scalar hair in \cite{Lu:2014maa}. For a variation within the family of regular solutions, the form built from the Noether charge of the time-translation Killing vector and the symplectic potential is closed on-shell, so that its integral over the compact $M_3$ takes the same value at the horizon and at the asymptotic boundary.  For the black holes of Section~\ref{sec:BH}, in the gauge \eqref{IR:reg:constraint:3} in which the $U(1)$ gauge field vanishes at the horizon, the former is $T\,\delta S_{\rm BH}$ and the latter is $\delta E-\Phi\,\delta Q-V_3\langle\mO_\varphi\rangle\,\delta a_1$, where the last two terms are due to the boundary value of the gauge field and to the variation of the scalar source, and their equality is the first law \eqref{first law}.

\section{Discussion}\label{sec:discussion}

In this paper we have constructed a three-parameter family of static non-extremal black holes that extends the supersymmetric extremal solution of Nieder and Oz to finite temperature.  Imposing the BPS equations fixes both sources in terms of the temperature as $a_1=\frac{4}{\gb^2}$ and $\Phi=\frac{2\pi\ri}{g_1}T$ and thereby selects a one-parameter family of supersymmetric solutions that are non-extremal and smooth in the complex sector, with a real metric and a complex $SU(2)$ gauge field.  With the holographically renormalized on-shell action, the full three-parameter family satisfies the quantum statistical relation and the first law of thermodynamics.  On the supersymmetric solutions the renormalized on-shell action is independent of the temperature and equals minus the Bekenstein--Hawking entropy of the Nieder--Oz black hole, in agreement with the twisted index of the dual field theory at leading order in the large $N$ limit. The comparison of an entropy with an index is thereby replaced by a direct comparison of the semi-classical gravitational path integral with the index itself.

We close with several open questions raised by these results.

It would be very interesting to construct non-extremal black saddles for the other supersymmetric backgrounds that describe universal twisted compactifications. Such backgrounds of minimal gauged supergravity in four to seven dimensions were collected in \cite{Bobev:2017lvl}.  A non-extremal extension is available for the AdS$_4$ black holes with a Riemann surface horizon \cite{Bobev:2020pjk}, for the AdS$_5$ black strings \cite{Bobev:2026jqd}, and now for the AdS$_5$ black holes with a hyperbolic horizon, whereas to the best of our knowledge none is known for the solutions with AdS$_2\times M_4$ \cite{Naka:2002jz,Suh:2018tul} and AdS$_2\times M_5$ \cite{Gauntlett:2000ng} near-horizon geometries in six and seven dimensions, which are natural starting points; in six dimensions, the on-shell action of such black saddles is already available from equivariant localization \cite{Couzens:2025ghx}.  The same question can be asked in matter-coupled gauged supergravity, for instance for the supersymmetric AdS$_5$ black holes and black strings of the $\mathcal{N}=4$ theory coupled to vector multiplets \cite{Dao:2018xya}.  A systematic construction of this kind would place precision holography based on the Euclidean gravitational path integral on a broad and solid footing.

Establishing non-extremal Euclidean black saddles within a properly formulated Euclidean version of Romans' gauged supergravity would be desirable.  Notably, the $SU(2)$ gauge field of the Euclidean saddles constructed in Section~\ref{sec:BH} is genuinely complex, so that these saddles cannot be connected to real Lorentzian solutions by a mere Wick rotation.  This feature is not new: it was already observed for the four-dimensional black holes of \cite{Bobev:2020pjk} and for the five-dimensional black strings of \cite{Bobev:2026jqd}, and it is justified by the fact that the bosonic fields of Euclidean supergravity are not subject to the reality conditions of the Lorentzian theory \cite{Festuccia:2011ws,Freedman:2013oja,Bobev:2013cja,Bobev:2016nua,Bobev:2018wbt}.   A first-principles formulation of Romans' gauged supergravity in Euclidean signature, in the spirit of the construction of four-dimensional $\mathcal{N}=2$ Euclidean supergravity in \cite{deWit:2017cle}, will nevertheless be instrumental in establishing the Euclidean theory itself and in confirming the validity of the genuinely complex non-extremal saddles. In particular, it would settle how supersymmetry is to be formulated for such saddles, whose gauge fields violate the reality conditions that a symplectic Majorana condition on the Killing spinors requires; see Subsection~\ref{sec:SUSYlimit} for related discussion. 

The comparison with the twisted index remains to be extended beyond the leading order in the large $N$ limit.  On the field theory side, the perturbative $1/N$ expansion of the index of class $\mathcal{S}$ theories on a hyperbolic three-manifold is known in full, including a term logarithmic in $N$ and a pair of complex-conjugate phases \cite{Bae:2019poj}.  On the gravity side, the corresponding corrections come from higher-derivative terms and loop effects, and the smooth supersymmetric solutions constructed here, rather than the extremal solution with its infinite throat, are the backgrounds on which they can be evaluated; more concretely, in the ten- and eleven-dimensional theories of which Romans' theory is a consistent truncation, the leading higher-derivative terms arise at the eight-derivative order, and their complete bosonic form, determined only very recently for type II string theory at tree level \cite{Herderschee:2026aub} and for eleven-dimensional supergravity \cite{Bobev:2026nuh}, provides the starting point for evaluating the first subleading correction. Such a comparison would test the gravitational path integral of this setup at the quantum level. 

Another interesting direction is to explore the extremal limit of the full three-parameter family of black holes constructed in Section~\ref{sec:BH}, which is taken at fixed sources independently of the BPS constraints.  Locally it is clear that such an extremal limit yields a two-parameter family of generically non-supersymmetric extremal black holes, but to obtain globally well-defined geometries one must carefully analyze the regularity of the resulting extremal solutions, especially near the horizon. Of particular interest is whether tidal forces diverge there, as they do for a large class of extremal black holes in AdS \cite{Horowitz:2022mly}; see also \cite{DiFilippo:2025plx} for a recent reassessment.  Relatedly, investigating how such a regularity analysis differs in Euclidean signature, where the extremal horizon recedes to infinite distance and such divergences are absent \cite{Horowitz:2022mly}, would also be highly relevant for precision holography based on the Euclidean gravitational path integral.

Finally, the near-extremal members of our family call for a Schwarzian analysis of their low-temperature dynamics.  For near-extremal black holes without supersymmetry, the fluctuations of the Schwarzian mode of the AdS$_2$ throat modify the low-temperature thermodynamics \cite{Ghosh:2019rcj,Iliesiu:2020qvm}, and the resulting degeneracy of the extremal states is much smaller than the Bekenstein--Hawking entropy suggests \cite{Iliesiu:2020qvm}; for near-BPS black holes, in contrast, the supersymmetric Schwarzian theory gives an exactly degenerate set of BPS states separated from the rest of the spectrum by a gap \cite{Heydeman:2020hhw,Boruch:2022tno,Heydeman:2024ezi}, and the two cases lead to very different estimates of the extremal degeneracy \cite{Iliesiu:2022onk}.  Our family of black hole solutions provides a stage on which the near-BPS case can be explored, since it gives a smooth near-extremal extension of the supersymmetric extremal Nieder--Oz solution; provided that the non-supersymmetric extremal solutions discussed in the previous paragraph are globally well defined in Euclidean signature, it further allows the two cases to be analyzed within one theory and on the same boundary geometry.   Moreover, given the numerical flow between the explicit IR and UV expansions, our AdS$_5$ black holes can be used to examine to what extent a near-horizon analysis captures the gravitational path integral around the complete geometry, along the lines of \cite{Kapec:2024zdj,Kolanowski:2024zrq,Arnaudo:2024bbd,Arnaudo:2025btb,Castro:2025itb,Acito:2025hka,Bac:2026eqj,Cheng:2026urz,Despontin:2026xzg,Cabo-Bizet:2026qip}.

\acknowledgments

We are grateful to Nikolay Bobev and Vasil Dimitrov for valuable discussions. This work is supported in part by the National Research Foundation of Korea (NRF) grant funded by the Korean government (MSIT), Grant No.~RS-2024-00449284; by the Sogang University Research Grant No.~202410008.01; and by the Basic Science Research Program of the NRF funded by the Ministry of Education through the Center for Quantum Spacetime (CQUeST), Grant No.~RS-2020-NR049598.

\medskip

\noindent\textbf{Statement on AI use.} The authors used Claude (Anthropic) for assistance with the numerical computations and with tracking higher-order coefficients in the perturbative analysis of the field equations. The authors have reviewed all of the content and take full responsibility for it.

\appendix

\section{Boundary geometry of $S^1_\beta\times M_3$}\label{app:boundary}
In this appendix we collect the geometric quantities of the radial cutoff surface $r=r_c$. The boundary coordinates are $y^i=(\tau,x^a)$, where $i,j,\dots$ are four-dimensional boundary indices and $a,b,\dots$ are the three spatial indices along $ M_3$.

\medskip

For the Euclidean continuation of the static ansatz \eqref{eq:ansatz}, we perform the Wick rotation
\begin{align}
    t\to -\ri \tau \label{Wick:rot}
\end{align}
and impose the periodic identification $\tau\sim\tau+\beta$. The resulting Euclidean bulk metric and the induced metric $h_{ij}$ on the cutoff surface $r=r_c$ are given by
\begin{align}
    ds^2&=e^{2f(r)}\,d\tau^2+e^{-2f(r)}dr^2 +e^{2g(r)}\,ds^2(H^3)\,,\label{metric:E} \\[3pt]
    ds_{\partial\mathcal{M}}^2&= h_{ij}\,dy^i dy^j = e^{2f}\,d\tau^2 + e^{2g}\, ds^2(H^3)\,.
    \label{boundary:metric}
\end{align}
For holographic applications, we consider the compact quotient $ M_3=H^3/\Gamma$, introduced in Subsection \ref{sec:NO}. The cutoff surface has the topology $S^1_\beta\times M_3$, and the volume element of its induced metric \eqref{boundary:metric} is
\begin{align}
    \sqrt{h}=e^{f+3g}\sqrt{g^{H^3}}\,,\qquad
    V_3\equiv\int_{ M_3}d^3x\,\sqrt{g^{H^3}}\,.
    \label{boundary:volume}
\end{align}
Here $g^{H^3}_{ab}$ denotes the unit-radius hyperbolic metric satisfying ${R}^{H^3}_{ab}=-2g^{H^3}_{ab}$.

Let $\mR_{ijkl}, \mR_{ij}$, and $\mR$ denote the Riemann tensor, Ricci tensor, and Ricci scalar of the induced metric $h_{ij}$, respectively. The corresponding Einstein tensor $\mathcal{G}_{ij}$ is defined by
\begin{align}
    \mathcal{G}_{ij}\equiv \mathcal{R}_{ij}-\frac{1}{2}\mathcal{R}\,h_{ij}\,.
    \label{boundary:einstein}%
\end{align}
For the induced metric \eqref{boundary:metric}, the curvature invariants satisfy
\begin{subequations}
\begin{gather}
    \mathcal{R}_{ij}\mathcal{R}^{ij}-\frac{1}{3}\mathcal{R}^2=0\,, \label{boundary:grav_log_zero}\\
    E_4=\mathcal{R}_{ijkl}\mathcal{R}^{ijkl}-4\mathcal{R}_{ij}\mathcal{R}^{ij}+\mathcal{R}^2=0\,,\label{boundary:E}\\
    C_{ijkl} C^{ijkl}=\mathcal{R}_{ijkl}\mathcal{R}^{ijkl}-2\mathcal{R}_{ij}\mathcal{R}^{ij}+\frac{1}{3}\mathcal{R}^2=0\,.
    \label{boundary:CC}
\end{gather}\label{boundary:quadratic}%
\end{subequations}
Here $E_4$ and $C_{ijkl}$ denote the Euler density and Weyl tensor, respectively.

The outward-pointing unit normal to the cutoff surface and the extrinsic curvature are given by
\begin{align}
    n=e^{f}\partial_r\,,\qquad K_{ij} \equiv h_i{}^\mu h_j{}^\nu \nabla_\mu n_\nu = \frac{1}{2}\,e^{f}\,\partial_r h_{ij} \,.
    \label{boundary:Kdef}
\end{align}
%

\section{Killing spinors and supersymmetry} \label{app:spinor}
%
This appendix contains the details of the Killing spinor analysis summarized in Subsections \ref{sec:NO} and \ref{sec:SUSYlimit}. In Appendix \ref{app:KSE}, we present the supersymmetry variations of the Romans theory and reduce the Killing spinor equations on the ansatz \eqref{eq:ansatz}--\eqref{eq:twist} to obtain the reduced BPS equations \eqref{BPS:general}, the algebraic relation \eqref{BPS:alpha}, and the Killing spinors \eqref{eq:KS:general}. In Appendix \ref{app:spinor:real}, we discuss the counting of preserved supercharges in Lorentzian and Euclidean signatures. Throughout this appendix, we use the following spinor conventions. The supersymmetry parameters $\varepsilon_A$ of the Romans theory are described by four Dirac spinors before imposing a symplectic Majorana condition. The spacetime gamma matrices $\gamma_{\hat\mu}$ act on their spinor index and the internal $Spin(5)$ gamma matrices $\Gamma_I$ and $\Gamma_\alpha$ act on the index $A$. The spacetime gamma matrices obey $\{\gamma_{\hat\mu},\gamma_{\hat\nu}\}=2\eta_{\hat\mu\hat\nu}$ in the mostly plus signature, with $\gamma_{\hat0}$ anti-hermitian and the four spatial gamma matrices hermitian. The five internal gamma matrices are hermitian and satisfy 
\begin{align}
    \{\Gamma_I,\Gamma_J\}=2\delta_{IJ}\,,\qquad \{\Gamma_\alpha,\Gamma_\beta\}=2\delta_{\alpha\beta}\,,\qquad \{\Gamma_I,\Gamma_\alpha\}=0\,.
\end{align}
Gamma matrices with multiple indices denote antisymmetrized products with unit weight, and we work in representations satisfying 
\begin{align}
    \gamma_{\hat0\hat1\hat2\hat3\hat4}=-\ri\qquad\&\qquad \Gamma_{12345}=1\,.
\end{align}
%

\subsection{Killing spinor equations} \label{app:KSE}
%
To derive the Killing spinor equations for our ansatz, we first consider the fermionic supersymmetry variations of the Romans theory. Under the truncation \eqref{eq:truncation}, the supersymmetry variations of the gravitini $\psi_{\mu A}$ and of the spin-$\frac12$ fields $\chi_A$ are given by \cite{Romans:1985ps,Nieder:2000kc}
\begin{equation}
\begin{aligned}
    \delta\psi_{\mu A}
    &=D_\mu \varepsilon_A  - \frac{\ri}{12\sqrt{2}}\bar{g}(2e^{-\varphi}+e^{2\varphi}) \gamma_\mu (\Gamma_{45})_A{}^B\,\varepsilon_B\\
    &\quad- \frac{\ri}{6\sqrt{2}}\,\bigl(\gamma_\mu{}^{\lambda\rho} -4\delta_\mu^{\lambda}\gamma^{\rho}\bigr)\Big[ e^{\varphi} F_{\lambda\rho}^I
     (\Gamma_I)_A{}^B+\frac{1}{\sqrt2}\,e^{-2\varphi}\fa_{\lambda\rho}\,\delta_A{}^B\Big] \varepsilon_B\,,\\[4pt]
    \delta\chi_A
    &= -\ri \frac{\sqrt{3}}{2}\,\gamma^\mu(\partial_\mu\varphi)\,\varepsilon_A
   - \frac{1}{2\sqrt{6}}\, \bar{g}(e^{-\varphi}-e^{2\varphi})(\Gamma_{45})_A{}^B\,\varepsilon_B\\
   &\quad- \frac{1}{2\sqrt{6}}\,\gamma^{\mu\lambda}\Big[ e^{\varphi} F_{\mu\lambda}^I (\Gamma_I)_A{}^B-\sqrt2\,e^{-2\varphi}\fa_{\mu\lambda}\,\delta_A{}^B\Big] \varepsilon_B\,,
\end{aligned}\label{NO:KSE}%
\end{equation}
with the covariant derivative $D_\mu\varepsilon_A$ of \eqref{eq:Dspinor}. The gauge group acts on the index $A$, with the matrices $\frac12\Gamma_{I45}$ generating $SU(2)$ and $\Gamma_{45}$ generating $U(1)$. With our convention these generators satisfy
\begin{align}
    \left[\frac12\Gamma_{I45},\frac12\Gamma_{J45}\right]=\frac{1}{2}\epsilon_{IJK}\Gamma_{K45}\,,\qquad [\Gamma_{I45},\Gamma_{45}]=0\,,
\end{align}
in agreement with the structure constants of \eqref{Romans:field strength}. Since $(\Gamma_{45})^2=-1$ and $\Gamma_{45}$ is traceless, the space of supersymmetry parameters decomposes into the two eigenspaces $V_{\pm}$, characterized by
\begin{equation}\label{eq:Vpm}
    (\Gamma_{45})_A{}^B\varepsilon_B=\pm\ri\,\varepsilon_A\,,\qquad \varepsilon\in V_\pm\,.
\end{equation}
Each eigenspace contains $8$ of the $16$ complex components of $\varepsilon$ (four spinor components for each $A\in\{1,2,3,4\}$), forming an $SU(2)$ doublet for each of the four spacetime spinor components. As $\Gamma_{45}$ generates the $U(1)$ gauge symmetry, the supersymmetry parameters in $V_{\pm}$ carry $U(1)$ charges given by $Q_1=\mp g_1/2$ from the last term in \eqref{eq:Dspinor}, in the convention $D_\mu\supset -\ri Q_{1} a_\mu$.

\medskip

\noindent\textbf{Projection conditions and Killing spinor ansatz.} As described in Subsection \ref{sec:NO}, supersymmetry of the bosonic ansatz \eqref{eq:ansatz}--\eqref{eq:twist} requires the supersymmetry parameters to satisfy the twist projections \eqref{projection}. We first examine how these projections restrict the supersymmetry parameters in the eigenspaces $V_{\pm}$. The two projections \eqref{projection} can be rewritten as
\begin{equation}\label{eq:app:P12}
    (P_1)_A{}^B\,\varepsilon_B=\varepsilon_A\,,\qquad (P_2)_A{}^B\,\varepsilon_B=\varepsilon_A\,,\qquad P_1\equiv-\gamma_{\hat2\hat3}\,\Gamma_{145}\,,\qquad P_2\equiv\gamma_{\hat2\hat4}\,\Gamma_{345}\,,
\end{equation}
where the matrices $P_1$ and $P_2$ square to the identity and commute with each other. Moreover, $P_1,P_2$ and their product $P_1P_2$ are all traceless. The two projection conditions \eqref{eq:app:P12} therefore independently halve the number of spinor components, leaving $4$ of the original $16$ complex components of $\varepsilon$. As $P_1$ and $P_2$ commute with $\Gamma_{45}$, the projection conditions \eqref{eq:app:P12} can be imposed separately in each eigenspace $V_{\pm}$; the tracelessness of $P_1,P_2$ and $P_{1}P_2$ on each eigenspace ensures that two independent complex components remain in each $V_{\pm}$. Besides, the matrices $\gamma_{\hat{0}}$ and $\gamma_{\hat{1}}$ commute with $P_1$, $P_2$, and $\Gamma_{45}$ and thus preserve these complex two-dimensional subspaces. Within each of these complex two-dimensional subspaces, which we call the twisted subspaces of $V_\pm$, we choose a constant basis $\varepsilon^{(1)}_\pm$, $\varepsilon^{(2)}_\pm$ that diagonalizes $\gamma_{\hat{1}}$, so that the component along each basis spinor carries two real degrees of freedom. Since $\gamma_{\hat{0}}$ anticommutes with $\gamma_{\hat{1}}$, it maps eigenvectors of $\gamma_{\hat{1}}$ to eigenvectors with the opposite eigenvalue, allowing us to choose
\begin{equation}\label{eq:app:basis}
    \gamma_{\hat1}\,\varepsilon^{(1)}_\pm
    =\pm\,\varepsilon^{(1)}_\pm\,,
    \qquad
    \gamma_{\hat1}\,\varepsilon^{(2)}_\pm
    =\mp\,\varepsilon^{(2)}_\pm\,,
    \qquad
    \gamma_{\hat0}\,\varepsilon^{(1)}_\pm
    =\ri\,\varepsilon^{(2)}_\pm\,,
\end{equation}
where the last relation fixes their relative normalization and phase. In this basis, the matrices $\gamma_{\hat1}$, $\gamma_{\hat0}$ and $\Gamma_{45}$ are represented by
\begin{equation}\label{eq:app:Pauli}
    \gamma_{\hat1}\ \to\ \pm\,\sigma_3\,,
    \qquad
    \gamma_{\hat0}\ \to\ \ri\,\sigma_1\,,
    \qquad
    \Gamma_{45}\ \to\ \pm\,\ri\,\mathbb{I}_2\,,
\end{equation}
where $\sigma_i$ are the Pauli matrices.

We now expand the Killing spinors in this basis. As noted below \eqref{eq:wterm}, the twisted supersymmetry parameters can be taken to be independent of the coordinates of $H^3$. The static bosonic ansatz also allows the time dependence to be separated. Hence, we consider the following spinor ansatz in each twisted subspace of $V_\pm$:
\begin{equation}\label{eq:spinor:ansatz}
	\varepsilon=e^{\mp\ri\nu t}\Big[\eta_1(r)\,\varepsilon^{(1)}_\pm+\eta_2(r)\,\varepsilon^{(2)}_\pm\Big]\,,
\end{equation}
where $\nu$ is a constant and $\eta_{1,2}(r)$ are radial functions. The signs in the exponent and in the basis \eqref{eq:app:basis} are chosen such that the Killing spinor equations for $\eta_{1,2}$ take the same form in both eigenspaces $V_\pm$, up to overall signs. A gauge transformation $\alpha\to\alpha+c$ shifts $\nu\to\nu+g_1c/2$, leaving the combination $g_1\alpha/2-\nu$ invariant.

The additional projection \eqref{projection:rotated}, arising from the components of the gravitino equation in \eqref{NO:KSE} along $H^3$, relates the two radial functions $\eta_1$ and $\eta_2$. For $\zeta^2\neq1$, this condition can be written equivalently as
\begin{equation}\label{eq:app:rotated}
    P_3\,\big(1+\ri\,\zeta\,\gamma_{\hat0}\big)\,\varepsilon
    =\big(1+\ri\,\zeta\,\gamma_{\hat0}\big)\,\varepsilon\,,
    \qquad
    P_3\equiv\ri\,\gamma_{\hat1}\,\Gamma_{45}\,,
\end{equation}
which is the radial projection \eqref{projection:radial} imposed on the transformed spinor $(1+\ri\,\zeta\,\gamma_{\hat0})\,\varepsilon$. For $\zeta=0$, it reduces to the radial projection itself. Both $P_3$ and $1+\ri\,\zeta\,\gamma_{\hat0}$ commute with $P_1$, $P_2$ and $\Gamma_{45}$, and therefore preserve the twisted subspace of each eigenspace $V_\pm$. Using \eqref{eq:app:Pauli}, the action of $P_3$ and $1+\ri\,\zeta\,\gamma_{\hat0}$ on the component vector $\eta\equiv(\eta_1,\eta_2)^T$ is represented by $-\sigma_3$ and $\mathbb{I}_2-\zeta\,\sigma_1$, respectively, in both subspaces. In particular, the basis spinor $\varepsilon_{\pm}^{(2)}$ satisfies the radial projection \eqref{projection:radial} in both eigenspaces. The projection condition \eqref{eq:app:rotated} therefore becomes
\begin{equation}
    -\sigma_3(\mathbb{I}_2-\zeta\,\sigma_1)\eta
    =(\mathbb{I}_2-\zeta\,\sigma_1)\eta\,,
\end{equation}
which yields $\eta_1=\zeta\,\eta_2$; conversely, substituting \eqref{eq:app:Pauli} directly into \eqref{projection:rotated} shows that this relation is equivalent to \eqref{projection:rotated} for any value of $\zeta$, with no further condition on $\eta$. Thus, $\zeta(r)$ determines the relative coefficient of the two basis spinors, leaving one independent complex component in each eigenspace $V_\pm$. Altogether, imposing both the twist projections \eqref{eq:app:P12} and the additional projection \eqref{projection:rotated} reduces the 16 complex components of $\varepsilon$ to two.

\medskip

\noindent\textbf{Structure of the derivation of the BPS equations.} Upon imposing the twist projections \eqref{projection} on the supersymmetry variations \eqref{NO:KSE}, the contribution of the spin connection of $H^3$ is canceled by the twist part of the $SU(2)$ gauge connection, as in \eqref{eq:twistcondition}. Moreover, the relations \eqref{eq:wterm:gamma} allow the action of $\Gamma_{I45}$ and $\Gamma_I=-\Gamma_{I45}\Gamma_{45}$ on the twisted spinors to be expressed in terms of spacetime gamma matrices. Consequently, only $\gamma_{\hat0}$, $\gamma_{\hat1}$ and $\Gamma_{45}$ remain in the Killing spinor equations, apart from an overall factor of $\gamma_{a}$ in $\delta\psi_a$ along $H^3$. Using the spinor ansatz \eqref{eq:spinor:ansatz} and the matrix representations \eqref{eq:app:Pauli}, each of the following Killing spinor equations reduces to two equations for the components $\eta_{1,2}$. Upon substituting $\eta_1=\zeta \eta_2$ arising from the radial projection \eqref{projection:rotated}, we obtain the reduced BPS equations as follows:
\begin{itemize}
    \item $\delta\psi_{a}=0$ along $H^3$:\quad \eqref{BPS:g} for $g'$ and \eqref{BPS:E} for $\sE$;
    \item $\delta\chi=0$:\quad \eqref{BPS:phi} for $\varphi'$ and, using \eqref{BPS:E}, \eqref{BPS:W} for $\sW$;
    \item $\delta\psi_{t}=0$:\quad \eqref{BPS:f} for $f'$ and, using \eqref{BPS:E} and \eqref{BPS:W}, the relation \eqref{BPS:alpha} for $\alpha$;
    \item $\delta\psi_{r}=0$:\quad \eqref{BPS:zeta} for $\zeta'$.
\end{itemize}
The remaining equation from $\delta\psi_r=0$ determines the radial dependence of $\eta_2$, which we discuss below.

\medskip 
\noindent\textbf{Killing spinors.} Consider a solution of the reduced BPS equations \eqref{BPS:general} satisfying the algebraic relation \eqref{BPS:alpha} with a constant $\nu$. Substituting \eqref{eq:spinor:ansatz} with $\eta_1=\zeta\,\eta_2$ into the remaining equation from $\delta\psi_r=0$, we obtain $\eta_2=e^{f/2}/\sqrt{1+\zeta^2}$, up to an overall multiplicative constant. This gives one independent Killing spinor in each eigenspace $V_\pm$,
\begin{equation}\label{eq:app:KS:both}
    \varepsilon_{\pm}=\frac{e^{\mp\ri\nu t}\,e^{f/2}}{\sqrt{1+\zeta^2}}\,\Big[\zeta\,\varepsilon^{(1)}_\pm+\varepsilon^{(2)}_\pm\Big]=\frac{e^{\mp\ri\nu t}\,e^{f/2}}{\sqrt{1+\zeta^2}}\,\big(1-\ri\,\zeta\,\gamma_{\hat0}\big)\,\varepsilon^{(2)}_{\pm}\,,
\end{equation}
where the second equality follows from \eqref{eq:app:basis} and $\gamma_{\hat{0}}^2=-1$. The general Killing spinor \eqref{eq:KS:general} is therefore a linear combination of $\varepsilon_+$ and $\varepsilon_-$, parametrized by two independent complex constants. For $\zeta=\nu=0$, the Killing spinors \eqref{eq:app:KS:both} reduce to $e^{f/2}\varepsilon^{(2)}_\pm$, reproducing those of the Nieder--Oz solution given below \eqref{NO:KSE:reduced}. We therefore use the notation $\varepsilon^{(0)}_\pm\equiv\varepsilon^{(2)}_\pm$ in what follows.

\medskip

\noindent \textbf{Complexification and Euclidean continuation.} Although the preceding derivation was performed using Lorentzian gamma matrices, it does not assume that the bosonic fields are real. It uses only two properties of the spacetime gamma matrices, the Clifford algebra and the identity $\gamma_{\hat0\hat1\hat2\hat3\hat4}=-\ri$, and relies on neither their hermiticity nor a symplectic Majorana condition on $\varepsilon_A$, since the supersymmetry variations \eqref{NO:KSE} involve $\varepsilon_A$ but not its complex conjugate. The reduced BPS equations \eqref{BPS:general} are therefore holomorphic in $\{f,g,\varphi,\alpha,w,\zeta\}$ and apply to both the real and complex sectors. The same reduction applies in Euclidean signature as follows. Under the Wick rotation \eqref{Wick:rot}, the temporal frame becomes $e^{\hat0}=-\ri\,e^{f}d\tau$, and the gamma matrix $\gamma_{\hat\tau}\equiv-\ri\,\gamma_{\hat0}$ satisfies $\gamma_{\hat\tau}^2=1$ and $\gamma_{\hat\tau\hat1\hat2\hat3\hat4}=-1$. The combination $\gamma_{\hat\mu}\,e^{\hat\mu}$ is preserved under the continuation, and the supersymmetry variations \eqref{NO:KSE} take their Euclidean form when expressed in terms of $\tau$. In the complex sector, this continuation yields a real Euclidean metric, scalar field, and $U(1)$ gauge field $a=\hat{\alpha}\,d\tau$, while the $SU(2)$ gauge field remains complex, as discussed below \eqref{eq:sectors}. Thus, the same reduced BPS equations apply in both signatures, independently of the symplectic Majorana conditions on the supersymmetry parameters.

\subsection{Supersymmetry in Lorentzian and Euclidean signatures}\label{app:spinor:real}
%
The Killing spinors \eqref{eq:app:KS:both} were obtained without a symplectic Majorana condition on the supersymmetry parameters. Accordingly, the general Killing spinor associated with a solution of the BPS equations \eqref{BPS:general} is parametrized by the two complex constants $c_\pm$ in \eqref{eq:KS:general}. The number of independent supersymmetry parameters, however, depends on whether a symplectic Majorana condition is imposed on these spinors. We discuss this issue below, treating separately the real Lorentzian solutions, including the Nieder--Oz solution, and the complex Euclidean saddles constructed in Subsection \ref{sec:SUSYlimit}.

\medskip

\noindent\textbf{Lorentzian signature.}
The supersymmetry parameters in Lorentzian signature obey a symplectic Majorana condition \cite{Romans:1985ps}, which, following (2.2) of \cite{Gunaydin:1985cu}, reads in the mostly plus signature
\begin{equation}\label{eq:app:SM}
	\varepsilon^A=C\,\big(\bar\varepsilon^A\big)^T\,,\qquad \text{where}\qquad \bar\varepsilon^A\equiv\ri\,(\varepsilon_A)^\dagger\,{\gamma_{\hat0}}
    \,,\qquad C\,\gamma_{\hat\mu}\,C^{-1}=\gamma_{\hat\mu}^T\,.
\end{equation}
Here $C$ is the charge conjugation matrix, normalized to satisfy $C^T=C^{-1}=-C$ in a representation where each $\gamma_{\hat\mu}$ is either real or purely imaginary. The index $A$ is raised as $\varepsilon^A\equiv\Omega^{AB}\varepsilon_B$ with the symplectic metric $\Omega^{AB}=-\Omega^{BA}$ of $USp(4)$, which is unitary and obeys $\Omega\,\Gamma_I\,\Omega^{-1}=\Gamma_I^T$ and $\Omega\,\Gamma_\alpha\,\Omega^{-1}=\Gamma_\alpha^T$. 

We call the right-hand side of \eqref{eq:app:SM} the charge conjugate of $\varepsilon$ and denote it by $\varepsilon^c$,
\begin{equation}\label{eq:app:cdef}
	(\varepsilon^c)^A\equiv C\,\big(\bar\varepsilon^A\big)^T\,,\qquad\text{that is}\qquad (\varepsilon^c)_A=\ri\,\Omega_{AB}\,{\gamma_{\hat0}}\,C\,(\varepsilon_B)^*\,,
\end{equation}
where the index is lowered with the inverse $\Omega_{AB}$ of the symplectic metric, $\Omega_{AB}\,\Omega^{BC}=\delta_A^C$ \cite{Romans:1985ps}. Suppressing the index $A$, the symplectic Majorana condition \eqref{eq:app:SM} then reads $\varepsilon^c=\varepsilon$. The conjugation obeys

\begin{equation}\label{eq:app:conj}
\begin{aligned}
	(\varepsilon^c)^c&=\varepsilon\,,&\qquad (z\,\varepsilon)^c&=z^*\,\varepsilon^c\,,\\
	(\gamma_{\hat\mu}\,\varepsilon)^c&=-\gamma_{\hat\mu}\,\varepsilon^c\,,&\qquad (\Gamma_I\,\varepsilon)^c&=\Gamma_I\,\varepsilon^c\,,\qquad (\Gamma_\alpha\,\varepsilon)^c=\Gamma_\alpha\,\varepsilon^c\,,
\end{aligned}
\end{equation}
for any $z\in\mathbb{C}$. The first line of \eqref{eq:app:conj} shows that the conjugation defines an antilinear involution. The symplectic Majorana condition \eqref{eq:app:SM} therefore reduces the $16$ complex components of $\varepsilon_A$ to the $16$ real supercharges of the Romans theory \cite{Romans:1985ps}. Charge conjugation commutes with $\Gamma_{45}$ but, owing to its antilinearity, exchanges the eigenspaces $V_{\pm}$. The symplectic Majorana condition thus determines the supersymmetry parameters in $V_-$ in terms of those in $V_+$. 

Applying \eqref{eq:app:conj} to the supersymmetry variations \eqref{NO:KSE}, we find that the charge conjugate of a Killing spinor is a Killing spinor of the complex conjugate bosonic configuration. Since charge conjugation commutes with the matrices $P_1$, $P_2$, $P_3$, and $\ri\,\gamma_{\hat0}$ and exchanges $V_\pm$, we can normalize the constant spinors as $\varepsilon^{(0)}_{-}=(\varepsilon^{(0)}_{+})^c$. For real $t$ and $f$, we then obtain
\begin{equation}\label{eq:app:KS:conj}
    (\varepsilon_{+})^c=\frac{e^{\ri\nu^* t}\,e^{f/2}}{\sqrt{1+(\zeta^*)^2}}\,\big(1-\ri\,\zeta^*\,\gamma_{\hat0}\big)\,\varepsilon^{(0)}_{-}\,,
\end{equation}
which coincides with $\varepsilon_{-}$ in \eqref{eq:app:KS:both} upon replacing $(\zeta,\nu)$ by $(\zeta^*,\nu^*)$.

For real Lorentzian solutions, which lie in the real sector \eqref{eq:sectors}, $\zeta$ is real and the algebraic relation \eqref{BPS:alpha} implies that $\nu$ is also real. Charge conjugation \eqref{eq:app:KS:conj} then relates the two Killing spinors associated with the same background as $(\varepsilon_{+})^c =\varepsilon_{-}$, and hence $(\varepsilon_{-})^c=\varepsilon_{+}$ by the first relation in \eqref{eq:app:conj}. As a result, the symplectic Majorana condition imposed on the general solution \eqref{eq:KS:general} requires $c_{-}=c_{+}^*$, so that the general Killing spinor depends on a single independent complex constant, corresponding to two of the sixteen real supercharges.

Among the supersymmetric solutions considered in this paper, only the Nieder--Oz solution with $\zeta=\nu=0$ belongs to the real Lorentzian sector, as no regular supersymmetric solutions with $T>0$ exist in this sector, as shown in Subsection \ref{sec:SUSYlimit}. The two preserved supercharges correspond to those retained by the topological twist in the dual field theory on $\mathbb{R}\times M_3$ \cite{Nieder:2000kc,Bobev:2017lvl}.

\medskip

\noindent\textbf{Euclidean signature.}  In Euclidean signature, we follow the strategy of \cite{Freedman:2013oja,Bobev:2013cja,Bobev:2016nua,Bobev:2020pjk}: the bosonic fields are allowed to be complex, and the symplectic Majorana condition \eqref{eq:app:SM} is no longer imposed, so that the components of $\varepsilon$ in $V_+$ and $V_-$, which \eqref{eq:app:SM} relates in the real Lorentzian sector, are treated as independent. This is in fact unavoidable for the supersymmetric saddles of Subsection \ref{sec:SUSYlimit}: neither the Lorentzian condition \eqref{eq:app:SM} nor a symplectic Majorana condition defined anew in Euclidean signature can be imposed on their Killing spinors, as we now explain.
\begin{itemize}
    \item \textit{Lorentzian condition.} The condition \eqref{eq:app:SM} is not covariant under Euclidean frame rotations and is therefore not well defined in Euclidean signature. To see this, note that with $\gamma_{\hat\tau}\equiv-\ri\,\gamma_{\hat0}$ the properties \eqref{eq:app:conj} give $(\gamma_{\hat\tau}\gamma_{\hat a}\,\varepsilon)^c=-\gamma_{\hat\tau}\gamma_{\hat a}\,\varepsilon^c$ for a spatial direction $\hat a$, in contrast to $(\gamma_{\hat\mu\hat\nu}\,\varepsilon)^c=\gamma_{\hat\mu\hat\nu}\,\varepsilon^c$ for the generators of local Lorentz transformations. For a spinor obeying $\varepsilon^c=\varepsilon$, a Euclidean frame rotation $S$ that mixes $\tau$ with a spatial direction thus yields
    \begin{equation}\label{eq:app:SM:rotation}
        \big(S\,\varepsilon\big)^c=S^{-1}\,\varepsilon^c=S^{-1}\,\varepsilon\neq S\,\varepsilon\,,\qquad S\equiv\exp\Big(\frac{\theta}{2}\,\gamma_{\hat\tau}\gamma_{\hat a}\Big)\,,
    \end{equation}
    for $\theta\notin2\pi\mathbb{Z}$, so that the rotated spinor no longer obeys \eqref{eq:app:SM}. Such rotations are genuine local frame rotations of the Euclidean saddles, an example being the rotation in the $(\tau,r)$ plane around the tip of the cigar.
    \item \textit{Euclidean condition.} Alternatively, one may abandon \eqref{eq:app:SM} and define a symplectic Majorana condition anew in Euclidean signature, which is covariant under Euclidean frame rotations by construction \cite{VanProeyen:1999ni,BenettiGenolini:2017zmu,BenettiGenolini:2025icr}. Imposing it on Killing spinors, however, requires the Killing spinor equations and their charge conjugates to be equivalent, which in turn requires reality conditions on the bosonic fields, in particular a real $SU(2)$ gauge field and a purely imaginary $U(1)$ gauge field for the Romans theory \cite{BenettiGenolini:2017zmu}. Our saddles violate both: in the complex sector, the $SU(2)$ gauge field \eqref{eq:twist:A} is complex and the $U(1)$ gauge field $a=\hat\alpha\,d\tau$ is real, see \eqref{BPSE:defs}. As a result, charge conjugation maps a Killing spinor of a given saddle to a Killing spinor of the complex conjugate configuration
    \begin{equation}\label{eq:app:cc}
        \{f,g,\varphi,\alpha,w,\zeta,\nu\}\ \to\ \{f,g,\varphi,-\alpha,-w,-\zeta,-\nu\}\,,
    \end{equation}
    where $\zeta$ and $\nu$ change sign as well since they are purely imaginary by \eqref{BPSE:defs} and \eqref{BPS:alpha0}; cf.~\eqref{eq:app:KS:conj}. In contrast to the real sector discussed above, charge conjugation thus does not relate the two Killing spinors $\varepsilon_\pm$ of the same saddle, and this condition cannot be imposed either.
\end{itemize}
We therefore adopt the strategy described above and double the spinors of the Lorentzian theory, so that the general Killing spinor \eqref{eq:KS:general} contains two independent complex constants $c_\pm$. The Euclidean saddles thus preserve two of the sixteen complex supercharges (cf.~\cite{Bobev:2013cja,Cabo-Bizet:2018ehj}), while the Nieder--Oz solution preserves two of the sixteen real supercharges; both preserve $1/8$ of the supersymmetry. As is customary \cite{Cassani:2019mms,Bobev:2020pjk}, we count the supercharges as in the Lorentzian theory and say that the saddles preserve two supercharges.

\section{Higher-order terms in the IR and UV expansions}\label{app:expansions}
%
We collect the higher-order coefficients of the near-horizon (IR) and asymptotic (UV) expansions introduced in Subsections \ref{sec:IR} and \ref{sec:UV}, respectively. These coefficients are determined by solving the reduced field equations \eqref{eq:E:reduced} order by order in the corresponding radial expansions.

\subsection{IR coefficients}\label{app:expansions:IR}
%
Beyond the first subleading order \eqref{eq:IRfirst}, the coefficients of the near-horizon expansion \eqref{eq:IRansatz} follow recursively from two consequences of the field equations: the combination $E_{\hat t\hat t}+E_{\hat r\hat r}$ of \eqref{eq:Ett} and \eqref{eq:Err}, which involves neither $f$ nor $\alpha$, and the conserved charge \eqref{eq:q}, which determines the electric field algebraically,
\begin{align}
    &g''+g'^2+\varphi'^2+\frac{2}{\gb^2}\,e^{2\varphi-2g}\,w'^2=0\,,\label{eq:app:gpp}\\
    &\tilde{\alpha}'=e^{-3\tilde{g}+4\tilde{\varphi}}\Big[q-\frac{6}{\gb^2}\Big(\tilde{w}+\frac{\tilde{w}^3}{3}\Big)\Big]\,,\label{eq:app:alphaprime}
\end{align}
with $q$ given by \eqref{eq:q:IR}. At order $k\geq2$, \eqref{eq:app:gpp} determines $\tilde{g}_k$, the equations \eqref{eq:Ephi}, \eqref{eq:EA}, and \eqref{eq:Ett} determine $\tilde{\varphi}_k$, $\tilde{w}_k$, and $\tilde{f}_{k+1}$, respectively, and \eqref{eq:app:alphaprime} determines $\tilde{\alpha}_{k+1}$. For $k=2$ we find
\begin{subequations}\label{eq:IRsecond}
\begin{align}
    \tilde{g}_2&=\frac{\tilde{g}_1^2}{4\tilde{g}_0}-\tilde{g}_0\,\tilde{\varphi}_1^2-\frac{2}{\gb^2}\,e^{2\tilde{\varphi}_0}\,\tilde{w}_1^2\,,\label{eq:g2}\\
    \tilde{\varphi}_2&=\frac{1}{4\tilde{f}_1}\bigg[\tilde{\Sigma}_1-\frac{\gb^2}{6}\big(e^{\tilde{\varphi}_0}+2e^{-2\tilde{\varphi}_0}\big)\tilde{\varphi}_1-2\tilde{f}_2\,\tilde{\varphi}_1-\frac{3\tilde{f}_1\tilde{g}_1}{2\tilde{g}_0}\,\tilde{\varphi}_1\bigg]\,,\label{eq:phi2}\\
    \tilde{w}_2&=\frac{1}{2\tilde{f}_1}\bigg[\frac{e^{-2\tilde{\varphi}_0}}{2\sqrt{\tilde{g}_0}}\,\tilde{\Xi}_1-\tilde{f}_2\,\tilde{w}_1-\tilde{f}_1\Big(\frac{\tilde{g}_1}{2\tilde{g}_0}+2\tilde{\varphi}_1\Big)\tilde{w}_1\bigg]\,,\label{eq:w2}\\
    \tilde{f}_3&=\frac13\bigg[\tilde{\Sigma}_1+\frac{\gb^2}{3}\big(e^{\tilde{\varphi}_0}-e^{-2\tilde{\varphi}_0}\big)\tilde{\varphi}_1-\frac{3\tilde{f}_2\,\tilde{g}_1}{2\tilde{g}_0}-\frac{3\tilde{f}_1}{4}\Big(\frac{2\tilde{g}_2}{\tilde{g}_0}-\frac{\tilde{g}_1^2}{\tilde{g}_0^2}\Big)\bigg]\,,\label{eq:f3}
\end{align}
\end{subequations}
where
\begin{equation}\label{eq:IRsources}
\begin{aligned}
    \tilde{\Sigma}_1&\equiv\frac{4(1+\tilde{w}_0^2)\,e^{2\tilde{\varphi}_0}}{\gb^2\,\tilde{g}_0^2}\Big[2\tilde{w}_0\tilde{w}_1+(1+\tilde{w}_0^2)\Big(\tilde{\varphi}_1-\frac{\tilde{g}_1}{\tilde{g}_0}\Big)\Big]+\frac{2\tilde{f}_1\,e^{2\tilde{\varphi}_0}}{\gb^2\,\tilde{g}_0}\,\tilde{w}_1^2+\frac{16}{3}\,e^{-4\tilde{\varphi}_0}\,\tilde{\alpha}_1\big(\tilde{\alpha}_2-\tilde{\varphi}_1\tilde{\alpha}_1\big)\,,\\
    \tilde{\Xi}_1&\equiv4\tilde{w}_0\tilde{w}_1\Big(\frac{\tilde{w}_0\,e^{2\tilde{\varphi}_0}}{\sqrt{\tilde{g}_0}}-\tilde{\alpha}_1\Big)+2(1+\tilde{w}_0^2)\Big[\frac{e^{2\tilde{\varphi}_0}}{\sqrt{\tilde{g}_0}}\Big(\tilde{w}_1+2\tilde{w}_0\tilde{\varphi}_1-\frac{\tilde{w}_0\,\tilde{g}_1}{2\tilde{g}_0}\Big)-2\tilde{\alpha}_2\Big]
\end{aligned}
\end{equation}
are the coefficients of $(\tilde{r}-\tilde{r}_h)$ in the gauge-field terms common to \eqref{eq:Ett} and \eqref{eq:Ephi} and in the source term of \eqref{eq:EA}, respectively. Under the residual transformation \eqref{residual} of the IR coordinates, the coefficients of the regular near-horizon expansion transform as $\{\tilde{g}_k^\sharp,\tilde{\varphi}_k^\sharp,\tilde{w}_k^\sharp\}=\lambda^{-k}\{\tilde{g}_k,\tilde{\varphi}_k,\tilde{w}_k\}$, $\tilde{f}_k^\sharp=\lambda^{2-k}\tilde{f}_k$, and $\tilde{\alpha}_k^\sharp=\lambda^{1-k}\tilde{\alpha}_k$, which extends \eqref{IR:residual} to all orders.   For $\tilde{w}_0=\tilde{\alpha}_1=0$, all $\tilde{w}_k$ and $\tilde{\alpha}_k$ vanish and the coefficients reduce to those of the purely magnetic ansatz.

\subsection{UV coefficients}\label{app:expansions:UV}
%
The coefficients $\{\mathfrak{p}_k,\mathfrak{q}_k\}$ at order $r^{-4}\log^kr$ and $\{\mathfrak{r}_k\}$ at order $r^{-6}\log^k r$ for $k=0,\cdots,3$ in the UV expansion \eqref{eq:UVansatz} with the twist condition \eqref{UV:twist} are fixed by
\begin{subequations}
\begin{align}\label{UV:pk}
   \boldsymbol{\{\mathfrak{p}_k\}}:\quad
   \mathfrak{p}_0&=\frac{1}{15000\,\gb^2}\Big[57a_1^3\gb^4-1590a_1^2b_1\gb^4-3150a_1^2\gb^2-2100a_1b_1^2\gb^4\\
   &\kern6em +3000a_1b_1\gb^2+14400a_1-1000b_1^3\gb^4+12000b_1\nn\\
   &\kern6em +5000\gb^2q^2+1500\gb^2w_2^2\Big]\,, \nn\\
   \mathfrak{p}_1&=-\frac{a_1\big(53a_1^2\gb^4+140a_1b_1\gb^4-100a_1\gb^2+100b_1^2\gb^4-400\big)}{500\,\gb^2}\,,\nn\\
   \mathfrak{p}_2&=-\frac{a_1^2\gb^2(7a_1+10b_1)}{50}\,,\qquad \mathfrak{p}_3=-\frac{a_1^3\gb^2}{15}\,,\nn
\end{align}
\begin{align}\label{UV:qk}
   \boldsymbol{\{\mathfrak{q}_k\}}:\quad
   \mathfrak{q}_0&=\frac{1}{5625\,\gb^4}\Big[171a_1^3\gb^4-4770a_1^2b_1\gb^4-3200a_1^2\gb^2-6300a_1b_1^2\gb^4\\
   &\kern6em+24000a_1b_1\gb^2+3200a_1-3000b_1^3\gb^4-24000b_1-3000\gb^2w_2^2\Big]\,, \nn\\
   \mathfrak{q}_1&=-\frac{2a_1\big(159a_1^2\gb^4+420a_1b_1\gb^4-800a_1\gb^2+300b_1^2\gb^4+800\big)}{375\,\gb^4}\,,\nn\\
   \mathfrak{q}_2&=-\frac{4a_1^2(7a_1+10b_1)}{25}\,,\qquad \mathfrak{q}_3=-\frac{8a_1^3}{15}\,,\nn
\end{align}
\begin{align}\label{UV:rk}
   \boldsymbol{\{\mathfrak{r}_k\}}:\quad
   \mathfrak{r}_0&=\frac{1}{144\,\gb^6}\Big[34a_1^3\gb^6+97a_1^2b_1\gb^6+180a_1^2\gb^4+84a_1b_1^2\gb^6+288a_1b_1\gb^4\\
   &\kern6em+144a_1\gb^4m_{f2}-2160a_1\gb^2+72b_1^3\gb^6+288b_1^2\gb^4\nn\\
   &\kern6em-288b_1\gb^4m_{f2}+432b_1\gb^2+2304+96\gb^4q^2+72\gb^4w_2^2\Big]\,,\nn\\
   \mathfrak{r}_1&=\frac{1}{144\,\gb^4}\Big[95a_1^3\gb^4+148a_1^2b_1\gb^4+288a_1^2\gb^2+264a_1b_1^2\gb^4+576a_1b_1\gb^2\nn\\
   &\kern6em-288a_1\gb^2m_{f2}+144a_1+576b_1\Big]\,,\nn\\
   \mathfrak{r}_2&=\frac{a_1\big(19a_1^2\gb^4+72a_1b_1\gb^4+72a_1\gb^2+144\big)}{36\,\gb^4}\,,\qquad \mathfrak{r}_3=\frac{2a_1^3}{3}\,.\nn
\end{align}
\end{subequations}
The coefficients of the gauge fields at order $r^{-6}\log^kr$ for $k=0,1,2$ are fixed by
\begin{equation}\label{UV:gauge6}
\begin{aligned}
    q_{w6}&=\frac{2a_1^2w_2}{3}\,,\qquad
    p_{w6}=-\frac{w_2}{18\,\gb^4}\Big[(7a_1^2-24a_1b_1)\,\gb^4+132\,a_1\gb^2-96\Big]\,,\\
    m_{w6}&=-\frac{1}{648\,\gb^4}\Big[(353a_1^2+276a_1b_1-288b_1^2)\,\gb^4w_2\\
    &\kern5em+72\,\gb^2\big(6a_1q-13a_1w_2+66b_1w_2+24m_{f2}w_2\big)+288\,(27q-86w_2)\Big]\,,\\
    q_{\alpha6}&=-\frac{11\,a_1^2q}{6}\,,\qquad
    p_{\alpha6}=-\frac{a_1}{36\,\gb^2}\Big[(47a_1+132b_1)\,\gb^2q-108\,w_2\Big]\,,\\
    m_{\alpha6}&=-\frac{1}{432\,\gb^4}\Big[(323a_1^2+564a_1b_1+792b_1^2)\,\gb^4q\\
    &\kern5em-36\,\gb^2\big(32a_1q+3a_1w_2+36b_1w_2\big)+288\,(7q-9w_2)\Big]\,.
\end{aligned}
\end{equation}
The coefficients \eqref{UV:pk}--\eqref{UV:rk} of the metric and of the scalar field depend on the gauge fields only through the terms quadratic in $\{q,w_2\}$ appearing in $\mathfrak{p}_0$, $\mathfrak{q}_0$, and $\mathfrak{r}_0$, while the gauge field coefficients \eqref{UV:gauge6} are linear in $\{q,w_2\}$. Note also that the coefficients $\{\mathfrak{p}_k,\mathfrak{q}_k\}$ are independent of $m_{f2}$, which first enters the expansions of $\varphi$ and $w$ at order $r^{-6}$.

\bibliographystyle{JHEP}
\bibliography{AdS5-BS}

\end{document}